\documentclass[twocolumn,trackchanges]{aastex701}

\usepackage{amsmath}

\begin{document}

\title{Quantifying Partial Cold Trapping and Strong Volatile Depletion in the Ultra-hot Jupiter TOI-1518 b}

\author[orcid=0000-0001-8877-0242,sname='Hayashi']{Yuya Hayashi}
\affiliation{Department of Multi-Disciplinary Sciences, Graduate School of Arts and Sciences, The University of Tokyo, 3-8-1 Komaba, Meguro, Tokyo 153-8902, Japan}
\affiliation{Department of Earth and Planetary Sciences, Institute of Science Tokyo, 2-12-1 Ookayama, Meguro, Tokyo 152-8551, Japan}
\email[show]{yuya-hayashi@g.ecc.u-tokyo.ac.jp}

\author[orcid=0000-0003-4698-6285,sname='Nugroho']{Stevanus K. Nugroho}
\affiliation{Department of Earth and Planetary Sciences, Institute of Science Tokyo, 2-12-1 Ookayama, Meguro, Tokyo 152-8551, Japan}
\affiliation{Astrobiology Center, 2-21-1 Osawa, Mitaka, Tokyo 181-8588, Japan}
\affiliation{National Astronomical Observatory of Japan, 2-21-1 Osawa, Mitaka, Tokyo 181-8588, Japan}
\email{skristiantonugroho@gmail.com}

\author[orcid=0000-0003-3290-6758,sname='Ohno']{Kazumasa Ohno}
\affiliation{National Astronomical Observatory of Japan, 2-21-1 Osawa, Mitaka, Tokyo 181-8588, Japan}
\email{ohno.k.ab.715@gmail.com}

\author[orcid=0000-0003-3800-7518,sname='Kawashima']{Yui Kawashima}
\affiliation{Department of Astronomy, Graduate School of Science, Kyoto University, Kitashirakawa Oiwake-cho, Sakyo-ku, Kyoto 606-8502, Japan}
\email{ykawashima@kusastro.kyoto-u.ac.jp}

\author[orcid=0000-0003-3309-9134,sname='Kawahara']{Hajime Kawahara}
\affiliation{Department of Space Astronomy and Astrophysics, ISAS/JAXA, 3-1-1, Yoshinodai, Sagamihara, Kanagawa, 252-5210 Japan}
\affiliation{Department of Astronomy, Graduate School of Science, The University of Tokyo, 7-3-1 Hongo, Bunkyo-ku, Tokyo 113-0033, Japan}
\email{kawahara@ir.isas.jaxa.jp}

\author[orcid=0000-0001-6516-4493,sname='Changeat']{Quentin Changeat}
\affiliation{Kapteyn Institute, University of Groningen, 9747 AD Groningen, NL}
\email{q.changeat@rug.nl}

\author[orcid=0000-0003-2493-912X,sname='Notsu']{Shota Notsu}
\affiliation{Department of Earth and Planetary Science, Graduate School of Science, The University of Tokyo, 7-3-1 Hongo, Bunkyo-ku, Tokyo 113-0033, Japan}
\affiliation{Star and Planet Formation Laboratory, Pioneering Research Institute, RIKEN, 2-1 Hirosawa, Wako, Saitama 351-0198, Japan}
\email{shota.notsu@eps.s.u-tokyo.ac.jp}

\author[0000-0002-9946-5259]{Peter C. B. Smith}
\affiliation{Max-Planck-Institut f\"ur Astronomie, Heidelberg 69117, Germany}
\email{petersmith@mpia.de}

\author[0009-0005-4890-3326]{Krishna Kanumalla}
\affiliation{School of Earth and Space Exploration, Arizona State University, 781 Terrace Mall, Tempe, AZ, 85287, USA}
\email{skanuma1@asu.edu}

\author[0009-0005-5145-5165]{Yeon-Ho Choi}
\affiliation{Korea Astronomy and Space Science Institute, 776 Daedeok-daero, Yuseong-gu, Daejeon 34055, Republic of Korea}
\email{yhc@kasi.re.kr}

\author[0000-0001-6876-8559]{Changwoo Kye}
\affiliation{Department of Physics and Astronomy, Seoul National University, Seoul 08826, Republic of Korea}
\affiliation{Korea Astronomy and Space Science Institute, 776 Daedeok-daero, Yuseong-gu, Daejeon 34055, Republic of Korea}
\email{kyecw1@gmail.com}

\author[0000-0002-2338-476X]{Michael R. Line}
\affiliation{School of Earth and Space Exploration, Arizona State University, 781 Terrace Mall, Tempe, AZ, 85287, USA}
\email{mrline@asu.edu}

\author[0000-0002-4451-1705]{Adam B. Langeveld}
\affiliation{School of Earth and Space Exploration, Arizona State University, 781 Terrace Mall, Tempe, AZ, 85287, USA}
\email{adam.langeveld@asu.edu}

\author[0000-0003-0815-8366]{Swaetha Ramkumar}
\affiliation{School of Earth and Space Exploration, Arizona State University, 781 Terrace Mall, Tempe, AZ, 85287, USA}
\email{swaetha.ramkumar@asu.edu}

\author[orcid=0000-0002-5331-6637,sname='Kagetani']{Taiki Kagetani}
\affiliation{Department of Multi-Disciplinary Sciences, Graduate School of Arts and Sciences, The University of Tokyo, 3-8-1 Komaba, Meguro, Tokyo 153-8902, Japan}
\affiliation{National Astronomical Observatory of Japan, 2-21-1 Osawa, Mitaka, Tokyo 181-8588, Japan}
\email{kagetani@g.ecc.u-tokyo.ac.jp}

\author[orcid=0000-0003-1205-5108,sname='Kawauchi']{Kiyoe Kawauchi}
\affiliation{Department of Physical Sciences, Ritsumeikan University, Kusatsu, Shiga 525-8577, Japan}
\email{kawauchi@fc.ritsumei.ac.jp}

\author[orcid=0000-0002-4909-5763,sname='Fukui']{Akihiko Fukui}
\affiliation{Komaba Institute for Science, The University of Tokyo, 3-8-1 Komaba, Meguro, Tokyo 153-8902, Japan}
\affiliation{Instituto de Astrof\'isica de Canarias (IAC), E-38200 La Laguna, Tenerife, Spain}
\email{afukui@g.ecc.u-tokyo.ac.jp}

\author[orcid=0000-0001-8511-2981,sname='Narita']{Norio Narita}
\affiliation{Astrobiology Center, 2-21-1 Osawa, Mitaka, Tokyo 181-8588, Japan}
\affiliation{Komaba Institute for Science, The University of Tokyo, 3-8-1 Komaba, Meguro, Tokyo 153-8902, Japan}
\affiliation{Instituto de Astrof\'isica de Canarias (IAC), E-38200 La Laguna, Tenerife, Spain}
\email{narita@g.ecc.u-tokyo.ac.jp}

\author[orcid=0000-0003-0987-1593,sname='Palle']{Enric Palle}
\affiliation{Instituto de Astrof\'isica de Canarias (IAC), E-38200 La Laguna, Tenerife, Spain}
\affiliation{Departamento de Astrof\'isica, Universidad de La Laguna (ULL), E-38206 La Laguna, Tenerife, Spain}
\email{epalle@iac.es}

\begin{abstract}
Ultra-hot Jupiters are hot enough for refractory elements (R) to remain gaseous on their daysides, enabling simultaneous measurements with volatile elements (C and O) that trace the materials accreted during formation. Refractory species can also condense and rain out on the cooler nightside (cold trapping). For TOI-1518\,b ($T_{\rm eq} \approx 2500$\,K), the most refractory elements, key to assessing cold trapping, have not been measured. Using dayside high-resolution emission spectroscopy with IGRINS-2 on Gemini North, we detect H$_2$O, CO, OH, and neutral Mg, Al, Si, Ti, and Fe, and tentatively Ca, Cr, and Co. Relative to Si, the most refractory Al, Ca, and Ti are depleted by $\sim$0.5\,dex, whereas the less refractory Fe and Mg are not, suggestive of partial cold trapping. A retrieval incorporating equilibrium condensation favors cold trapping ($\Delta \ln Z = 2.5$) and places the cold trap below the dayside temperature--pressure profile, indicating that it lies on the nightside.
Independently of cold trapping, C and O are depleted relative to R ([C/R] = $-0.64^{+0.13}_{-0.12}$ and [O/R] = $-0.67^{+0.09}_{-0.08}$), whereas C/O ($0.59^{+0.08}_{-0.08}$) is near-solar. Because the major rock-forming elements Mg, Si, and Fe are little affected by cold trapping, these ratios are insensitive to its correction ($\lesssim$0.05\,dex). The rock-like O/R ratio can be explained by accretion of dry, carbon-bearing solids and C- and O-depleted gas inside the H$_2$O snow line after the pebble flux declined. Together with other ultra-hot Jupiters, this suggests that formation inside the H$_2$O snow line may be common.
\end{abstract}



\section{Introduction}\label{sec:intro}

The atmospheric compositions of giant planets are thought to reflect where and from what material the planets formed. In protoplanetary disks, the compositions of gas and solids change across the snow lines of H$_2$O, CO$_2$, and CO, and the atmospheric C/O ratio has therefore been widely used as a tracer of formation location \citep[e.g.,][]{Oberg_2011, Madhusudhan_2014}. However, the C/O ratio also depends on the solid-to-gas accretion ratio, the drift and sublimation of pebbles, and the chemical evolution of the disk, making it difficult to uniquely determine the formation history from the C/O ratio alone \citep[e.g.,][]{Molliere_2022}. The abundances of refractory elements (R; e.g., Fe, Mg, and Si) have been proposed as a key to breaking this degeneracy \citep{Lothringer_2021, Turrini_2021, Chachan_2023}. Because refractory elements are in the solid phase throughout most of the disk, the refractory-to-volatile ratio (R/V), where volatile elements (V) refer to
C and O, reflects the solid-to-gas ratio of the material accreted by the planet and where it was accreted.

Ultra-hot Jupiters ($T_\mathrm{eq} \gtrsim 2200$\,K) are ideal targets for measuring R/V. Their daysides are hot enough for refractory elements to remain in the gas phase, allowing them to be measured spectroscopically together with C and O \citep{Lothringer_2021}. Indeed, ground-based high-resolution spectroscopy and JWST observations have measured the abundances of C, O, and refractory elements in ultra-hot Jupiters such as WASP-121\,b \citep{Smith2024_wasp121b, Pelletier_2025, Evans-Soma_2025, Pelletier_2026_wasp121b, Kahle_2026}, WASP-189\,b \citep{Sanchez_2026}, MASCARA-1\,b \citep{Kanumalla_2026}, and WASP-178\,b \citep{Lothringer_2025}. Most of these measurements, including recent panchromatic JWST observations, indicate super-stellar R/V \citep[e.g.,][]{Smith2024_wasp121b, Sanchez_2026, Kanumalla_2026, Kahle_2026}, although some analyses report volatile-rich compositions \citep{Pelletier_2025, Pelletier_2026_wasp121b}.\par

Moreover, even in ultra-hot Jupiters, the observed abundances of refractory elements do not necessarily represent the bulk composition of the envelope. As gas transported from the dayside to the nightside cools, refractory elements condense and rain out into the deep atmosphere, removing them from the gas phase (cold trapping; \citealt{Spiegel_2009, Parmentier_2013}). In WASP-76\,b, elements with higher condensation temperatures such as Ti and Al were found to be more strongly depleted, providing evidence for nightside cold trapping \citep{Pelletier_2024}. In other ultra-hot Jupiters, refractory elements are often only partially depleted (partial cold trapping), as reported for WASP-121 b \citep{Hoeijmakers_2024, Pelletier_2026_wasp121b}, WASP-189 b \citep{Pelletier_2026_wasp189b}, and HAT-P-70 b \citep{Guo_2026, Sun_2026}. Cold trapping is thus of interest in two respects: the depletion pattern probes condensation and circulation in the atmosphere, and the depletion, if left uncorrected, can bias the bulk R abundance and hence R/V inferred for formation. \par

TOI-1518\,b is an ultra-hot Jupiter with an equilibrium temperature of $\sim$2500\,K on a nearly polar, 1.9-day orbit around a rapidly rotating A/F-type star with $T_\mathrm{eff} \approx 7300$\,K \citep{Cabot_2021, Watanabe_2024}. Its equilibrium temperature lies between
those of WASP-121\,b ($\approx$2360\,K) and HAT-P-70\,b ($\approx$2560\,K), within the range of ultra-hot Jupiters in which partial cold trapping has been reported, making it a valuable addition for examining how the degree of cold trapping depends on temperature \citep[e.g.,][]{Pelletier_2026_wasp189b}. Moreover, TOI-1518\,b has an emission spectroscopy metric \citep[ESM;][]{Kempton_2018} among the highest of all known transiting planets, making it one of the most favorable targets for dayside emission spectroscopy. The properties of the TOI-1518 system are summarized in Table~\ref{tab:system}.\par

\begin{deluxetable}{lcc}
\tablecaption{Properties of the TOI-1518 System\label{tab:system}}
\tablehead{\colhead{Property} & \colhead{Value} & \colhead{Reference}}
\startdata
\multicolumn{3}{c}{TOI-1518} \\
\hline
Mass, $M_\mathrm{s}$ & $1.79 \pm 0.26\,M_\odot$ & (1) \\
Radius, $R_\mathrm{s}$ & $1.950 \pm 0.048\,R_\odot$ & (1) \\
Effective temperature, $T_\mathrm{eff}$ & $7300 \pm 100$\,K & (1) \\
Metallicity, [M/H] & $0.23 \pm 0.06$\,dex & (2) \\
Projected rotational velocity, $v \sin i_\mathrm{s}$ & $74.4 \pm 2.3$\,km\,s$^{-1}$ & (1) \\
Systemic velocity, $v_\mathrm{sys}$ & $-13.94 \pm 0.17$\,km\,s$^{-1}$ & (1) \\
$K$-band magnitude, $K_\mathrm{mag}$ & $8.325 \pm 0.021$ & (3) \\
\hline
\multicolumn{3}{c}{TOI-1518\,b} \\
\hline
Period, $P$ & $1.9026144(16)$\,days & (4) \\
Mass, $M_\mathrm{p}$ & $1.83 \pm 0.47\,M_\mathrm{J}$ & (5) \\
Radius, $R_\mathrm{p}$ & $1.875 \pm 0.053\,R_\mathrm{J}$ & (1) \\
Equilibrium temperature, $T_\mathrm{eq}$ & $2492 \pm 38$\,K & (1) \\
Inclination, $i$ & $77.84^{+0.23}_{-0.26}\,^\circ$ & (1) \\
Transit center, $T_\mathrm{c}$ & $2458787.049255(94)$\,BJD$_\mathrm{TDB}$ & (1) \\
Eccentricity, $e$ & 0 & (1) \\
Projected obliquity, $\lambda$ & $240.34^{+0.93}_{-0.98}\,^\circ$ & (1) \\
Orbital velocity, $K_\mathrm{p}$ & $203.8^{+9.4}_{-10.4}$\,km\,s$^{-1}$ & Derived \\
\enddata
\tablecomments{Values in parentheses denote the uncertainties in the last digits.}
\tablerefs{(1) \citet{Cabot_2021}; (2) \citet{Ramler_2026}; (3) \citet{Skrutskie_2006}; (4) \citet{Kokori_2023}; (5) \citet{Simonnin_2025}}
\end{deluxetable}

In transmission, Fe~\textsc{i} has been detected \citep{Cabot_2021, Basinger_2025, Simonnin_2025, Prinoth_2026}, along with many other atoms, including Na~\textsc{i}, Mg~\textsc{i}, Si~\textsc{i}, Ca~\textsc{i}, Ti~\textsc{i}, V~\textsc{i}, and Cr~\textsc{i} \citep{Simonnin_2025}. In dayside emission, Fe~\textsc{i} \citep{Petz_2025} and CO \citep{Finnerty_2026} have been detected, and \citet{Finnerty_2026} estimated the abundances of C and O from $K$-band observations. More recently, \citet{Deibert_2026} detected Fe~\textsc{i} and CO, with evidence for Mg~\textsc{i} and Si~\textsc{i}, using CFHT/SPIRou, and retrieved the abundances of C, O, Fe, Mg, and Si, finding the volatiles to be enriched relative to the refractory elements. However, the most refractory elements, such as Al, Ca, and Ti, whose depletion relative to less refractory elements is the key signature of cold trapping, have not been measured, and the effect of cold trapping on the inferred composition has therefore not been assessed.

In this paper, we present dayside emission spectroscopy of TOI-1518\,b obtained with the Immersion GRating INfrared Spectrometer-2 (IGRINS-2) on the Gemini North telescope. IGRINS-2 provides simultaneous high-resolution ($R \sim 45{,}000$) spectroscopy across the $H$ and $K$ bands (1.45--2.5\,$\mu$m; \citealt{Lee_2022, Oh_2024}). This wavelength range covers the main C and O carriers, CO, H$_2$O, and OH, as well as numerous lines of refractory elements such as Mg~\textsc{i}, Si~\textsc{i}, Fe~\textsc{i}, Al~\textsc{i}, Ca~\textsc{i}, and Ti~\textsc{i}, enabling simultaneous measurements of volatile and refractory elements. We further quantify partial cold trapping using a retrieval that incorporates an equilibrium condensation model, and discuss the formation history of TOI-1518\,b based on its atmospheric composition corrected for cold trapping.\par
This paper is organized as follows. Section~\ref{sec:observation} describes the observations and data reduction, and Section~\ref{sec:analysis_results} presents the analysis and results. In Section~\ref{sec:Discussion}, we discuss cold trapping and the formation history, and we summarize our conclusions in Section~\ref{sec:conclusion}.

\section{Observation and Data Reduction} \label{sec:observation}

\subsection{Observation}\label{subsec:observation}
We observed the thermal emission of TOI-1518 b with IGRINS-2 on Gemini North on two nights, 2026 July 30 (hereafter Night 1) and 2026 September 21 (hereafter Night 2), under program GN-2026A-Q-116 (PI: Y. Hayashi). On each night, the target was observed for approximately 4 hours with an exposure time of 90 s, and the telescope was nodded along the slit in an ABBA pattern. Hereafter, we refer to each AB pair as a ``frame''. On Night 1, we obtained 53 frames covering orbital phases from 0.53 to 0.62, i.e., after the secondary eclipse. The signal-to-noise ratio (S/N) reached a maximum of approximately 150 per pixel in the \textit{H} band and 125 per pixel in the \textit{K} band. On Night 2, we obtained 50 frames covering orbital phases from 0.36 to 0.45, i.e., before the secondary eclipse, with S/N comparable to that of Night 1. However, owing to passing clouds, the \textit{K}-band S/N dropped below 50 in five frames, which we excluded from the analysis, leaving 45 frames for Night 2.\par
All raw data were reduced to 1D extracted spectra for each order using the IGRINS Pipeline Package (PLP) Version 3.2 \citep{IGRINS-2_PLP}.

\subsection{Data Reduction}\label{subsec:reduction}
We follow the analysis procedure described in \citet{Hayashi_2026}, which we briefly summarize below.

We first discard orders heavily affected by telluric absorption, namely orders 0, 25, and 26 in the $H$ band ($1.800$--$1.811$ and $1.422$--$1.473\,\micron$) and orders 0, 23, 24, and 25 in the $K$ band ($2.520$--$2.555$ and $1.867$--$1.932\,\micron$). We also trim 100 pixels from both edges of each remaining order, where the S/N is low \citep{Line2021}. Outliers deviating by more than $5\sigma$ are then identified and either interpolated or masked following \citet{Brogi_2014}.\par

Because IGRINS-2 is not wavelength-stabilized, we align all frames to the last frame, which was taken closest in time to the blank-sky exposure used for wavelength calibration, by applying a shift and a stretch. Since TOI-1518 is a rapidly rotating late A- to early F-type star, the alignment relies on telluric lines, which are sparse or unevenly distributed in some orders. As a result, fitting the shift and stretch independently for each order, as done in \citet{Hayashi_2026}, failed for some orders. We therefore adopt common shift and stretch values for all orders within each band, so that orders with few telluric lines can be aligned using information from telluric-rich orders.\par

After masking pixels showing large temporal variations, we remove the dominant stellar and telluric contributions by applying singular value decomposition (SVD) to the time series of spectra in each order \citep{deKok2013} and dividing the data by the spectra reconstructed from the first four singular components, which we adopt as our fiducial choice. For most orders ($\sim$80\%), the relative decrease in the standard deviation of the residuals reaches a plateau by four removed components, indicating that further components mainly remove noise. The dependence of the results on this choice is discussed in Section~\ref{subsec:retrieval}. \par

For the per-pixel uncertainties, we use the variance provided by the PLP, processed in the same manner as the data \citep[see][for details]{Hayashi_2026}.
These uncertainties are used in the likelihood of the retrieval (Section~\ref{subsec:retrieval}), where they are rescaled by the error-scaling parameter $\beta$.\par

\section{Analysis and Results} \label{sec:analysis_results}
\subsection{Atmospheric Modeling} \label{subsec:atmospheric_model}
To compare with the observed spectra, we compute model spectra using \texttt{petitRADTRANS} version 3 \citep{Molliere_2019, Blain_2024}. Because the dayside of TOI-1518 b is expected to be hot enough to prevent cloud formation \citep{Parmentier_2016}, we assume a cloud-free atmosphere. The atmosphere is divided into 60 layers evenly spaced in log pressure from $10^{-6}$ to $10^{2}$\,bar, and we adopt the semi-analytic, planet-averaged temperature--pressure (\textit{T}--\textit{P}) profile of \citet{Guillot_2010} (his Equation~29) for a plane-parallel atmosphere in radiative equilibrium. This profile assumes gray opacities in two bands, one for the incident stellar (visible) radiation and one for the thermal (infrared) radiation, and is parameterized by the infrared opacity $\kappa_{\rm IR}$, the ratio of the visible to infrared opacities $\gamma$, the intrinsic temperature $T_{\rm int}$, and the equilibrium temperature $T_{\rm equ}$, all of which are treated as free parameters. We also test the parameterized \textit{T}--\textit{P} profile of \citet{Madhu_Seager_2009} and the flexible profile of \citet{Pelletier_2021}. For the latter, the temperatures at 12 nodes evenly spaced in log pressure between $10^{-6}$ and $10^{2}$\,bar, including both ends, are treated as free parameters and interpolated onto the 60 layers with a cubic spline. Following \citet{Pelletier_2021}, we impose a smoothing prior on the profile, penalizing the second derivative of temperature with respect to log pressure with a Gaussian of standard deviation 350\,K\,dex$^{-2}$.\par

As line opacity sources, we include the molecules H$_2$O (POKAZATEL; \citealt{Polyansky_2018}), $^{12}$CO and $^{13}$CO (ExoMol; \citealt{Li_2015}), and OH (HITEMP; \citealt{Gordon_2022}), as well as the atoms Na~\textsc{i}, Mg~\textsc{i}, Al~\textsc{i}, Si~\textsc{i}, Ca~\textsc{i}, Sc~\textsc{i}, Ti~\textsc{i}, V~\textsc{i}, Cr~\textsc{i}, Fe~\textsc{i}, Co~\textsc{i}, and Ni~\textsc{i} \citep{Kurucz_2017}. \texttt{petitRADTRANS} interpolates the cross-sections linearly in temperature between the grid points of the opacity tables. Because the near-infrared atomic lines arise from highly excited lower levels ($\sim$4--6\,eV), their cross-sections vary steeply and nonlinearly with temperature. We therefore compute the cross-sections of all atoms with \texttt{neoHELIOS-K}\footnote{\url{https://newstrangeworlds.github.io/neoHELIOS-K/}}, based on \texttt{HELIOS-K} \citep{Grimm_2015, Grimm_2021}, on a temperature grid with a spacing of 50\,K between 2000 and 4500\,K. We estimate the interpolation error by comparing interpolated and directly computed cross-sections at the cores of the strongest lines. The error is $\lesssim$2\% ($\lesssim$0.01\,dex) at $T \gtrsim 2500$\,K, where the atomic lines form, and $\lesssim$6\% at 2000--2500\,K, both negligible compared with the retrieved uncertainties. The line profiles are Voigt profiles including natural and van der Waals broadening, where the van der Waals broadening is scaled to a perturber mixture of H, H$_2$, and He, with the H$_2$/H ratio set by the local dissociation equilibrium and a solar He/H ratio, and are truncated at 100\,cm$^{-1}$ from the line center. Autoionization lines, whose upper levels lie above the ionization potential, are excluded. Because these lines have Fano \citep{Fano_1961} rather than Voigt profiles, modeling them with untruncated Voigt profiles overestimates the absorption and produces an artificial continuum \citep{Grimm_2021}; for Al~\textsc{i}, the cross-sections distributed with \texttt{petitRADTRANS}, which include these lines, show such a continuum comparable to the strongest Al~\textsc{i} lines in our bandpass. The cross-sections of H$_2$O and OH are taken from the DACE opacity database \citep{Grimm_2021}, and those of $^{12}$CO and $^{13}$CO are computed with \texttt{HELIOS-K} on a temperature grid with a spacing of 250\,K. We also include continuum opacity from H$_2$--H$_2$ collision-induced absorption (CIA; \citealt{Borysow_2001, Borysow_2002}), H$_2$--He CIA \citep{Borysow_1988, Borysow_1989a, Borysow_1989b}, and H$^-$ bound-free and free-free absorption \citep{Gray_2008}.\par
We compute the abundances of chemical species under the assumption of chemical equilibrium using \texttt{FastChem} (version 3.1.3)\footnote{In FastChem versions up to  4.0.3, the
equilibrium constants of the ionization reactions of Ni and Co, which are
based on the JANAF tables, deviate significantly from those expected from the
Saha equation. These have been corrected in version 4.0.4. We replace the equilibrium constants of the ionization reactions of Fe, Co, and Ni with fits to the NASA CEA thermodynamic data \citep{McBride_2002}, which agree with the Saha equation to within a few percent and are consistent with those of the corrected version. The impact on the retrieved abundances is shown in Appendix~\ref{app:JANAF}.} \citep{Stock2018, Stock2022, Kitzmann2024}, adopting the extended set of gas-phase species and equilibrium constants distributed with the code (\texttt{logK\_extended.dat}; 752 species including ions) and the solar elemental abundances of \citet{Asplund_2009} (\texttt{asplund\_2009\_extended.dat}), with [C/H], [O/H], [Na/H], [Mg/H], [Al/H], [Si/H], [Ca/H], [Sc/H], [Ti/H], [V/H], [Cr/H], [Fe/H], [Co/H], and [Ni/H]  as parameters, defined relative to the solar abundances of \citet{Asplund_2009}. The abundances of all other elements are fixed at these solar values. We then divide the resulting CO abundance into $^{12}$CO and $^{13}$CO, with the $^{12}$CO/$^{13}$CO ratio as an additional parameter.\par
We convolve the computed spectra with a rotational broadening kernel assuming rigid-body rotation, with $v \sin i$ as a parameter.
We then convolve the spectra to the instrumental resolution of IGRINS-2 ($R = 45{,}000$). The radial velocity of the planet is computed assuming a circular orbit, with the radial velocity semi-amplitude of the planet, $K_{\rm p}$, and the systemic velocity, $v_{\rm sys}$, as parameters, and the model spectra are Doppler-shifted accordingly. The shifted spectra are then divided by a PHOENIX stellar spectrum \citep{Husser_2013} corresponding to the effective temperature of TOI-1518 and interpolated onto the wavelength grid of the observed data. Finally, to account for the alteration of the planetary signal by the data processing \citep{Brogi_Line_2019}, we apply the same reprocessing to the model spectra, following \citet{Gibson_2022}.

\subsection{Cross-correlation} \label{subsec:cross-correlation}
To identify the atmospheric species present in the spectra, we compute the cross-correlation function (CCF) over a grid of $K_{\rm p}$ and $v_{\rm sys}$. The template spectra are generated from the best-fit model obtained in Section~\ref{subsec:retrieval}, including either all species or individual species. Following \citet{Kasper_2021}, we estimate the mean and standard deviation of the whole $K_{\rm p}$--$v_{\rm sys}$ map after iterative 3$\sigma$ clipping, and compute the detection significance by subtracting this mean from the CCF values and dividing by the standard deviation.\par
\begin{figure*}[ht!]
\plotone{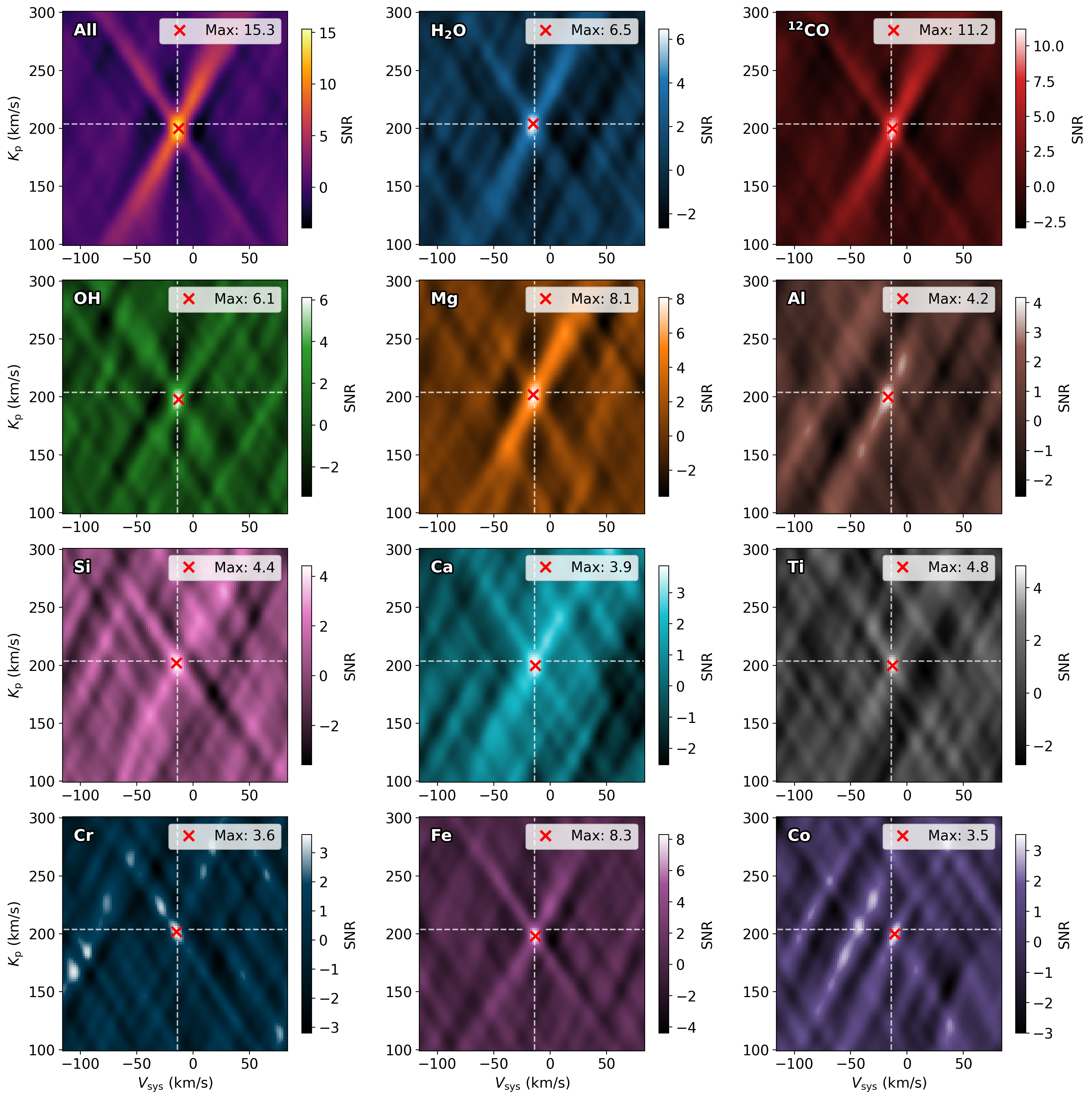}
\caption{Detection significance maps obtained by cross-correlating the data with template spectra generated from the best-fit retrieval model (Section~\ref{subsec:retrieval}). The top-left panel shows the map for the template including all species, and the remaining panels show those for templates including individual species that are detected (H$_2$O, $^{12}$CO, OH, Mg~\textsc{i}, Al~\textsc{i}, Si~\textsc{i}, Ti~\textsc{i}, and Fe~\textsc{i}) or tentatively detected (Ca~\textsc{i}, Cr~\textsc{i}, Co~\textsc{i}). White dashed lines indicate the expected $K_{\rm p}$ and $v_{\rm sys}$ of the planet, and red crosses mark the locations of the maximum significance, whose values are given in the upper right corner of each panel.}
\label{fig:SNR_KpVsys_map}
\end{figure*}

Figure~\ref{fig:SNR_KpVsys_map} shows the detection significance maps. We detect the combined atmospheric signal of all species with ${\rm S/N} = 15.3$. We classify a species as detected (tentatively detected) if the maximum of its significance map has S/N $>$ 4 (3–4) and lies within $\rm \pm10\,km\,s^{-1}$ of the expected $K_{\rm p}$ and $v_{\rm sys}$; otherwise, it is regarded as not detected. Based on these criteria, we detect H$_2$O (${\rm S/N} = 6.5$), $^{12}$CO (11.2), OH (6.1), Mg~\textsc{i} (8.1), Al~\textsc{i} (4.2), Si~\textsc{i} (4.4), Ti~\textsc{i} (4.8), and Fe~\textsc{i} (8.3). We also find tentative signals of Ca~\textsc{i} (3.9), Cr~\textsc{i} (3.6), and Co~\textsc{i} (3.5). In contrast, $^{13}$CO, Na~\textsc{i}, Sc~\textsc{i}, V~\textsc{i}, and Ni~\textsc{i} are not detected (Figure~\ref{fig:SNR_KpVsys_map_ND}). These detections are compared with previous observations of TOI-1518~b in Section~\ref{subsec:previous}.

\subsection{Atmospheric Retrieval} \label{subsec:retrieval}
To go beyond the detection of atmospheric species and measure their abundances, we perform an atmospheric retrieval \citep{Brogi_Line_2019, Gibson_2020}. The free parameters are the 14 elemental abundances described in Section~\ref{subsec:atmospheric_model}, the $^{12}$CO/$^{13}$CO ratio, the \textit{T}--\textit{P} profile parameters (four for the \citet{Guillot_2010} profile, six for the \citet{Madhu_Seager_2009} profile, and twelve for the \citet{Pelletier_2021} flexible profile), the planetary mass $M_{\rm p}$, the projected rotational velocity of the planet $v\sin i$ assuming rigid-body rotation, $K_{\rm p}$, $v_{\rm sys}$, and an error-scaling parameter $\beta$. This results in 24, 26, and 32 free parameters for the \citet{Guillot_2010}, \citet{Madhu_Seager_2009}, and  \citet{Pelletier_2021} flexible profiles, respectively. The priors adopted for these parameters are summarized in Table~\ref{tab:retrieval}. We adopt uniform or log-uniform priors for all parameters except for $M_{\rm p}$, for which we impose a Gaussian prior of $1.83 \pm 0.47\,M_{\rm J}$ derived from the radial velocity (RV) measurements of \citet{Simonnin_2025}. We include $M_{\rm p}$ as a free parameter, rather than fixing it, to propagate its uncertainty, because the host star is a fast rotator and the planetary mass is only loosely constrained by RV measurements. The planetary mass is converted to planetary surface gravity $\log g_{\rm p}$ using a fixed planetary radius $R_{\rm p}$, and is expected to affect the spectrum through pressure broadening.\par

\begin{deluxetable}{lccc}
\tablecaption{Free parameters, priors, and posteriors of the retrievals
assuming chemical equilibrium (EQ) and incorporating equilibrium condensation
(EQcond). For EQcond, the prior is restricted to the region in which at least one refractory element condenses (Section~\ref{subsubsec:cold_trap_retrieval}). Upper and lower limits are given at the 2$\sigma$ level.
\label{tab:retrieval}}
\tablehead{
\colhead{Parameter} & \colhead{Prior} & \colhead{EQ} & \colhead{EQcond}}
\startdata
{}[C/H]\tablenotemark{a}  & $\mathcal{U}(-3, 3)$ & $-0.22^{+0.19}_{-0.18}$ & $-0.15^{+0.18}_{-0.18}$ \\
{}[O/H]\tablenotemark{a}  & $\mathcal{U}(-3, 3)$ & $-0.29^{+0.22}_{-0.21}$ & $-0.17^{+0.21}_{-0.20}$ \\
{}[R/H]\tablenotemark{a}  & $\mathcal{U}(-3, 3)$ & \nodata & $+0.49^{+0.25}_{-0.24}$ \\
{}[Na/H]  & $\mathcal{U}(-3, 3)$ & $-0.81^{+0.33}_{-0.34}$ & $-0.71^{+0.33}_{-0.33}$ \\
{}[Mg/H]  & $\mathcal{U}(-3, 3)$ & $+0.45^{+0.29}_{-0.28}$ & \nodata \\
{}[Al/H]  & $\mathcal{U}(-3, 3)$ & $+0.05^{+0.46}_{-0.53}$ & \nodata \\
{}[Si/H]  & $\mathcal{U}(-3, 3)$ & $+0.43^{+0.29}_{-0.29}$ & \nodata \\
{}[Ca/H]  & $\mathcal{U}(-3, 3)$ & $-0.10^{+0.29}_{-0.27}$ & \nodata \\
{}[Sc/H]  & $\mathcal{U}(-3, 3)$ & $+0.16^{+0.30}_{-0.29}$ & $+0.28^{+0.29}_{-0.30}$ \\
{}[Ti/H]  & $\mathcal{U}(-3, 3)$ & $-0.01^{+0.26}_{-0.25}$ & \nodata \\
{}[V/H]   & $\mathcal{U}(-3, 3)$ & $< +0.50$ & $< +0.58$ \\
{}[Cr/H]  & $\mathcal{U}(-3, 3)$ & $+0.61^{+0.24}_{-0.24}$ & \nodata \\
{}[Fe/H]  & $\mathcal{U}(-3, 3)$ & $+0.25^{+0.27}_{-0.26}$ & \nodata \\
{}[Co/H]  & $\mathcal{U}(-3, 3)$ & $+0.69^{+0.29}_{-0.29}$ & $+0.71^{+0.27}_{-0.28}$ \\
{}[Ni/H]  & $\mathcal{U}(-3, 3)$ & $+0.61^{+0.33}_{-0.35}$ & $+0.58^{+0.31}_{-0.32}$ \\
$T_{\rm cond}$ (K)             & $\mathcal{U}(1000, 4000)$ & \nodata & $< 2020$\tablenotemark{b} \\
$\log_{10} P_{\rm cond}$ (bar) & $\mathcal{U}(-8, 4)$      & \nodata & $< +2.5$\tablenotemark{b} \\
$\eta$                         & $\mathcal{U}(0, 1)$ & \nodata & $0.58^{+0.11}_{-0.16}$ \\
$\log_{10}(^{12}{\rm CO}/^{13}{\rm CO})$ & $\mathcal{U}(-4, 4)$ & $> +1.85$ & $> +1.85$ \\
$\log_{10}\kappa_{\rm IR}$ (cm$^2$\,g$^{-1}$) & $\mathcal{U}(-4, 4)$ & $-2.26^{+0.18}_{-0.19}$ & $-2.17^{+0.18}_{-0.18}$ \\
$\log_{10}\gamma$              & $\mathcal{U}(-3, 3)$ & $+0.82^{+0.04}_{-0.04}$ & $+0.80^{+0.04}_{-0.04}$ \\
$T_{\rm int}$ (K)              & $\mathcal{U}(10, 500)$ & Unconstrained & Unconstrained \\
$T_{\rm equ}$ (K)              & $\mathcal{U}(500, 4000)$ & $2827^{+90}_{-87}$ & $2892^{+81}_{-79}$ \\
$M_{\rm p}$ ($M_{\rm J}$)      & $\mathcal{N}(1.83, 0.47)$ & $1.94^{+0.43}_{-0.43}$ & $1.86^{+0.45}_{-0.43}$ \\
$v \sin i$ (km\,s$^{-1}$)      & $\mathcal{U}(1.0, 15)$ & $6.50^{+0.35}_{-0.27}$ & $6.53^{+0.35}_{-0.28}$ \\
$\Delta K_{\rm p}$\tablenotemark{c} (km\,s$^{-1}$) & $\mathcal{U}(-20, 20)$ & $-4.21^{+0.22}_{-0.22}$ & $-4.20^{+0.22}_{-0.22}$ \\
$\Delta v_{\rm sys}$\tablenotemark{d} (km\,s$^{-1}$) & $\mathcal{U}(-20, 20)$ & $+0.12^{+0.12}_{-0.12}$ & $+0.11^{+0.12}_{-0.12}$ \\
$\beta$                        & $\mathcal{U}(0.1, 2)$ & $0.6887^{+0.0002}_{-0.0002}$ & $0.6887^{+0.0002}_{-0.0002}$ \\
\hline
\multicolumn{4}{c}{Derived} \\
\hline
C/O           & \nodata & $0.66^{+0.07}_{-0.08}$ & $0.59^{+0.08}_{-0.08}$ \\
{}[O/R]\tablenotemark{e}       & \nodata & $-0.69^{+0.12}_{-0.10}$ & $-0.67^{+0.09}_{-0.08}$ \\
{}[C/R]\tablenotemark{e}       & \nodata & $-0.61^{+0.16}_{-0.15}$ & $-0.64^{+0.13}_{-0.12}$ \\
\enddata
\tablenotetext{a}{For EQcond, these are the bulk abundances
([X/H]$_{\rm bulk}$; Section~\ref{subsec:cold_trap}). In EQcond, [R/H] scales the abundances of
Mg, Al, Si, Ca, Ti, Cr, and Fe together.}
\tablenotetext{b}{One-dimensional marginal limits. Because $T_{\rm cond}$ and $P_{\rm cond}$ are strongly degenerate, the two-dimensional 86\% credible region is
confined to $T_{\rm cond} \lesssim 1750$\,K and $P_{\rm cond} \lesssim 3$\,bar
(Figure~\ref{fig:cold_trap}b; Section~\ref{subsec:cold_trap}).}
\tablenotetext{c}{Relative to $K_{\rm p} = 203.77$\,km\,s$^{-1}$ (Table~\ref{tab:system}).}
\tablenotetext{d}{Relative to $v_{\rm sys} = -13.94$\,km\,s$^{-1}$.}
\tablenotetext{e}{$[{\rm X/R}] = [{\rm X/H}] - [{\rm R/H}]$. For EQ, [R/H] is computed from the
summed number abundances of Mg, Al, Si, Ca, Ti, Cr, and Fe relative to their solar sum
(the same elements that [R/H] scales in EQcond), which gives $[{\rm R/H}] = +0.39^{+0.28}_{-0.27}$.}
\end{deluxetable}

We adopt the likelihood function of \citet{Gibson_2020}.
We sample the posterior distribution using \texttt{nautilus} \citep{Lange_2023}, an importance nested sampler that uses neural-network regression of the likelihood to construct efficient proposal distributions and has been shown to require substantially fewer likelihood evaluations than other widely used samplers \citep{Lange_2023}. In our tests, it was several times faster than \texttt{PyMultiNest} \citep{Buchner_2014}.\par

\begin{figure*}[ht!]
\plotone{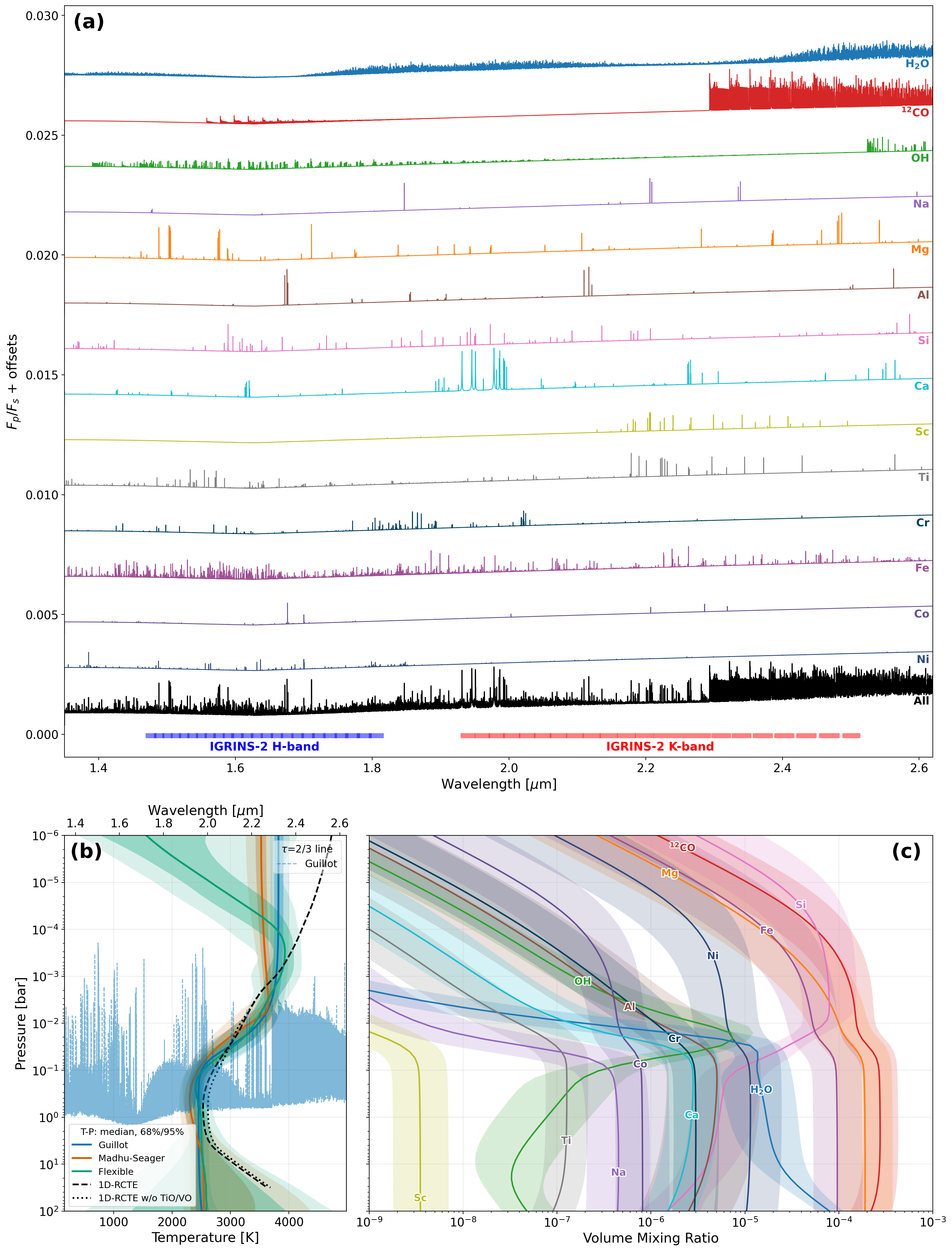}
\caption{Summary of the retrieval results. (a) Best-fit planet-to-star flux ratio $F_{\rm p}/F_{\rm s}$ (black, labeled ``All''), along with the contributions of individual species computed from the best-fit model including only the corresponding species. The spectra are vertically offset for clarity. The blue and red horizontal bars at the bottom indicate the wavelength coverage of the IGRINS-2 \textit{H} and \textit{K} bands, respectively. (b) Retrieved \textit{T}--\textit{P} profiles for the \citet{Guillot_2010} (blue), \citet{Madhu_Seager_2009} (orange), and flexible (green) parameterizations. The solid lines show the medians, and the dark and light shaded regions show the 68\% and 95\% credible intervals, respectively. The light blue curve shows the pressure at which the optical depth reaches $\tau = 2/3$ as a function of wavelength (top axis) for the best-fit model with the \citet{Guillot_2010} profile. The black dashed and dotted lines show the 1D-RCTE models with and without TiO and VO opacities, respectively (Section~\ref{subsubsec:thermal}). (c) Vertical volume mixing ratio profiles of the chemical species computed from the retrieved elemental abundances and \textit{T}--\textit{P} profile with the \citet{Guillot_2010} profile. The solid lines show the medians, and the shaded regions show the 68\% credible intervals. V and $\rm ^{13}CO$, for which only an upper limit is obtained, are not shown.}
\label{fig:Retrieval_Summary}
\end{figure*}

Table~\ref{tab:retrieval} summarizes the retrieved posterior values, and Figure~\ref{fig:Retrieval_Summary} shows the best-fit spectrum, the retrieved \textit{T}--\textit{P} profile, and the vertical abundance profiles of the chemical species. The corner plots of the posterior distributions are shown in Figure~\ref{fig:corner_plots} in Appendix~\ref{app:Ancillary_data}. When the best-fit model is removed from the data, the cross-correlation signals of all detected and tentatively detected species vanish (Figure~\ref{fig:SNR_KpVsys_map_residual}), indicating that the retrieved model adequately accounts for the observed planetary signal. We retrieve an inverted \textit{T}--\textit{P} profile, in which the temperature increases with altitude between $\sim$100 and $\sim$1\,mbar.\par
We find that the volatile elements, C and O, are both depleted relative to the stellar metallicity ([M/H] $= 0.23 \pm 0.06$; \citealt{Ramler_2026}). In contrast, the abundances of the refractory elements show diversity, ranging from super-solar to sub-solar values depending on the element.\par
The posterior distribution of $M_{\rm p}$ is nearly identical to its prior, indicating that our data are insensitive to the planetary mass. The retrieved $K_\mathrm{p}$ ($\approx 199.6$\,km\,s$^{-1}$) is offset by $-4.2$\,km\,s$^{-1}$ from the value derived from the system parameters ($203.8^{+9.4}_{-10.4}$\,km\,s$^{-1}$; Table~\ref{tab:system}), well within its uncertainty. The retrieved $v \sin i$ of $6.50^{+0.35}_{-0.27}$\,km\,s$^{-1}$ exceeds the value of 5.1\,km\,s$^{-1}$ expected for a tidally locked planet, but is close to the velocity resolution of IGRINS-2 ($R \sim 45,000$, corresponding to $\sim$6--7\,km\,s$^{-1}$). Using injection-recovery tests, we confirm that our data can accurately recover $v \sin i$ down to $\sim$2.5\,km\,s$^{-1}$. Therefore, the $v \sin i$ faster than that expected from tidal locking is likely significant. However, our assumptions of a Gaussian line spread function (LSF) with a constant full width at half maximum (FWHM) and of a rigidly rotating, uniformly bright disk for the rotation kernel require caution in interpreting this result. A detailed investigation of the origin of this broadening is beyond the scope of this paper and will be addressed in future work.\par
Our results are robust against the assumed shape of the \textit{T}--\textit{P} profile, including the \citet{Madhu_Seager_2009} profile and the flexible \textit{T}--\textit{P} profile of \citet{Pelletier_2021} (Figures~\ref{fig:Retrieval_Summary} and \ref{fig:corner_plots}). The results obtained with three and four removed singular vectors (SVs) are also nearly identical. With five or six removed SVs, however, the \textit{T}--\textit{P} profile shifts to higher temperatures by $\sim$150--250\,K with a nearly unchanged inversion contrast, and the abundances of the refractory elements decrease accordingly, so that [O/R] and [C/R] increase by $\sim$0.3\,dex ($\sim$1.5$\sigma$). This shift follows the degeneracy between temperature and refractory abundances: because the near-infrared atomic lines arise from highly excited levels, a hotter profile with lower abundances produces similar line strengths. Mg/Si and Fe/Si are unaffected (within 0.05\,dex), and Al, Ca, and Ti remain depleted relative to Si, although with larger uncertainties, whereas Cr and Sc become more abundant relative to Si by $\sim$0.4--0.7\,dex. To test whether this shift arises from the SVD filtering of the planetary signal, we performed an injection--recovery test, in which the best-fit model was removed from the data and injected again at $v_{\rm sys}$ shifted by $-100$\,km\,s$^{-1}$. The injected parameters were recovered within $\sim$2$\sigma$ for three to six removed SVs, with differences among them much smaller than those seen in the data (e.g., $\lesssim$0.15\,dex in [O/R] and [C/R]). Thus, the SVD filtering does not bias the retrieved parameters, and the shift seen in the data likely arises from residual systematics or noise. We adopt four SVs as our fiducial choice and discuss the effect of this choice in Section~\ref{subsec:planet_formation}.

\section{Discussion}\label{sec:Discussion}
\subsection{Comparison with Previous Observations of TOI-1518~b}\label{subsec:previous}
Our detections confirm and extend previous observations of TOI-1518~b. In dayside emission, \citet{Petz_2025} detected Fe~\textsc{i} using LBT/PEPSI, along with tentative signals of Mg~\textsc{i} and Ni~\textsc{i}, \citet{Finnerty_2026} detected CO using Keck-II/KPIC, and \citet{Deibert_2026} detected Fe~\textsc{i} and CO, with evidence for Mg~\textsc{i} and Si~\textsc{i}, using CFHT/SPIRou. We confirm the detections of Fe~\textsc{i} and CO, the latter at higher significance. We also detect Mg~\textsc{i} and Si~\textsc{i}, for which only tentative signals or evidence were previously reported. We do not detect the Ni~\textsc{i} signal tentatively found by \citet{Petz_2025} in the optical, which is likely due to the limited strength of its lines in the near-infrared (see Figure~\ref{fig:Retrieval_Summary}). \citet{Finnerty_2026} found the $K$-band spectrum to be dominated by CO emission, with only weak H$_2$O features; our detections of H$_2$O and OH are thus, to our knowledge, the first for this planet. In transmission, Fe~\textsc{i} has been detected with LDT/EXPRES \citep{Cabot_2021}, LBT/PEPSI \citep{Basinger_2025}, and Gemini-North/MAROON-X \citep{Simonnin_2025}, and Na~\textsc{i}, Mg~\textsc{i}, Si~\textsc{i}, Ca~\textsc{i}, Ti~\textsc{i}, V~\textsc{i}, and Cr~\textsc{i} have also been detected by \citet{Simonnin_2025}. Our detections of Mg~\textsc{i}, Si~\textsc{i}, Ti~\textsc{i}, and Fe~\textsc{i} in emission, together with their detections in transmission, indicate that these atoms are present across different regions of the atmosphere of TOI-1518~b, spanning both the dayside and the terminator as well as a range of pressure levels. Our tentative signal of Cr~\textsc{i} is also consistent with its detection in transmission \citep{Simonnin_2025}. Notably, our detection of Al~\textsc{i} is, to our knowledge, only the second detection of this species in an exoplanet atmosphere, following that in the dayside of HAT-P-70~b by \citet{Guo_2026}.\par
Our retrieved abundances are broadly consistent (within $\sim$1--2$\sigma$) with those retrieved by \citet{Finnerty_2026} from Keck/KPIC $K$-band observations, who obtained [C/H] $= 0.7^{+0.7}_{-0.9}$, [O/H] $= 0.8^{+0.6}_{-1.1}$, and [M/H] $= -1.0^{+1.0}_{-0.7}$, where [M/H] scales the abundances of all elements other than H, He, C, and O. \citet{Deibert_2026} also retrieved the dayside composition from CFHT/SPIRou observations and obtained super-solar C and O ([C/H] = $1.35^{+0.47}_{-0.48}$ and [O/H] = $1.78^{+0.54}_{-0.75}$), with the volatiles enriched relative to the refractory elements, defined as the sum of Fe, Mg, and Si ([O/R] = $0.77^{+0.38}_{-0.43}$ and [C/R] = $0.41^{+0.21}_{-0.24}$); these ratios differ from ours by $\sim$3$\sigma$ (Table~\ref{tab:retrieval}). Because H$_2$O and OH were not detected in their data, their O abundance is constrained mainly by CO, whereas our detections of H$_2$O, OH, and multiple refractory species directly constrain both O and R. Similar discrepancies have been reported for WASP-121\,b: Gemini-South/IGRINS \citep{Smith2024_wasp121b} and panchromatic JWST observations \citep{Kahle_2026} indicate a super-stellar R/V, whereas ESPRESSO and CRIRES$^{+}$ \citep{Pelletier_2025} and JWST/NIRISS \citep{Pelletier_2026_wasp121b} suggest that volatiles are enriched relative to refractories. These cases show that R/V inferred from different data sets and analyses can differ substantially.\par

\subsection{Thermal Inversion}\label{subsec:dayside}\label{subsubsec:thermal}
The retrieved inversion is consistent with previous dayside observations of TOI-1518~b, which indicated a thermal inversion from the emission lines of Fe~\textsc{i} in the optical \citep{Petz_2025}, CO in the $K$ band \citep{Finnerty_2026}, and Fe~\textsc{i} and CO in the near-infrared \citep{Deibert_2026}. It is also similar to the dayside thermal inversions retrieved for other ultra-hot Jupiters at comparable equilibrium temperatures, such as KELT-20\,b ($T_\mathrm{eq}\approx2250$\,K; \citealt{Yan_2022}), WASP-121\,b ($\approx$2360\,K; \citealt{Kahle_2026}), HAT-P-70\,b ($\approx$2590\,K; \citealt{Guo_2026}), MASCARA-1\,b ($\approx$2590\,K; \citealt{Kanumalla_2026}), and WASP-189\,b ($\approx$2640\,K; \citealt{Sanchez_2026}). TiO and VO have long been proposed as the main absorbers that drive thermal inversions in highly irradiated giant planets \citep{Hubeny_2003, Fortney_2008}. To examine whether the inversion retrieved for TOI-1518~b requires these molecules, we compare the retrieved \textit{T}--\textit{P} profile with one-dimensional radiative-convective-thermochemical equilibrium (1D-RCTE) models computed with \texttt{ScCHIMERA} \citep{Piskorz_2018, Arcangeli_2018, Mansfield_2018} (Figure~\ref{fig:Retrieval_Summary}b). The models adopt the elemental abundances of the fiducial retrieval, with V set to its 2$\sigma$ upper limit, and a heat redistribution factor of $f = (T_{\rm day}/T_{\rm eq})^4 = 2.2$ \citep{Fortney_2005}, following the trend with equilibrium temperature predicted by \citet{Parmentier_2021}, as in \citet{Smith2024_wasp121b}. The 1D-RCTE profile reproduces the thermal inversion and agrees with the retrieved profile at $10^{-3}$--$10^{-1}$\,bar, where our observations are most sensitive. Removing TiO and VO from the model changes the temperature by $\lesssim$80\,K and leaves the inversion essentially unchanged. In the model, TiO and VO are scarce in the photosphere, with volume mixing ratios of $\sim$$10^{-9}$ and $\lesssim$$10^{-10}$ at $10^{-2}$\,bar, respectively, as expected for ultra-hot Jupiters in which these molecules are thermally dissociated \citep{Lothringer_2018}. This is consistent with the picture that, in ultra-hot Jupiters, absorption of stellar radiation by atomic metals and H$^-$, together with reduced cooling due to the dissociation of H$_2$O, can produce thermal inversions without TiO and VO \citep{Lothringer_2018}. Additional 1D-RCTE models show that the inversion persists when the opacities of atoms and ions, SiO, H$^-$, or TiO/VO are individually removed, and disappears only when all of these shortwave absorbers are removed and the thermal dissociation of H$_2$O is suppressed. The inversion is thus maintained by the combined shortwave absorption of multiple species, together with the reduced cooling due to H$_2$O dissociation, as expected for ultra-hot Jupiters around early-type stars \citep{Lothringer_2018, Lothringer_2019}.\par
OH is produced by the thermal dissociation of H$_2$O, which is efficient in the hot, inverted upper atmosphere; in the retrieved chemical-equilibrium model, OH becomes more abundant than H$_2$O there (Figure~\ref{fig:Retrieval_Summary}c). OH has also been detected together with H$_2$O on the daysides of other ultra-hot Jupiters, including WASP-33\,b \citep{Nugroho_2021, Finnerty_2023, Choi_2025, Choi_2026}, WASP-18\,b \citep{Brogi_2023}, WASP-121\,b \citep{Smith2024_wasp121b, Bazinet_2025}, MASCARA-1\,b \citep{Kanumalla_2026}, and WASP-189\,b \citep{Sanchez_2026}. \citet{Bazinet_2025} showed that the OH/H$_2$O ratio among these planets increases with equilibrium temperature, as expected from thermal dissociation, and TOI-1518\,b adds another planet to this sample.\par


\subsection{Partial Cold Trapping}
\label{subsec:cold_trap}
\subsubsection{Depletion Pattern of Refractory Elements}\label{subsubsec:depletion}
As described in Section~\ref{subsec:retrieval}, the abundances of the refractory elements vary from element to element. Because the retrieved elemental abundances are strongly correlated with each other (see Figure~\ref{fig:corner_plots}), we compute the abundance of each element relative to Si, [X/Si], from the posterior samples, which largely cancels out these correlations. In Figure~\ref{fig:cold_trap} (a), we plot [X/Si] as a function of the 50\% condensation temperature in a proto-solar disk at a total pressure of $10^{-4}$\,bar reported by \citet{Wood_2019}, an updated version of \citet{Lodders_2003}. Figure~\ref{fig:cold_trap}(a) shows that, except for Na, the elements with condensation temperatures similar to that of Si (Mg, Cr, Fe, Co, and Ni) have abundances comparable to Si within $\sim$0.3\,dex. In contrast, the more refractory Ca and Ti are depleted relative to Si by $\sim$0.5--0.7\,dex at the 2--3$\sigma$ level for all three \textit{T}--\textit{P} parameterizations. Al and Sc are also lower than Si in all three parameterizations, but only at the $\sim$1$\sigma$ level. This trend is suggestive of cold trapping \citep{Parmentier_2013, Mikal-Evans_2022, Hoeijmakers_2024}. We note that the condensation temperatures of \citet{Wood_2019} assume a solar-composition gas, and the condensation sequence in TOI-1518\,b may differ from it (Section~\ref{subsubsec:cold_trap_location}). In particular, because O is depleted in TOI-1518\,b, the condensation of oxides is suppressed relative to that of metallic Fe, which may explain the slightly lower abundance of Fe (by 0.1--0.3\,dex) relative to Si. We note, however, that these species are only partially depleted, rather than completely absent as found by \citet{Pelletier_2024} for WASP-76\,b ($T_\mathrm{eq} \approx 2160$\,K). Such partial cold trapping has also been reported for WASP-121\,b \citep[$\approx$2360\,K;][]{Hoeijmakers_2024, Pelletier_2026_wasp121b}, HAT-P-70\,b \citep[$\approx$2560\,K;][]{Guo_2026, Sun_2026}, and WASP-189\,b \citep[$\approx$2640\,K;][]{Pelletier_2026_wasp189b}, whereas no clear evidence of cold trapping has been found for MASCARA-1\,b \citep[$\approx$2590\,K;][]{Guo_2024, Kanumalla_2026}. Population studies suggest that Ti depletion becomes weaker with increasing temperature, from $\lesssim$1\% of the expected abundance for WASP-76\,b to $\sim$10--100\% for planets with $T_\mathrm{eq} \gtrsim 2400$\,K \citep{Pelletier_2026_wasp189b}. The depletion of Ti by $\sim$0.5\,dex ($\sim$30\%) in TOI-1518\,b ($T_\mathrm{eq} \approx 2490$\,K) is consistent with this trend, and with the detection of Ti~\textsc{i} in its transmission spectrum \citep{Simonnin_2025, Prinoth_2026}.\par
\subsubsection{Cold-trap Retrieval}\label{subsubsec:cold_trap_retrieval}
To quantitatively measure the cold trapping, we perform an additional retrieval using \texttt{FastChem Cond} \citep{Kitzmann2024} with the condensate data distributed with the code (\texttt{logK\_condensates.dat}). In this retrieval, we parameterize the bulk elemental abundances of carbon, oxygen, and the refractory elements as [C/H]$_{\rm bulk}$, [O/H]$_{\rm bulk}$, and [R/H]$_{\rm bulk}$, respectively, and remove the condensed fraction of each element from the gas phase. Here, ``bulk'' refers to the composition of the deep atmosphere unaffected by cold trapping, which we assume to represent that of the envelope. We treat Na, Co, Ni, V, Sc as separate free parameters, independent of [R/H]$_{\rm bulk}$, for the following reasons. Na has a much lower 50\% condensation temperature (1035\,K) than the other refractory elements ($\gtrsim$1290\,K; \citealt{Wood_2019}) and is therefore not expected to be cold-trapped, but it is depleted, suggesting that its depletion is caused by processes other than cold trapping (see Section \ref{subsec:planet_formation}). \texttt{FastChem Cond} treats each condensate as a pure phase with a fixed stoichiometry (e.g., Al$_2$O$_3$, CaTiO$_3$, MgSiO$_3$, Mg$_2$SiO$_4$, and metallic Fe) and does not include solid solutions or alloys. In a solar-composition gas, however, V and Sc condense mainly as trace components dissolved in CaTiO$_3$ (perovskite), and Co and Ni as alloys with Fe \citep{Wood_2019}, which cannot be described in this framework. Indeed, Co and Ni are retrieved to be enriched relative to Fe by $\sim$0.4\,dex (Table~\ref{tab:retrieval}), which cannot be produced by condensation, because they condense together with or slightly before Fe \citep{Lodders_2003}. Moreover, the condensate data distributed with the code contain no Sc-bearing species. Although Cr also condenses as an alloy with Fe \citep{Wood_2019}, we include it in the refractory elements because it is not significantly depleted relative to Si.\par

The abundances of the depleted elements carry information on the saturation vapor pressures at the temperature and pressure where cold trapping occurs. We do not use the rain-out scheme of \texttt{FastChem Cond}, which removes condensates successively upward along the \textit{T}--\textit{P} profile and thus yields vertically varying abundances, because our data are not sensitive enough to constrain such vertical variations. Instead, we assume vertically uniform gas-phase elemental abundances, determined by the local equilibrium condensation of the bulk gas at a single effective point with temperature $T_{\rm cond}$ and pressure $P_{\rm cond}$, which need not lie on the retrieved dayside \textit{T}--\textit{P} profile. The gas-phase chemistry in each layer, including thermal ionization, is then computed with \texttt{FastChem} using these abundances. If the photospheric gas were simply set by the saturation vapor pressures at ($T_{\rm cond}$, $P_{\rm cond}$), however, the observed moderate depletion of Al, Ca, and Ti could not be reproduced: because the saturation vapor pressures depend steeply on temperature, a change of only a few tens of kelvin in $T_{\rm cond}$ changes the gas-phase abundances by orders of magnitude, so that these elements are either almost fully removed or hardly depleted at all. We therefore assume that the observed gas is a mixture of bulk gas and gas that has been depleted down to saturation at the cold trap, and introduce a cold-trapping efficiency $\eta$, the fraction of the latter component:
\begin{equation}\label{eq:cond}
\begin{aligned}
\left( \frac{n_{\rm X}}{n_{\rm H}} \right)_{\rm gas}
&= (1-\eta) \left( \frac{n_{\rm X}}{n_{\rm H}} \right)_{\rm bulk}
 + \eta \left( \frac{n_{\rm X}}{n_{\rm H}} \right)_{\rm sat} \\
&= \left( \frac{n_{\rm X}}{n_{\rm H}} \right)_{\rm bulk} \left( 1 - \eta \, f_{\rm X, cond} \right),
\end{aligned}
\end{equation}
where $(n_{\rm X}/n_{\rm H})_{\rm bulk}$ is the bulk abundance of element X, $(n_{\rm X}/n_{\rm H})_{\rm sat}$ is its gas-phase abundance after equilibrium condensation at $T_{\rm cond}$ and $P_{\rm cond}$, and $f_{\rm X, cond} = 1 - (n_{\rm X}/n_{\rm H})_{\rm sat}/(n_{\rm X}/n_{\rm H})_{\rm bulk}$ is the condensed fraction, computed with \texttt{FastChem Cond}. The limit $\eta = 1$ corresponds to a complete cold trap, and $\eta = 0$ to no cold trap. We discuss the interpretation of $\eta$ in Section \ref{subsubsec:cold_trap_efficiency}. The other parameters, namely the \textit{T}--\textit{P} profile parameters, the velocity parameters, and the error-scaling parameter, are the same as those described in Section~\ref{subsec:retrieval}. For $T_{\rm cond}$ above the onset of condensation, no element condenses, and the model reduces exactly to the case without cold trapping ($\eta = 0$), irrespective of $\eta$ and $P_{\rm cond}$. To separate the two hypotheses, we define the cold-trapping model by restricting the prior to the region of the parameter space in which at least one refractory element condenses ($f_{\rm X, cond} > 0.01$), which occupies 36\% of the original prior volume, and divide the evidence by this fraction so that the prior is normalized within this region. This model is favored over the model without cold trapping, which we retrieve separately with $\eta = 0$, by $\Delta \ln Z = 2.5$, corresponding to positive evidence \citep{Kass_Raftery_1995}. Its posterior agrees within 0.1$\sigma$ with that obtained by restricting the posterior of a retrieval without this prior restriction to the same region. Assuming that the depletion is caused by cold trapping, we obtain $\eta = 0.58^{+0.11}_{-0.16}$. Hereafter, we discuss the posterior of this cold-trapping model, which is summarized in Table~\ref{tab:retrieval} together with the priors.\par

\subsubsection{Location of the Cold Trap}\label{subsubsec:cold_trap_location}
\begin{figure*}
\centering
\includegraphics[width=\textwidth]{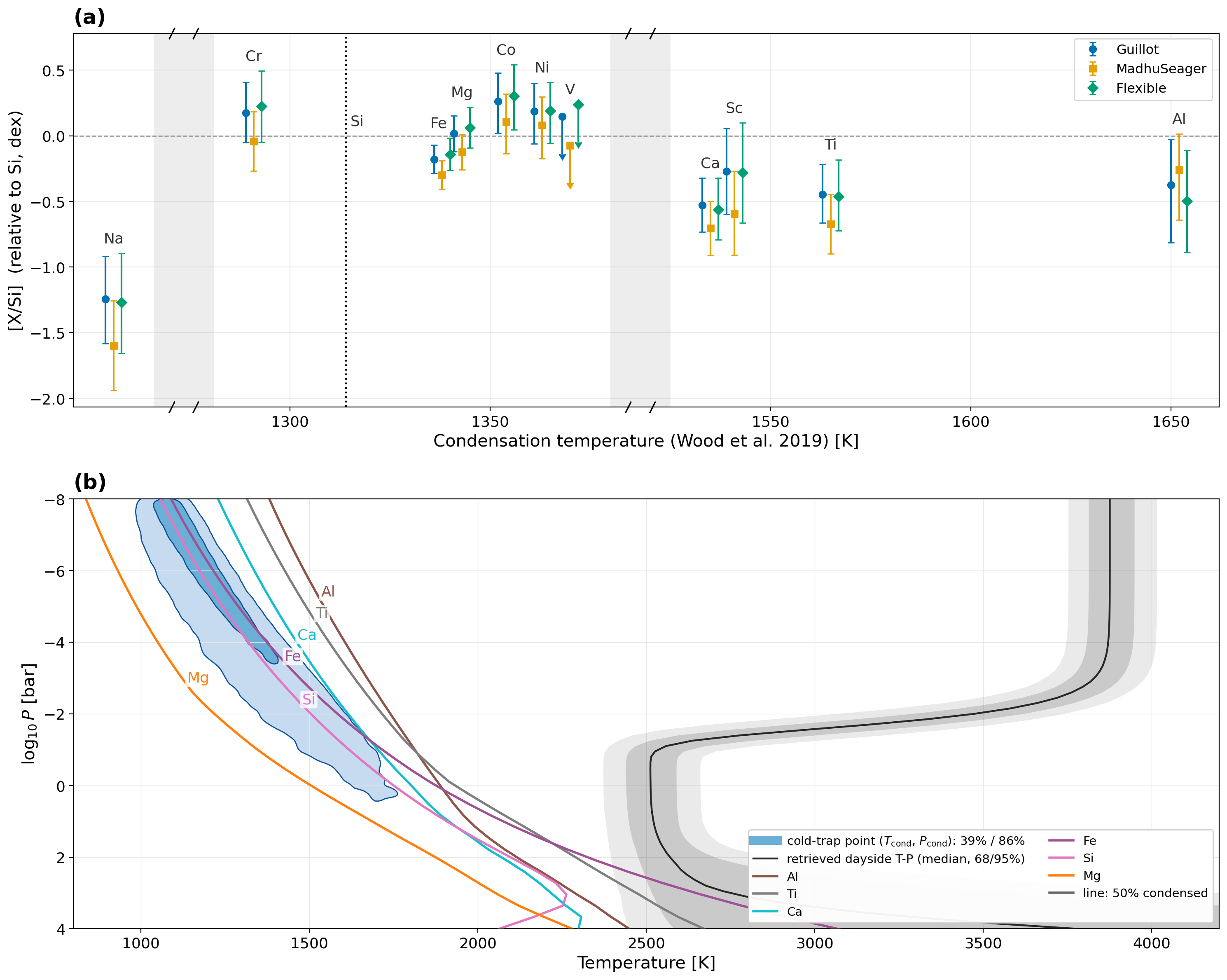}
\caption{
(a) Elemental abundances relative to Si, [X/Si], as a function of the 50\% condensation temperature in a protoplanetary disk \citep{Wood_2019}, retrieved with three different \textit{T}--\textit{P} parameterizations (Guillot, Madhusudhan \& Seager, and flexible). The vertical dotted line marks the condensation temperature of Si.
(b) Posterior distribution of the cold-trap temperature and pressure ($T_{\rm cond}$, $P_{\rm cond}$; blue, 39\% and 86\% credible regions, corresponding to 1$\sigma$ and 2$\sigma$ in two dimensions) from the cold-trap retrieval (with the prior restricted to solutions with condensation; Section~\ref{subsubsec:cold_trap_retrieval}), compared with the retrieved dayside \textit{T}--\textit{P} profile (black line and gray shading; median and 68\%/95\% intervals). Colored lines show where 50\% of each element is in the condensed phase in chemical equilibrium, computed with \texttt{FastChem Cond} \citep{Kitzmann2024} for the posterior-median bulk composition. 
}
\label{fig:cold_trap}
\end{figure*}

Figure~\ref{fig:cold_trap}(b) compares the posterior of $T_{\rm cond}$ and $P_{\rm cond}$ with the 50\% condensation curves of the individual elements and the retrieved dayside \textit{T}--\textit{P} profile (see Figure~\ref{fig:corner_plots_EQcond} in Appendix~\ref{app:Ancillary_data} for the full posterior). We note that the condensation temperatures of \citet{Wood_2019} shown in
Figure~\ref{fig:cold_trap}(a) are computed for a solar-composition gas. In TOI-1518\,b, O is
depleted relative to the refractory elements (Section~\ref{subsec:planet_formation}), which limits their
condensation as oxides. The condensation sequence for the retrieved bulk
composition therefore differs from that of \citet{Wood_2019}. Because the condensation curves run nearly parallel in the \textit{T}--\textit{P} plane, $T_{\rm cond}$ and $P_{\rm cond}$ are strongly degenerate along them. This degeneracy is broken at high pressures by Fe, whose curve crosses those of Ca and Al at $\sim$0.1--1\,bar; at higher pressures, Fe would condense before Ca and Al, contrary to the observed pattern. The two-dimensional 86\% credible region is thus confined to $T_{\rm cond} \lesssim 1750$\,K and $P_{\rm cond} \lesssim 3$\,bar, and, over the pressure range probed by our observations ($\sim$10$^{-3}$--0.1\,bar), is colder than the dayside $T$--$P$ profile. Although our data do not constrain the dayside profile at $P \lesssim 10^{-3}$\,bar, a cold trap at such low pressures would lie above the photosphere and thus could not deplete the elements in the region probed by our observations. These results disfavor both a dayside and a deep vertical cold trap \citep[e.g.,][]{Spiegel_2009} and suggest cold trapping on the nightside \citep[e.g.,][]{Parmentier_2013}. The allowed cold-trap temperatures are consistent with the nightside brightness temperature of $1700^{+700}_{-1200}$\,K derived from the TESS phase curve observation \citep{Cabot_2021}, as well as with the nightside brightness temperatures of $\sim$1000--1500\,K measured from Spitzer phase curves of other ultra-hot Jupiters with comparable equilibrium temperatures \citep[e.g.,][]{Keating_2019, Beatty_2019, Dang_2025}.\par

\begin{figure*}
\centering
\includegraphics[width=0.75\textwidth]{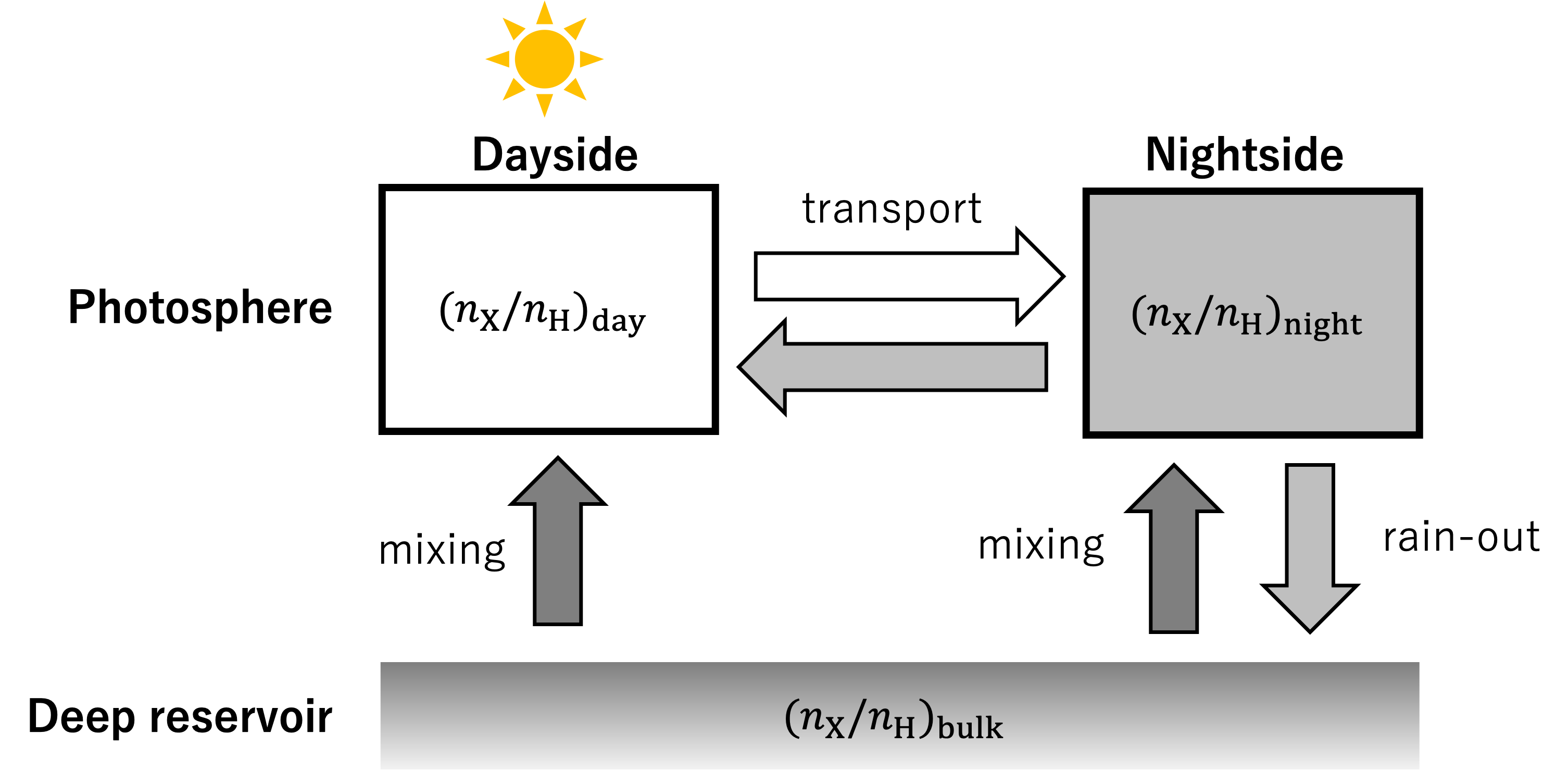}
\caption{Schematic of the two-box model. The photosphere is divided into dayside and nightside boxes with gas-phase abundances $(n_{\rm X}/n_{\rm H})_{\rm day}$ and $(n_{\rm X}/n_{\rm H})_{\rm night}$, overlying a large deep reservoir with the bulk composition $(n_{\rm X}/n_{\rm H})_{\rm bulk}$. The two boxes exchange material by horizontal transport on a timescale $\tau_{\rm hor}$, and each exchanges material with the deep reservoir by mixing on a timescale $\tau_{\rm mix}$. On the nightside, condensates formed at the cold trap rain out on a timescale $\tau_{\rm rain}$ and re-evaporate in the deep reservoir, so that its composition is maintained.}
\label{fig:box_model}
\end{figure*}

\subsubsection{Cold-trapping Efficiency}\label{subsubsec:cold_trap_efficiency}
\begin{figure}
\centering
\includegraphics[width=\columnwidth]{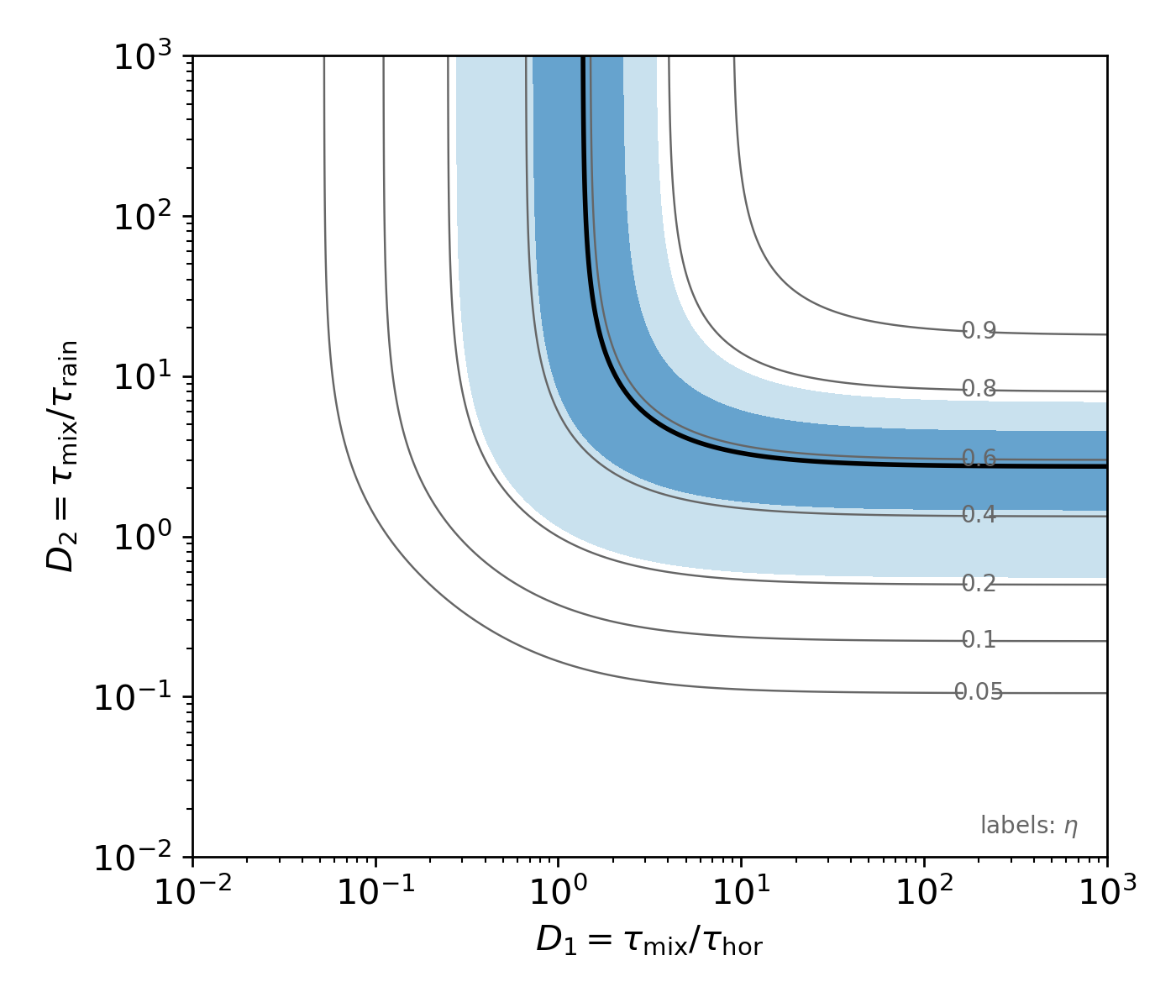}
\caption{Cold-trapping efficiency $\eta$ of the two-box model (Equation~\ref{eq:eta}) as a function of $D_1 = \tau_{\rm mix}/\tau_{\rm hor}$ and $D_2 = \tau_{\rm mix}/\tau_{\rm rain}$ (gray contours, labeled with $\eta$). The black line shows the posterior median of $\eta$, and the dark and light blue regions show its 68\% and 95\% credible intervals.}
\label{fig:eta_D1D2}
\end{figure}

To interpret the retrieved cold-trapping efficiency $\eta$, we consider the simple box model illustrated in Figure~\ref{fig:box_model}. We divide the photosphere into dayside and nightside boxes of equal mass, overlying a large deep reservoir with the bulk composition. The two boxes exchange material by horizontal transport on a timescale $\tau_{\rm hor}$, and each exchanges material with the deep reservoir by vertical mixing on a timescale $\tau_{\rm mix}$. Condensation occurs only on the nightside, where condensates rain out on a timescale $\tau_{\rm rain}$ and re-evaporate in the deep reservoir. Writing $x_i \equiv (n_{\rm X}/n_{\rm H})_i$, the steady state of the two boxes is given by
\begin{equation}\label{eq:steady}
\begin{aligned}
\frac{x_{\rm bulk} - x_{\rm day}}{\tau_{\rm mix}} + \frac{x_{\rm night} - x_{\rm day}}{\tau_{\rm hor}} &= 0, \\
\frac{x_{\rm bulk} - x_{\rm night}}{\tau_{\rm mix}} + \frac{x_{\rm day} - x_{\rm night}}{\tau_{\rm hor}} - \frac{x_{\rm night} - x_{\rm sat}}{\tau_{\rm rain}} &= 0.
\end{aligned}
\end{equation}
Identifying the observed dayside abundance $x_{\rm day}$ with Equation~(\ref{eq:cond}) yields
\begin{equation}
\eta = \frac{D_1 D_2}{D_1(2+D_2) + 1 + D_2},
\label{eq:eta}
\end{equation}
where $D_1 \equiv \tau_{\rm mix}/\tau_{\rm hor}$ and $D_2 \equiv \tau_{\rm mix}/\tau_{\rm rain}$.
Figure~\ref{fig:eta_D1D2} shows $\eta$ as a function of $D_1$ and $D_2$. Our constraint on $\eta$ requires $D_1 \gtrsim 0.7$ and $D_2 \gtrsim 1.5$ (0.3 and 0.5 at 95\% credibility). Vertical mixing must therefore be comparable to or less efficient than the horizontal circulation; otherwise, the gas depleted on the nightside would be replenished from the deep reservoir before being transported to the dayside. In addition, the sedimentation of condensates on the nightside must be at least as fast as mixing. Since $\tau_{\rm rain} \sim H/v_{\rm sed}$ and $\tau_{\rm mix} \sim H/w_{\rm mix}$, where $H$ is the scale height, $v_{\rm sed}$ is the sedimentation velocity, and $w_{\rm mix}$ is the characteristic vertical mixing velocity, $D_2$ approximately corresponds to the sedimentation efficiency $f_{\rm sed}$ of \citet{Ackerman_2001}, and our constraint thus suggests $f_{\rm sed} \gtrsim 1$.\par

Finally, we note several caveats of our model. First, we assume that condensation and rain-out occur at a single point ($T_{\rm cond}$, $P_{\rm cond}$). In reality, the gas cools gradually as it flows from the dayside to the nightside, so that the species with the highest condensation temperatures condense and rain out first, and the elements locked in these condensates are no longer available for subsequent condensation. Therefore, the condensates computed in our equilibrium calculation may differ from the actual mineral assemblage. For example, our calculation places Al mainly in Ca$_2$Al$_2$SiO$_7$ (gehlenite) and MgAl$_2$O$_4$ (spinel) rather than in Al$_2$O$_3$ (corundum), which would condense first in a sequentially cooling gas. Second, we neglect nucleation and assume that condensates form as soon as the temperature drops below the condensation temperature. In practice, the formation of condensates may require significant supersaturation \citep[e.g.,][]{Helling_2006, Gao_2020}, in which case condensation occurs at temperatures lower than the equilibrium condensation temperature. The constraint on $T_{\rm cond}$ may therefore overestimate the actual temperature of the cold trap. 

\subsection{Implication for the Formation History of TOI-1518~b}
\label{subsec:planet_formation}
\subsubsection{Constraints on the Accreted Solids and Gas}\label{subsubsec:solids_gas}
\begin{figure*}[ht!]
\plotone{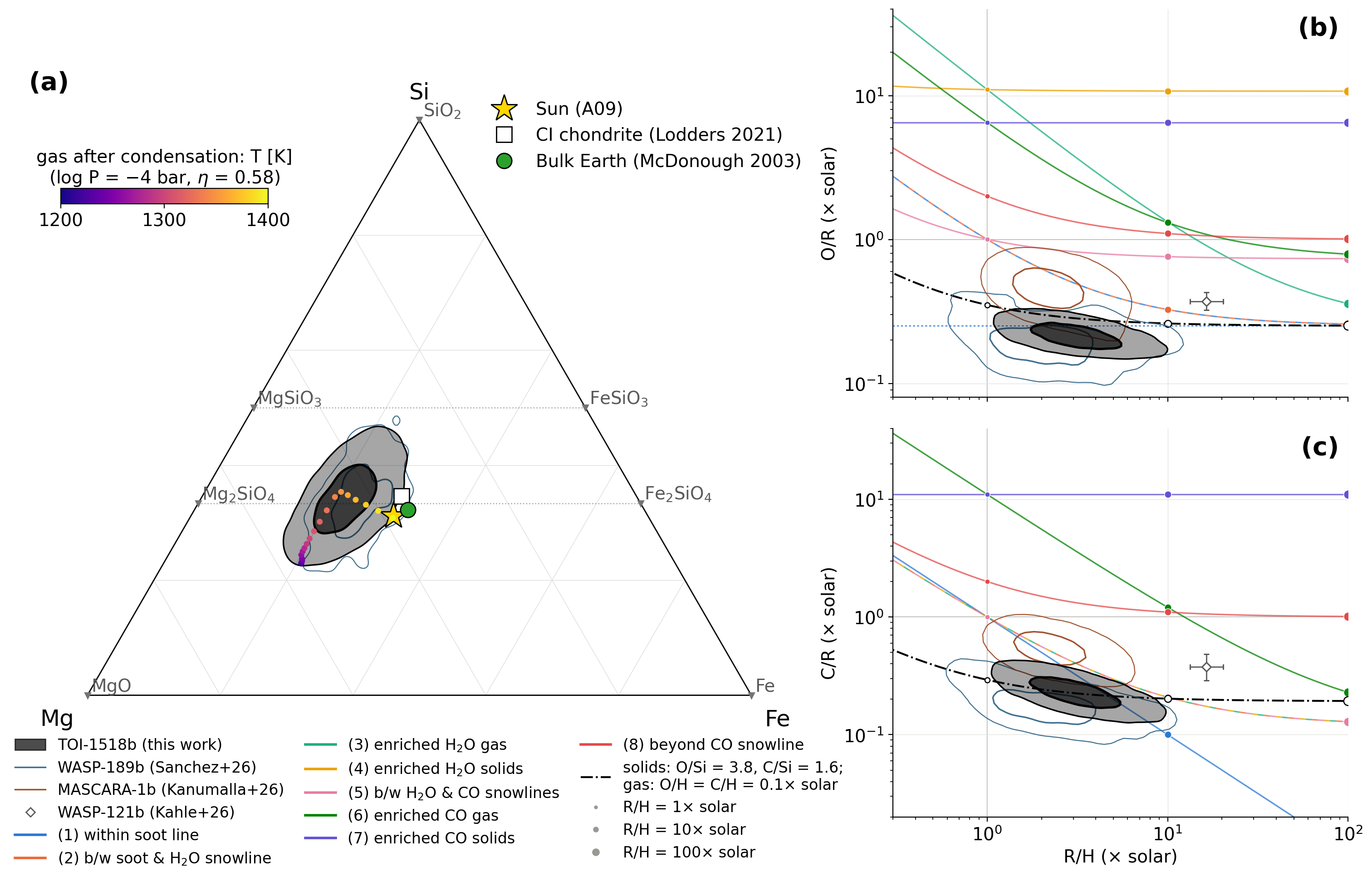}
\caption{Composition of TOI-1518\,b compared with other planets and formation models. (a) Relative abundances of Mg, Si, and Fe (by number) of TOI-1518\,b (black), retrieved with the equilibrium-chemistry model without condensation (EQ), i.e., the photospheric gas-phase abundances not corrected for cold trapping, and WASP-189\,b \citep[blue;][]{Sanchez_2026}, compared with the Sun \citep{Asplund_2009}, CI chondrites \citep{Lodders_2021}, and the bulk Earth \citep{McDonough_2003}. Gray triangles mark the stoichiometries of representative minerals. Colored dots show the gas composition after equilibrium condensation at $\log P = -4$ and $\eta = 0.58$ as a function of temperature. (b) O/R and (c) C/R versus R/H, all relative to solar values. For TOI-1518\,b, these panels show the bulk abundances corrected for cold trapping, derived from the EQcond retrieval (Section~\ref{subsec:cold_trap}). In addition to TOI-1518\,b and WASP-189\,b, we show MASCARA-1\,b \citep[brown;][]{Kanumalla_2026} and WASP-121\,b \citep[open diamond;][]{Kahle_2026}. Colored lines show the predictions of \citet{Chachan_2023} for accretion in different disk regions, numbered as in their work; overlapping tracks are drawn as multicolored dashed lines. Dots on the tracks mark R/H = 1, 10, and 100 times solar. The dotted horizontal line in (b) indicates the O/R of the rocky solids assumed by \citet{Chachan_2023}. The dash-dotted lines show a model in which solids with O/Si = 3.8 and C/Si = 1.6 are accreted together with gas depleted in C and O to 0.1 times solar. Contours indicate the 1$\sigma$ and 2$\sigma$ credible regions.}
\label{fig:composition_to_formation}
\end{figure*}

The retrieved elemental abundances carry information on the composition of the solids accreted by the planet during its formation. Figure~\ref{fig:composition_to_formation}~(a) shows the retrieved relative abundances of Fe, Mg, and Si in a ternary diagram. The Mg/Si ratio, [Mg/Si]~$= +0.02 \pm 0.14$, is comparable to those of the Sun \citep{Asplund_2009}, the bulk Earth ($-0.05$; \citealt{McDonough_2003}), and CI chondrites ($-0.08$; \citealt{Lodders_2021}). Fe is slightly depleted from those values ([Fe/Si]~$= -0.18 \pm 0.11$, compared with $+0.01$ and $-0.05$ for the bulk Earth and CI chondrites, respectively), which can be explained by the rainout discussed in Section~\ref{subsec:cold_trap}. Our results are in remarkably good agreement with those for WASP-189\,b \citep[{[Mg/Si]~$= -0.01^{+0.14}_{-0.13}$} and {[Fe/Si]~$= -0.14^{+0.11}_{-0.12}$};][]{Sanchez_2026}. Together with the compositions of the polluted white dwarfs \citep[e.g.,][]{Zuckerman_2007, Xu_2019}, this suggests that rocky material has broadly similar compositions across planetary systems.\par

We compare [C/H]$_\mathrm{bulk}$, [O/H]$_\mathrm{bulk}$, and [R/H]$_\mathrm{bulk}$ derived in Section~\ref{subsec:cold_trap} with the framework of \citet{Chachan_2023}, which predicts the C, O, and R ratios in giant-planet envelopes as a function of the solid-to-gas accretion ratio and the accretion location (Figure~\ref{fig:composition_to_formation}b, c). Both C and O are strongly depleted relative to R ([C/R] = $-0.64^{+0.13}_{-0.12}$ and [O/R] = $-0.67^{+0.09}_{-0.08}$), whereas C/O ($0.59^{+0.08}_{-0.08}$) is consistent with the solar value of 0.55 \citep{Asplund_2009}. O in particular is inconsistent with all the predicted tracks. The closest is the track for accretion between the soot line and the H$_2$O snow line, where the soot line marks the irreversible destruction of refractory carbon in solids at $\gtrsim$500\,K \citep{Chachan_2023, Li_2021, Houge_2025}. Even this track overpredicts O. Accretion beyond the H$_2$O snow line would result in an even higher O/R, because H$_2$O ice is accreted together with the rocky material.\par

We examine whether this O depletion could be an artifact of our analysis. First, [O/H]$_\mathrm{bulk}$ already accounts for the O removed by rainout together with the condensates (Section~\ref{subsec:cold_trap}). Moreover, the retrieval without condensation (EQ) yields nearly identical ratios ([O/R] = $-0.69^{+0.12}_{-0.10}$, [C/R] = $-0.61^{+0.16}_{-0.15}$, and C/O = $0.66^{+0.07}_{-0.08}$; Table~\ref{tab:retrieval}). Although correcting for cold trapping increases both [O/H] and [R/H] by $\sim$0.1\,dex, mainly because O is removed together with the condensates, the ratios change by only $\lesssim$0.05\,dex because the most abundant refractory elements, Mg, Si, and Fe, are little depleted by cold trapping (Section~\ref{subsubsec:depletion}). Our conclusions on O/R and C/R therefore do not depend on the treatment of cold trapping. Second, we performed a free-chemistry retrieval in which the abundances of CO, OH, H$_2$O, Fe, Mg, and Si are free parameters with vertically constant mixing ratios. Because this retrieval does not include atomic O or ionized metals, its absolute O/R should be interpreted with caution; nevertheless, it also yields O/R well below the predicted tracks (Figure~\ref{fig:chachan_free_2col}), indicating that the O depletion is not an artifact of the chemical-equilibrium assumption.
Third, to assess the effect of horizontal temperature inhomogeneity, we divided the visible disk at $\mu = 0.7$ into central and outer regions of nearly equal projected area, each with its own $T$--$P$ profile. This two-column model increases [O/R] by only $\lesssim$0.1\,dex, and both results
remain more O-poor than the tracks of \citet{Chachan_2023} (Figure~\ref{fig:chachan_free_2col}). Fourth, removing five SVs shifts the solution along the degeneracy between temperature and refractory abundances (Section~\ref{subsec:retrieval}) and increases [O/R] by $\sim$0.3\,dex, but the result still lies below all the predicted tracks (Figure~\ref{fig:chachan_free_2col}). Non-LTE effects in ultra-hot Jupiters become important mainly at $P \lesssim 10^{-4}$\,bar \citep{Fossati_2021, Fossati_2025}, whereas our observations are primarily sensitive to pressures higher than $10^{-3}$\,bar (Figure~\ref{fig:Retrieval_Summary}). Photoionization could increase the electron density and hence the H$^-$ opacity \citep{Lavvas_2014}. However, Na and K are already largely thermally ionized on the dayside of TOI-1518\,b, and even fully ionizing them changes the continuum by only $\sim$10\,ppm ($\sim$1\%) at the shortest wavelengths of the $H$ band. Photons capable of ionizing Fe, Mg, and Si ($\lambda \lesssim 160$\,nm) are absorbed well above the layers probed by our observations \citep{Lavvas_2014}.\par

The observed O/R agrees within 1$\sigma$ with that of the dry solids assumed by \citet{Chachan_2023} inside the H$_2$O snow line (0.25 times solar). The discrepancy therefore arises not from the solids but from the O-bearing gas accreted along with them. O-poor gas is expected beyond the CO snow line, where both C and O are frozen out. However, the solids there are ice-rich, so the dry solids required by the observed O/R would have to be accreted inside the H$_2$O snow line. The planet would then need to accrete gas beyond the CO snow line and solids inside the H$_2$O snow line, which requires extremely long-distance migration. In contrast, when the drift and depletion of pebbles
are taken into account, O-poor gas can also arise even inside the H$_2$O snow line.
As the pebble flux declines, the volatiles that enriched the inner-disk gas are
gradually removed \citep{Bitsch_2023}, and depending on the disk
parameters, the gas-phase O/H can fall below the stellar value even inside the
H$_2$O snow line after $\sim$1--3\,Myr \citep{Ohno_2026}. Indeed, combining solids with the same O/Si as in \citet{Chachan_2023} with gas having 0.1 times the solar O/H reproduces the observed O/R (dash-dotted line in Figure~\ref{fig:composition_to_formation}b). This suggests that TOI-1518\,b accreted its envelope from inner-disk gas that had been depleted in volatiles after the pebble flux declined. Such depletion is expected in the late stage of disk evolution. Alternatively, a gap or pressure bump in the outer disk, opened for example by another giant planet, can block the inward drift of pebbles earlier and thus also make the inner-disk gas volatile-poor \citep{Kalyaan_2021, Kalyaan_2023}.\par

Explaining C requires solids that carry C. Because C in the gas resides mainly in CO and CO$_2$, accreting C from the gas would bring in comparable amounts of O. In a planet that accreted O-poor gas, C must therefore be supplied by solids. If the gas C/H is also 0.1 times solar, the observed C/R requires solids with C/Si $\approx$ 1.6 (dash-dotted line in Figure~\ref{fig:composition_to_formation}c). This value lies between those of CI chondrites ($\sim$0.8) and of refractory carbon in the interstellar medium and cometary dust ($\sim$4--5; e.g., \citealt{Bergin_2015, Bardyn_2017}). Although inner Solar System bodies, including CI chondrites, are broadly depleted in C, it remains unclear whether this depletion is set solely by irreversible sublimation at the soot line \citep{Li_2021, Houge_2025}, and solids in other planetary systems may have higher C/Si. We obtained a lower limit of $^{12}$C/$^{13}$C $> 71$ ($2\sigma$), which is consistent with both the Solar System value of 89 and the local interstellar value of $\sim$68 \citep{Milam_2005}, and thus cannot yet constrain the origin of C. Because C in solids and in volatile carriers may have different isotopic compositions \citep[e.g.,][]{Nomura_2023, Lee_2024, Bergin_2024}, more precise measurements may help reveal the origin of C in ultra-hot Jupiters.\par

Only the metallicity of TOI-1518 has been measured ([M/H] = 0.23; \citealt{Ramler_2026}). We therefore cannot exclude the possibility that the disk was intrinsically O-poor and reducing, so that the accreted solids contained less O than oxidized rock. Under such conditions, however, part of the Si enters the metal phase, as seen in enstatite chondrites, which would alter the Mg:Si:Fe ratio. The near-solar Mg:Si:Fe of TOI-1518\,b (Figure~\ref{fig:composition_to_formation}a) makes this possibility unlikely. Our results also suggest a depletion of Na, but Na~\textsc{i} is not firmly detected and its abundance could be underestimated owing to photoionization \citep{Lavvas_2014}; we therefore do not use Na in this discussion.

\subsubsection{Comparison with Other Planets}\label{subsubsec:comparison}

WASP-189\,b \citep{Sanchez_2026}, MASCARA-1\,b \citep{Kanumalla_2026}, and WASP-121\,b, whose O, C, and R abundances have been measured, all lie near the tracks for accretion inside the H$_2$O snow line (Figure~\ref{fig:composition_to_formation}). For WASP-121\,b, we adopt the results from the panchromatic JWST dayside spectrum \citep{Kahle_2026}, which are consistent with those of \citet{Smith2024_wasp121b} using Gemini-South/IGRINS (see Section~\ref{subsec:previous} for analyses suggesting a volatile-rich composition). MASCARA-1\,b and WASP-121\,b are consistent with the track for accretion between the soot line and the H$_2$O snow line, whereas WASP-189\,b, like TOI-1518\,b, requires O-poor gas. In contrast, the wide-orbit giant planets of HR\,8799 are enriched in C and O as well as S, which has been interpreted as accretion of both solids and volatile-enriched gas beyond the H$_2$O snow line \citep{Ruffio_2026, Xuan_2026}. This contrast likely reflects a difference in the accreted material.

Giant-planet formation inside the H$_2$O snow line has received little attention, because the low surface density of solids makes it difficult for cores to reach the critical mass for runaway gas accretion \citep[e.g.,][]{Pollack_1996, Ikoma_2000}. However, the formation of hot Jupiters inside the snow line, including in situ formation, is possible if the surface density of solids is sufficiently high \citep[e.g.,][]{Ida_Lin_2004, Lee_2014, Batygin_2016, Boley_2016, Bailey_2018}. The orbit of TOI-1518\,b is highly misaligned with the stellar spin \citep{Cabot_2021}. Such large obliquities are common among hot Jupiters around stars hotter than the Kraft break \citep{Winn_2010, Albrecht_2012} and may result from high-eccentricity migration after disk dispersal \citep{Dawson_Johnson_2018}. This is compatible with formation inside the H$_2$O snow line, which lies at several au around an A/F-type star: the planet may have formed there and migrated inward afterwards without altering its atmospheric composition. These ultra-hot Jupiters consistently point to formation inside the H$_2$O snow line, suggesting that this may be a common formation pathway for ultra-hot Jupiters.

\section{Conclusion}\label{sec:conclusion}
We have presented high-resolution dayside emission spectroscopy of the ultra-hot Jupiter TOI-1518\,b obtained with IGRINS-2 on Gemini North. We detected H$_2$O, $^{12}$CO, OH, Mg~\textsc{i}, Al~\textsc{i}, Si~\textsc{i}, Ti~\textsc{i}, and Fe~\textsc{i}, and tentatively detected Ca~\textsc{i}, Cr~\textsc{i}, and Co~\textsc{i}; our detection of Al~\textsc{i} is, to our knowledge, only the second detection of this species in an exoplanet atmosphere. The atmospheric retrieval revealed a thermal inversion. Relative to Si, the most refractory elements Al, Ca, and Ti are depleted by $\sim$0.5\,dex, whereas the less refractory Fe and Mg show little or no depletion, suggesting partial cold trapping. The Mg:Si:Fe ratio is comparable to those of the Sun, the bulk Earth, CI chondrites, and WASP-189\,b.

By incorporating equilibrium condensation into the retrieval, we found that the model with cold trapping is favored over that without ($\Delta \ln Z = 2.5$). Assuming that the depletion is caused by cold trapping, the cold trap lies at $T_{\rm cond} \lesssim 1750$\,K and $P_{\rm cond} \lesssim 3$\,bar (86\% credible region), colder than the retrieved dayside $T$--$P$ profile and consistent with the nightside temperatures of ultra-hot Jupiters, suggesting that cold trapping occurs on the nightside. The retrieved cold-trapping efficiency of $\eta = 0.58^{+0.11}_{-0.16}$ implies, in a simple two-box model, that vertical mixing is comparable to or less efficient than the horizontal circulation and that the sedimentation efficiency is $f_{\rm sed} \gtrsim 1$.

Independently of the cold trapping, C and O are strongly depleted relative to R ([C/R] = $-0.64^{+0.13}_{-0.12}$ and [O/R] = $-0.67^{+0.09}_{-0.08}$) with a near-solar C/O of $0.59^{+0.08}_{-0.08}$, and the refractory abundance is super-solar ([R/H] = $0.49^{+0.25}_{-0.24}$). Because Mg, Si, and Fe, which dominate R, are little affected by cold trapping, these ratios are nearly unchanged ($\lesssim$0.05\,dex) whether or not cold trapping is corrected for. The O/R ratio is close to that of rocky material, which cannot be reproduced by the models of \citet{Chachan_2023}. This composition can be explained by the accretion of dry, C-bearing solids together with gas depleted in both C and O, as expected once the inward drift of pebbles has declined in the late stage of disk evolution or has been blocked by a gap in the outer disk. Together with WASP-189\,b, MASCARA-1\,b, and WASP-121\,b, TOI-1518\,b points to formation inside the H$_2$O snow line, which may be a common formation pathway for ultra-hot Jupiters. Our results demonstrate that simultaneous measurements of volatile and refractory elements in ultra-hot Jupiters probe both atmospheric processes such as cold trapping and the formation histories of the planets. Future observations of carbon isotopes and of a larger sample of ultra-hot Jupiters will further clarify the origin of their volatile and refractory elements.

\begin{acknowledgments}
This research is based on data obtained at the international Gemini Observatory, a program of NSF NOIRLab, via the time exchange program between Gemini and the Subaru Telescope. The international Gemini Observatory at NOIRLab is managed by the Association of Universities for Research in Astronomy (AURA) under a cooperative agreement with the U.S. National Science Foundation on behalf of the Gemini partnership: the U.S. National Science Foundation (United States), National Research Council (Canada), Agencia Nacional de Investigaci\'{o}n y Desarrollo (Chile), Ministerio de Ciencia, Tecnolog\'{i}a e Innovaci\'{o}n (Argentina), Minist\'{e}rio da Ci\^{e}ncia, Tecnologia, Inova\c{c}\~{o}es e Comunica\c{c}\~{o}es (Brazil), and Korea Astronomy and Space Science Institute (Republic of Korea). This work was enabled by observations made from the Gemini North telescope, located within the Maunakea Science Reserve and adjacent to the summit of Maunakea. We are grateful for the privilege of observing the Universe from a place that is unique in both its astronomical quality and its cultural significance. This work is partly supported by JST SPRING, Grant Number JPMJSP2108, JSPS KAKENHI Grant Numbers JP24H00017, JP25K24620,  JP26H01402, JP24K00689, JP23K13155, JP24K00674, JP23H05441, JP26K00755, 26H02072, 26K00752, 26H02074 and JSPS Fellows grant Numbers JP23KJ0329, JP25KJ1040, and the Start-up Research Grant as one of the University of Tokyo Excellent Young Researchers 2024.
We acknowledge financial support from the Agencia Estatal de Investigaci\'on of the Ministerio de Ciencia e Innovaci\'on MCIN/AEI/10.13039/501100011033 and the ERDF “A way of making Europe” through projects PID2021-125627OB-C32 and PID2024-158486OB-C32. This work is supported by the European Union (ERC AdvG SPEAR, GA 101200674). Views and opinions expressed are however those of the authors only and do not necessarily reflect those of the European Union or the European Research Council. Neither the European Union nor the granting authority can be held responsible for them.
\end{acknowledgments}

\begin{contribution}

Y.H. led the proposal, observations, analysis, and writing of the manuscript. S.K.N. supervised the project. K.O. contributed to the interpretation of the formation history. Y.K. and H.K. contributed to the interpretation of the rainout. All other authors contributed to improving the manuscript.
\end{contribution}

\noindent AI tools were used in the preparation of this work. The GAI tool used was Claude Opus 5.5 (Anthropic), via Claude Code, which assisted with writing and debugging the analysis and plotting code, producing figures, and drafting and editing parts of the manuscript text, under the full supervision of the authors. All results, figures, and text were verified by the authors, and responsibility for the final manuscript lies entirely with the authors.

%
\facilities{Gemini:Gillett (IGRINS-2)}

\software{
    astropy \citep{astropy},
    corner \citep{corner},
    FastChem \citep{Stock2018, Stock2022, Kitzmann2024},
    FastChem Cond \citep{Kitzmann2024},
    HELIOS-K and neoHELIOS-K \citep{Grimm_2015, Grimm_2021},
    IGRINS-2 PLP \citep{IGRINS-2_PLP},
    Matplotlib \citep{matplotlib},
    nautilus \citep{Lange_2023},
    NumPy \citep{Numpy},
    petitRADTRANS \citep{Molliere_2019, Blain_2024},
    PyAstronomy \citep{pya},
    Scipy \citep{SciPy}
    }

\appendix
\section{Ancillary data}\label{app:Ancillary_data}

\begin{figure*}[ht!]
\plotone{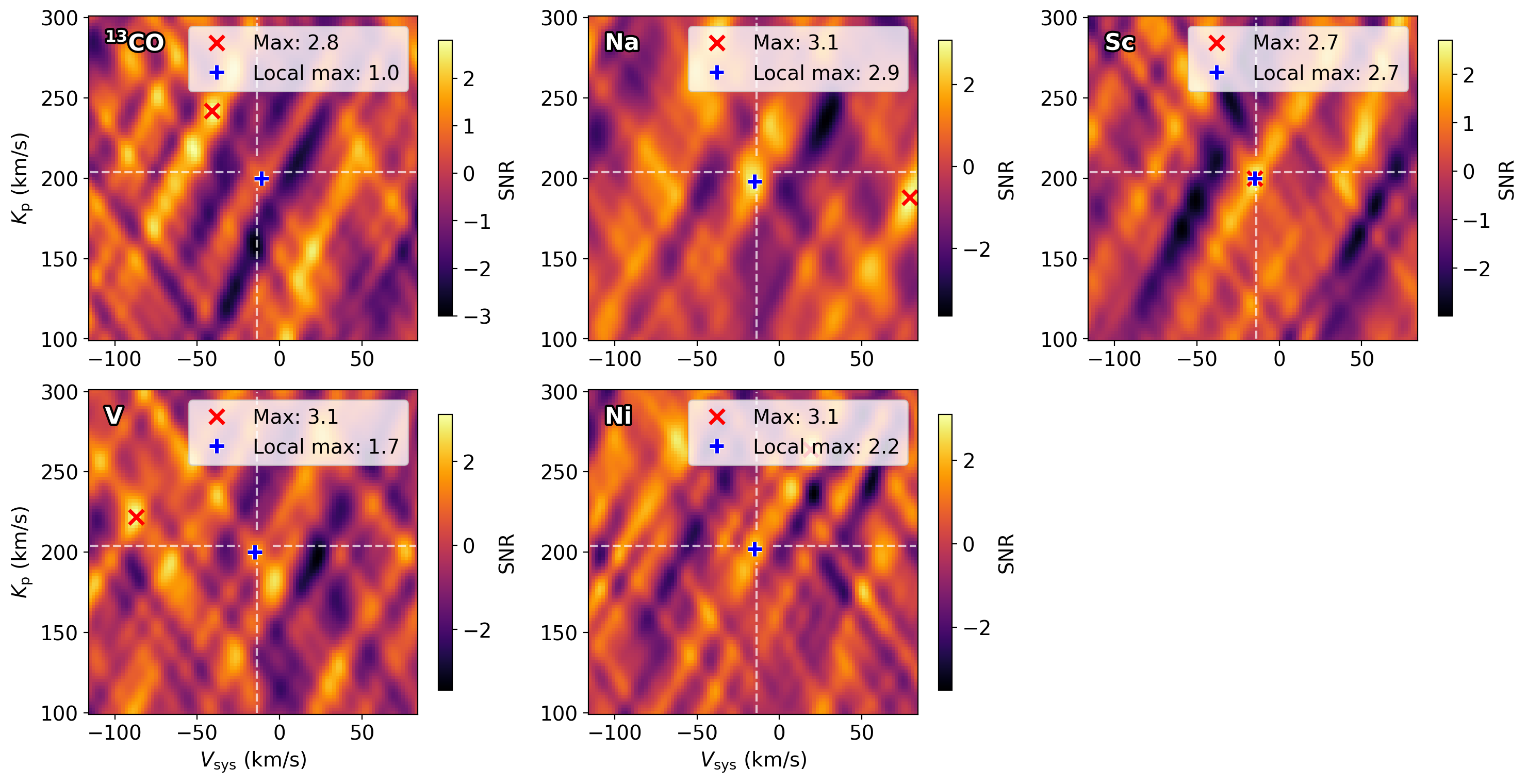}
\caption{Same as Figure~\ref{fig:SNR_KpVsys_map}, but for species that are not detected ($^{13}$CO, Na~\textsc{i}, Sc~\textsc{i}, V~\textsc{i}, and Ni~\textsc{i}). Blue crosses mark the local maxima of the detection significance within $\pm10$\,km\,s$^{-1}$ of the expected $K_{\rm p}$ and $v_{\rm sys}$.}
\label{fig:SNR_KpVsys_map_ND}
\end{figure*}

\begin{figure*}[ht!]
\plotone{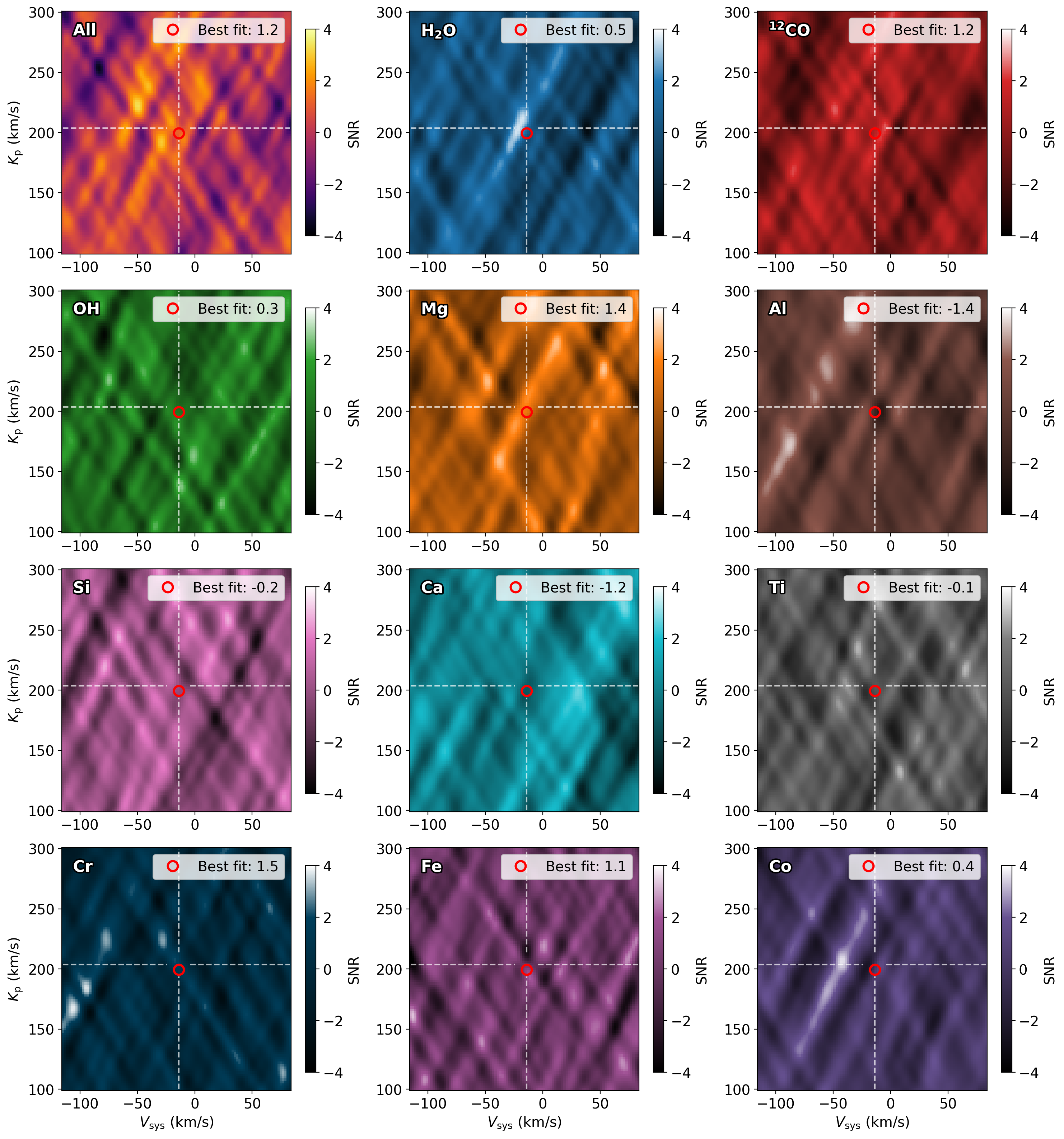}
\caption{Same as Figure~\ref{fig:SNR_KpVsys_map}, but after removing the best-fit model of the fiducial retrieval from the data before the SVD detrending. Red circles mark the best-fit $K_{\rm p}$ and $v_{\rm sys}$, and the significance at this position is given in the upper right corner of each panel.}
\label{fig:SNR_KpVsys_map_residual}
\end{figure*}

\begin{figure*}[ht!]
\plotone{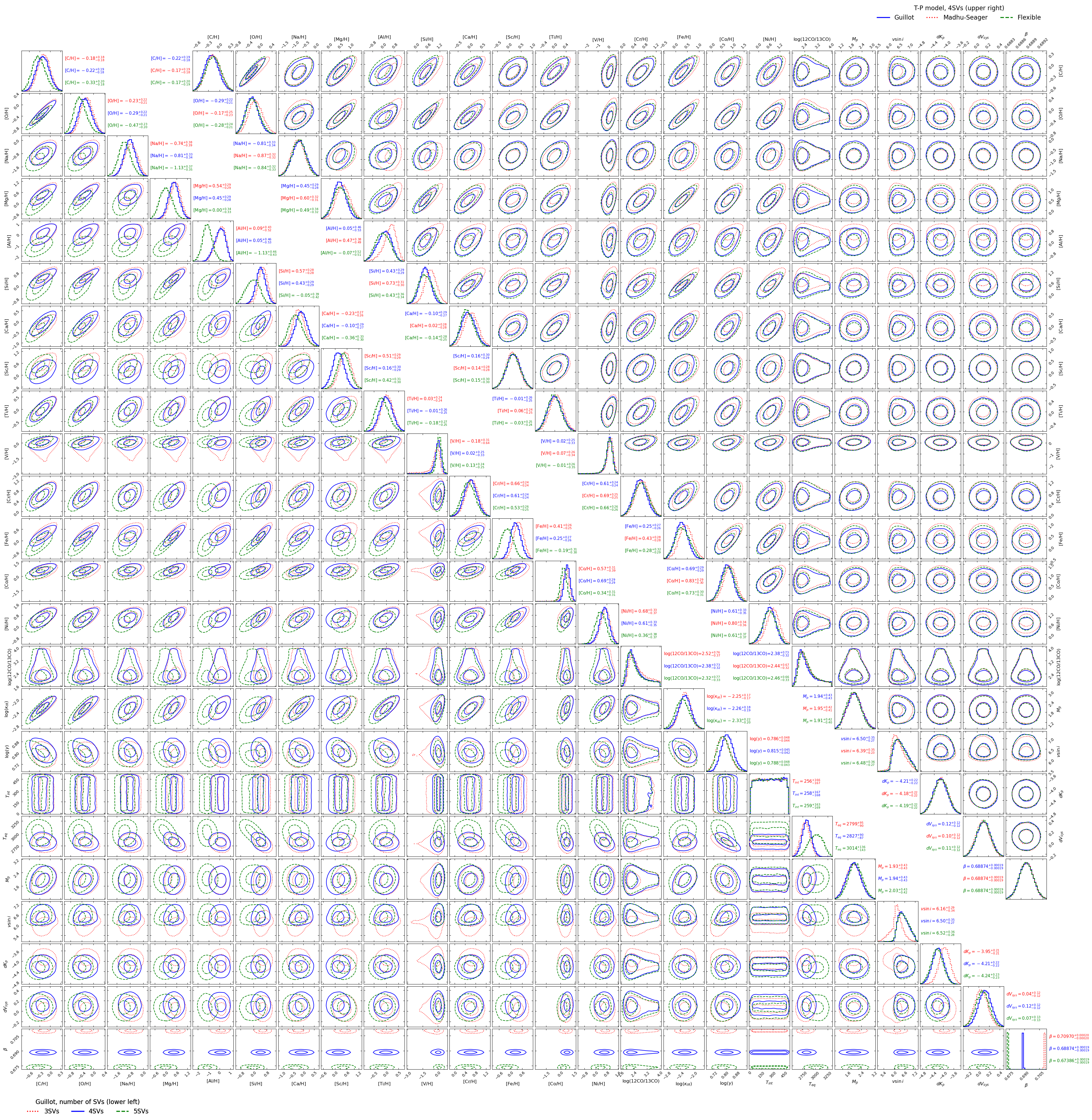}
\caption{Posterior distributions of the retrieved parameters. The lower-left triangle compares the results obtained with the \citet{Guillot_2010} profile for different numbers of removed SVs: 3 (red dotted), 4 (blue solid), and 5 (green dashed). The upper-right triangle compares the results obtained with 4 SVs for different \textit{T}--\textit{P} parameterizations: the \citet{Guillot_2010} profile (blue solid), the \citet{Madhu_Seager_2009} profile (red dotted), and the flexible profile of \citet{Pelletier_2021} (green dashed).}
\label{fig:corner_plots}
\end{figure*}

\begin{figure*}[ht!]
\plotone{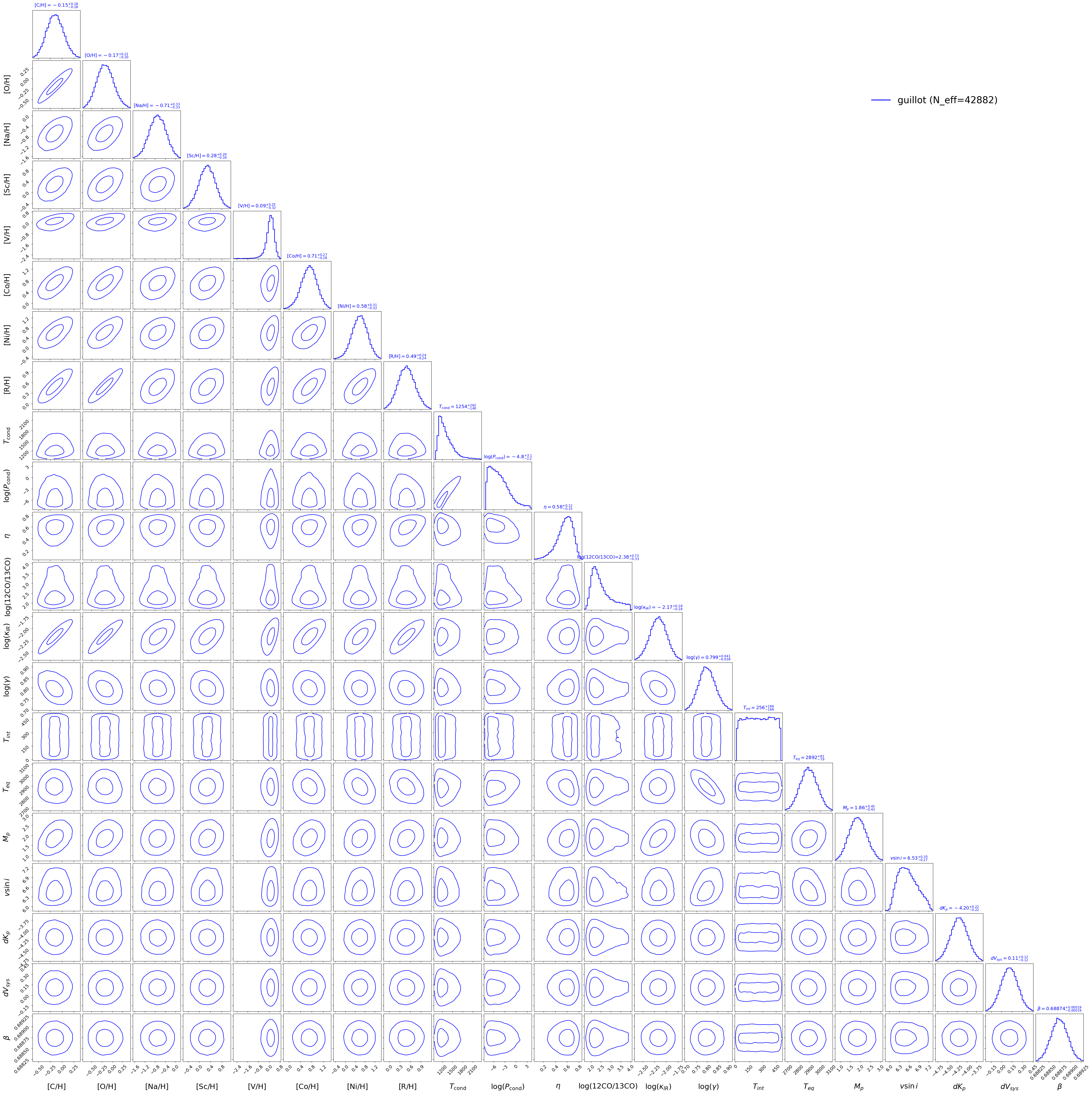}
\caption{Posterior distributions of the parameters retrieved with the equilibrium condensation model (EQcond), using the \citet{Guillot_2010} profile and 4 removed SVs, with the prior restricted to solutions with condensation (Section~\ref{subsubsec:cold_trap_retrieval}).}
\label{fig:corner_plots_EQcond}
\end{figure*}

\begin{figure*}[ht!]
\plotone{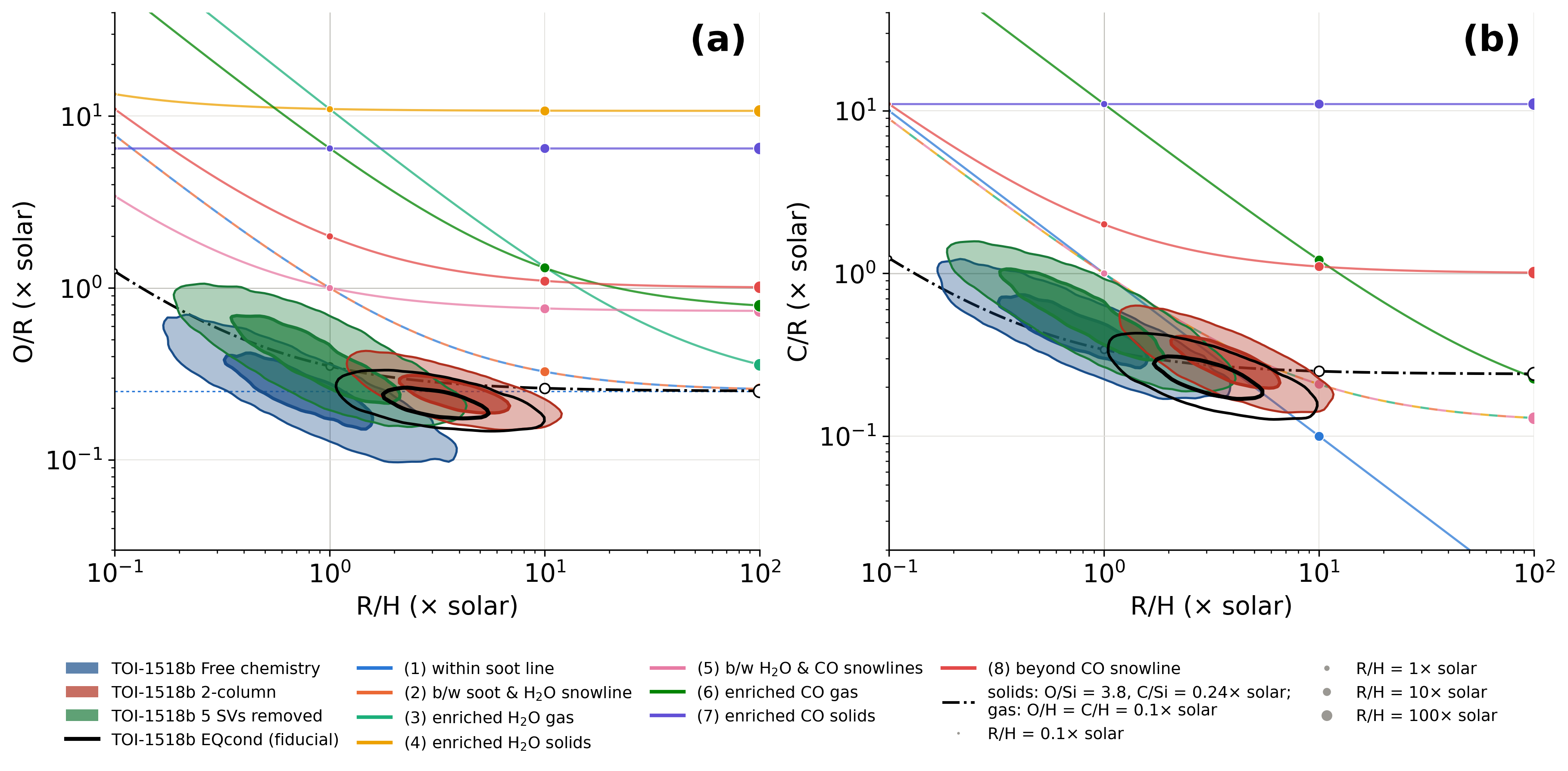}
\caption{Same as Figure~\ref{fig:composition_to_formation}(b) and (c), but comparing the fiducial results (black contours) with those of the free-chemistry retrieval (blue), the 2-column model (red), and the retrieval with five removed SVs (green).}
\label{fig:chachan_free_2col}
\end{figure*}

Figure~\ref{fig:SNR_KpVsys_map_ND} shows the detection significance maps of the non-detected species, and Figure~\ref{fig:SNR_KpVsys_map_residual} shows those obtained after removing the best-fit model from the data. For the latter, we divide the data before the SVD detrending by the best-fit model ($1 + F_{\rm p}/F_{\rm s}$) of the fiducial retrieval at its $K_{\rm p}$ and $v_{\rm sys}$, repeat the SVD detrending and outlier masking, and cross-correlate the result with the same templates as in Figure~\ref{fig:SNR_KpVsys_map}. The signals of all species vanish ($|{\rm S/N}| \leq 1.5$ at the best-fit $K_{\rm p}$ and $v_{\rm sys}$).
Figures~\ref{fig:corner_plots} and \ref{fig:corner_plots_EQcond} show the posterior distributions of the retrievals, and
Figure~\ref{fig:chachan_free_2col} compares the fiducial results with those of the free-chemistry
retrieval, the two-column model described in Section~\ref{subsec:planet_formation}, and the retrieval with five removed SVs.

\section{Effect of the Ni and Co ionization constants}\label{app:JANAF}
\begin{figure*}[ht!]
\plotone{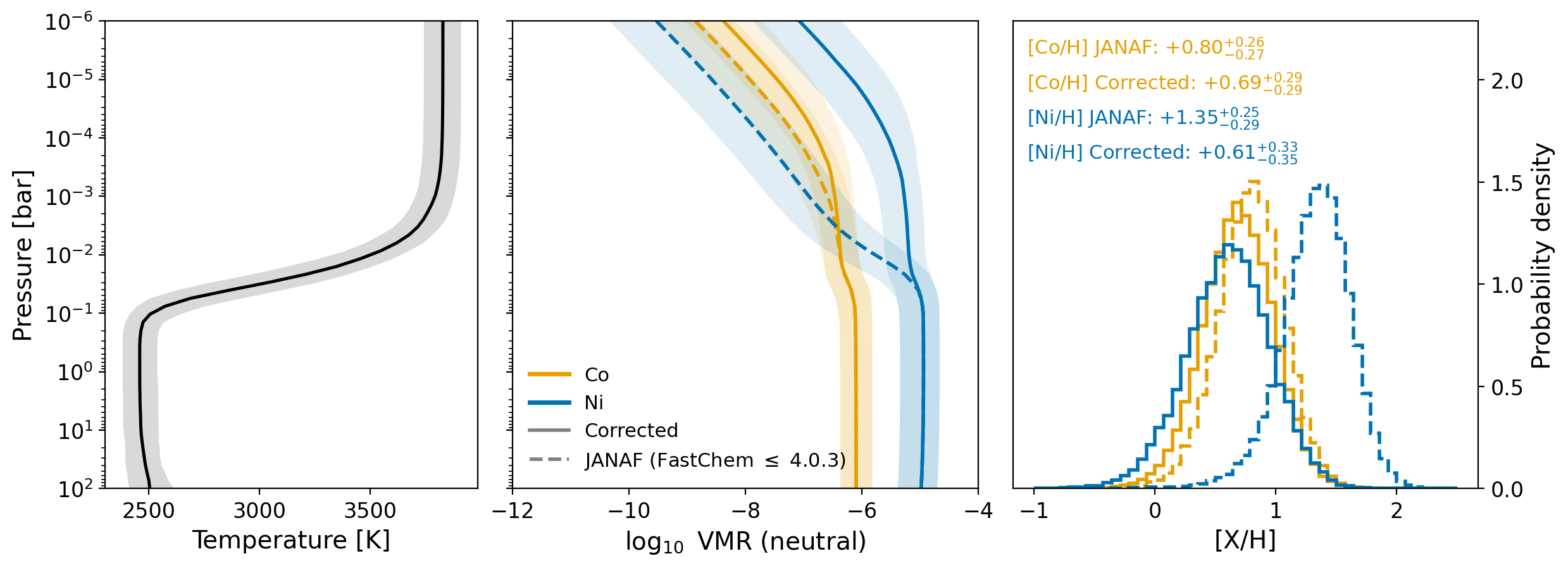}
\caption{Comparison of the retrievals using the JANAF-based ionization constants of \texttt{FastChem} versions up to 4.0.3 (dashed) and the corrected constants adopted in this work (solid). Left: \textit{T}--\textit{P} profile of the fiducial retrieval (median and 68\% interval). Middle: VMRs of neutral Co (orange) and Ni (blue), computed for 300 samples drawn from the posterior of the fiducial retrieval with each set of constants, so that the difference arises only from the ionization constants. Right: posterior distributions of [Co/H] and [Ni/H] from the two retrievals.}
\label{fig:JANAF_vs_corrected}
\end{figure*}

As noted in Section~\ref{subsec:atmospheric_model}, the equilibrium constants of the ionization reactions of Ni and Co in \texttt{FastChem} versions up to 4.0.3, taken from the JANAF tables, deviate from those expected from the Saha equation. To demonstrate the impact on the retrieved abundances, we repeat the fiducial retrieval (the \citet{Guillot_2010} profile and 4 removed SVs) using the original JANAF-based constants, with all other settings unchanged.
Figure~\ref{fig:JANAF_vs_corrected} compares the two retrievals. The JANAF-based constants overestimate the ionization of Ni, so that for the same atmospheric state the abundance of neutral Ni is underestimated by $\sim$0.7\,dex at $10^{-2}$\,bar and by up to $\sim$2\,dex at $10^{-4}$\,bar in the thermally inverted upper atmosphere, while the two agree below $\sim$$10^{-1}$\,bar. To reproduce the observed spectra, the retrieval with the JANAF-based constants therefore requires a higher Ni abundance, [Ni/H] $= 1.35^{+0.25}_{-0.29}$, compared with $0.61^{+0.33}_{-0.35}$ in our fiducial retrieval. For Co, the difference in the neutral abundance is $\lesssim$0.1\,dex at $P \gtrsim 10^{-2}$\,bar and reaches $\sim$0.3\,dex at $10^{-4}$\,bar, and the retrieved [Co/H] changes only slightly ($0.80^{+0.26}_{-0.27}$ and $0.69^{+0.29}_{-0.29}$). The other parameters shift by $\lesssim$0.8$\sigma$, mainly those of the \textit{T}--\textit{P} profile ($\gamma$ and $T_{\rm eq}$), as the retrieval compensates for the different Ni ionization.
Super-solar Ni abundances have been reported in the atmospheres of other ultra-hot Jupiters from retrievals using \texttt{FastChem}, such as WASP-76\,b \citep{Pelletier_2024} and HAT-P-70\,b \citep{Guo_2026, Sun_2026}. Our results show that the JANAF-based ionization constant can raise the retrieved [Ni/H] by $\sim$0.7\,dex, suggesting that such Ni enrichments may be at least partly overestimated.

\bibliography{sample701}{}

\begin{thebibliography}{}
\expandafter\ifx\csname natexlab\endcsname\relax\def\natexlab#1{#1}\fi
\providecommand{\url}[1]{\href{#1}{#1}}
\providecommand{\dodoi}[1]{doi:~\href{http://doi.org/#1}{\nolinkurl{#1}}}
\providecommand{\doeprint}[1]{\href{http://ascl.net/#1}{\nolinkurl{http://ascl.net/#1}}}
\providecommand{\doarXiv}[1]{\href{https://arxiv.org/abs/#1}{\nolinkurl{https://arxiv.org/abs/#1}}}

\bibitem[{A.~S. {Ackerman} \& M.~S. {Marley}(2001){Ackerman} \&
  {Marley}}]{Ackerman_2001}
{Ackerman}, A.~S., \& {Marley}, M.~S. 2001, \bibinfo{title}{{Precipitating
  Condensation Clouds in Substellar Atmospheres},} \apj, 556, 872,
  \dodoi{10.1086/321540}

\bibitem[{S. {Albrecht} {et~al.}(2012){Albrecht}, {Winn}, {Johnson}, {Howard},
  {Marcy}, {Butler}, {Arriagada}, {Crane}, {Shectman}, {Thompson}, {Hirano},
  {Bakos}, \& {Hartman}}]{Albrecht_2012}
{Albrecht}, S., {Winn}, J.~N., {Johnson}, J.~A., {et~al.} 2012,
  \bibinfo{title}{{Obliquities of Hot Jupiter Host Stars: Evidence for Tidal
  Interactions and Primordial Misalignments},} \apj, 757, 18,
  \dodoi{10.1088/0004-637X/757/1/18}

\bibitem[{J. {Arcangeli} {et~al.}(2018){Arcangeli}, {Désert}, {Line}, {Bean},
  {Parmentier}, {Stevenson}, {Kreidberg}, {Fortney}, {Mansfield}, \&
  {Showman}}]{Arcangeli_2018}
{Arcangeli}, J., {Désert}, J.-M., {Line}, M.~R., {et~al.} 2018,
  \bibinfo{title}{{H$^{-}$ Opacity and Water Dissociation in the Dayside
  Atmosphere of the Very Hot Gas Giant WASP-18b},} \apjl, 855, L30,
  \dodoi{10.3847/2041-8213/aab272}

\bibitem[{M. {Asplund} {et~al.}(2009){Asplund}, {Grevesse}, {Sauval}, \&
  {Scott}}]{Asplund_2009}
{Asplund}, M., {Grevesse}, N., {Sauval}, A.~J., \& {Scott}, P. 2009,
  \bibinfo{title}{{The Chemical Composition of the Sun},} \araa, 47, 481,
  \dodoi{10.1146/annurev.astro.46.060407.145222}

\bibitem[{ {Astropy Collaboration} {et~al.}(2022){Astropy Collaboration},
  {Price-Whelan}, {Lim}, {Earl}, {Starkman}, {Bradley}, {Shupe}, {Patil},
  {Corrales}, {Brasseur}, {N{"o}the}, {Donath}, {Tollerud}, {Morris},
  {Ginsburg}, {Vaher}, {Weaver}, {Tocknell}, {Jamieson}, {van Kerkwijk},
  {Robitaille}, {Merry}, {Bachetti}, {G{"u}nther}, {Aldcroft},
  {Alvarado-Montes}, {Archibald}, {B{'o}di}, {Bapat}, {Barentsen}, {Baz{'a}n},
  {Biswas}, {Boquien}, {Burke}, {Cara}, {Cara}, {Conroy}, {Conseil}, {Craig},
  {Cross}, {Cruz}, {D'Eugenio}, {Dencheva}, {Devillepoix}, {Dietrich},
  {Eigenbrot}, {Erben}, {Ferreira}, {Foreman-Mackey}, {Fox}, {Freij}, {Garg},
  {Geda}, {Glattly}, {Gondhalekar}, {Gordon}, {Grant}, {Greenfield}, {Groener},
  {Guest}, {Gurovich}, {Handberg}, {Hart}, {Hatfield-Dodds}, {Homeier},
  {Hosseinzadeh}, {Jenness}, {Jones}, {Joseph}, {Kalmbach}, {Karamehmetoglu},
  {Ka{l}uszy{'n}ski}, {Kelley}, {Kern}, {Kerzendorf}, {Koch}, {Kulumani},
  {Lee}, {Ly}, {Ma}, {MacBride}, {Maljaars}, {Muna}, {Murphy}, {Norman},
  {O'Steen}, {Oman}, {Pacifici}, {Pascual}, {Pascual-Granado}, {Patil},
  {Perren}, {Pickering}, {Rastogi}, {Roulston}, {Ryan}, {Rykoff}, {Sabater},
  {Sakurikar}, {Salgado}, {Sanghi}, {Saunders}, {Savchenko}, {Schwardt},
  {Seifert-Eckert}, {Shih}, {Jain}, {Shukla}, {Sick}, {Simpson},
  {Singanamalla}, {Singer}, {Singhal}, {Sinha}, {Sip{H{o}}cz}, {Spitler},
  {Stansby}, {Streicher}, {{{S}}umak}, {Swinbank}, {Taranu}, {Tewary},
  {Tremblay}, {Val-Borro}, {Van Kooten}, {Vasovi{'c}}, {Verma}, {de Miranda
  Cardoso}, {Williams}, {Wilson}, {Winkel}, {Wood-Vasey}, {Xue}, {Yoachim},
  {Zhang}, {Zonca}, \& {Astropy Project Contributors}}]{astropy}
{Astropy Collaboration}, {Price-Whelan}, A.~M., {Lim}, P.~L., {et~al.} 2022,
  \bibinfo{title}{{The Astropy Project: Sustaining and Growing a
  Community-oriented Open-source Project and the Latest Major Release (v5.0) of
  the Core Package},} \apj, 935, 167, \dodoi{10.3847/1538-4357/ac7c74}

\bibitem[{E. {Bailey} \& K. {Batygin}(2018){Bailey} \& {Batygin}}]{Bailey_2018}
{Bailey}, E., \& {Batygin}, K. 2018, \bibinfo{title}{{The Hot Jupiter
  Period-Mass Distribution as a Signature of in situ Formation},} \apjl, 866,
  L2, \dodoi{10.3847/2041-8213/aade90}

\bibitem[{A. {Bardyn} {et~al.}(2017){Bardyn}, {Baklouti}, {Cottin}, {Fray},
  {Briois}, {Paquette}, {Stenzel}, {Engrand}, {Fischer}, {Hornung}, {Isnard},
  {Langevin}, {Lehto}, {Le Roy}, {Ligier}, {Merouane}, {Modica},
  {Orthous-Daunay}, {Ryn{\"o}}, {Schulz}, {Sil{\'e}n}, {Thirkell}, {Varmuza},
  {Zaprudin}, {Kissel}, \& {Hilchenbach}}]{Bardyn_2017}
{Bardyn}, A., {Baklouti}, D., {Cottin}, H., {et~al.} 2017,
  \bibinfo{title}{{Carbon-rich dust in comet 67P/Churyumov-Gerasimenko measured
  by COSIMA/Rosetta},} \mnras, 469, S712, \dodoi{10.1093/mnras/stx2640}

\bibitem[{C. {Basinger} {et~al.}(2025){Basinger}, {Johnson}, {Wang}, {Duck},
  {Pai Asnodkar}, {Petz}, {Lenhart}, {Ilyin}, \& {Strassmeier}}]{Basinger_2025}
{Basinger}, C., {Johnson}, M.~C., {Wang}, J., {et~al.} 2025,
  \bibinfo{title}{{PEPSI investigation, retrieval, and atlas of numerous giant
  atmospheres (PIRANGA) ─ III. Composition and winds in the atmosphere of
  TOI-1518 b},} \mnras, 543, 4136, \dodoi{10.1093/mnras/staf1648}

\bibitem[{K. {Batygin} {et~al.}(2016){Batygin}, {Bodenheimer}, \&
  {Laughlin}}]{Batygin_2016}
{Batygin}, K., {Bodenheimer}, P.~H., \& {Laughlin}, G.~P. 2016,
  \bibinfo{title}{{In Situ Formation and Dynamical Evolution of Hot Jupiter
  Systems},} \apj, 829, 114, \dodoi{10.3847/0004-637X/829/2/114}

\bibitem[{L. {Bazinet} {et~al.}(2025){Bazinet}, {Allart}, {Benneke},
  {Pelletier}, {Wardenier}, {Cook}, {Forveille}, {Nielsen}, {Al Moulla},
  {Artigau}, {et~al.}}]{Bazinet_2025}
{Bazinet}, L., {Allart}, R., {Benneke}, B., {et~al.} 2025,
  \bibinfo{title}{{Quantifying thermal water dissociation in the dayside
  photosphere of WASP-121 b using NIRPS},} \aap, 701, A276,
  \dodoi{10.1051/0004-6361/202553724}

\bibitem[{T.~G. {Beatty} {et~al.}(2019){Beatty}, {Marley}, {Gaudi},
  {Col{\'o}n}, {Fortney}, \& {Showman}}]{Beatty_2019}
{Beatty}, T.~G., {Marley}, M.~S., {Gaudi}, B.~S., {et~al.} 2019,
  \bibinfo{title}{{Spitzer Phase Curves of KELT-1b and the Signatures of
  Nightside Clouds in Thermal Phase Observations},} \aj, 158, 166,
  \dodoi{10.3847/1538-3881/ab33fc}

\bibitem[{E.~A. {Bergin} {et~al.}(2015){Bergin}, {Blake}, {Ciesla},
  {Hirschmann}, \& {Li}}]{Bergin_2015}
{Bergin}, E.~A., {Blake}, G.~A., {Ciesla}, F., {Hirschmann}, M.~M., \& {Li}, J.
  2015, \bibinfo{title}{{Tracing the ingredients for a habitable earth from
  interstellar space through planet formation},} Proceedings of the National
  Academy of Science, 112, 8965, \dodoi{10.1073/pnas.1500954112}

\bibitem[{E.~A. {Bergin} {et~al.}(2024){Bergin}, {Bosman}, {Teague}, {Calahan},
  {Willacy}, {Cleeves}, {Schwarz}, {Zhang}, \& {Bruderer}}]{Bergin_2024}
{Bergin}, E.~A., {Bosman}, A., {Teague}, R., {et~al.} 2024,
  \bibinfo{title}{{The Carbon Isotopic Ratio and Planet Formation},} \apj, 965,
  147, \dodoi{10.3847/1538-4357/ad3443}

\bibitem[{B. {Bitsch} \& J. {Mah}(2023){Bitsch} \& {Mah}}]{Bitsch_2023}
{Bitsch}, B., \& {Mah}, J. 2023, \bibinfo{title}{{Enriching inner discs and
  giant planets with heavy elements},} \aap, 679, A11,
  \dodoi{10.1051/0004-6361/202347419}

\bibitem[{D. {Blain} {et~al.}(2024){Blain}, {Molli{\`e}re}, \&
  {Nasedkin}}]{Blain_2024}
{Blain}, D., {Molli{\`e}re}, P., \& {Nasedkin}, E. 2024,
  \bibinfo{title}{{SpectralModel: a high-resolution framework for petitRADTRANS
  3},} The Journal of Open Source Software, 9, 7028,
  \dodoi{10.21105/joss.07028}

\bibitem[{A.~C. {Boley} {et~al.}(2016){Boley}, {Granados Contreras}, \&
  {Gladman}}]{Boley_2016}
{Boley}, A.~C., {Granados Contreras}, A.~P., \& {Gladman}, B. 2016,
  \bibinfo{title}{{The In Situ Formation of Giant Planets at Short Orbital
  Periods},} \apjl, 817, L17, \dodoi{10.3847/2041-8205/817/2/L17}

\bibitem[{A. {Borysow}(2002){Borysow}}]{Borysow_2002}
{Borysow}, A. 2002, \bibinfo{title}{{Collision-induced absorption coefficients
  of H$_{2}$ pairs at temperatures from 60 K to 1000 K},} \aap, 390, 779,
  \dodoi{10.1051/0004-6361:20020555}

\bibitem[{A. {Borysow} \& L. {Frommhold}(1989){Borysow} \&
  {Frommhold}}]{Borysow_1989b}
{Borysow}, A., \& {Frommhold}, L. 1989, \bibinfo{title}{{Collision-induced
  Infrared Spectra of H 2-He Pairs at Temperatures from 18 to 7000 K. II.
  Overtone and Hot Bands},} \apj, 341, 549, \dodoi{10.1086/167515}

\bibitem[{A. {Borysow} {et~al.}(1989){Borysow}, {Frommhold}, \&
  {Moraldi}}]{Borysow_1989a}
{Borysow}, A., {Frommhold}, L., \& {Moraldi}, M. 1989,
  \bibinfo{title}{{Collision-induced Infrared Spectra of H 2-He Pairs Involving
  0 1 Vibrational Transitions and Temperatures from 18 to 7000 K},} \apj, 336,
  495, \dodoi{10.1086/167027}

\bibitem[{A. {Borysow} {et~al.}(2001){Borysow}, {Jorgensen}, \&
  {Fu}}]{Borysow_2001}
{Borysow}, A., {Jorgensen}, U.~G., \& {Fu}, Y. 2001,
  \bibinfo{title}{{High-temperature (1000-7000 K) collision-induced absorption
  of H''2 pairs computed from the first principles, with application to cool
  and dense stellar atmospheres},} \jqsrt, 68, 235,
  \dodoi{10.1016/S0022-4073(00)00023-6}

\bibitem[{J. {Borysow} {et~al.}(1988){Borysow}, {Frommhold}, \&
  {Birnbaum}}]{Borysow_1988}
{Borysow}, J., {Frommhold}, L., \& {Birnbaum}, G. 1988,
  \bibinfo{title}{{Collision-induced Rototranslational Absorption Spectra of H
  2-He Pairs at Temperatures from 40 to 3000 K},} \apj, 326, 509,
  \dodoi{10.1086/166112}

\bibitem[{M. {Brogi} {et~al.}(2014){Brogi}, {de Kok}, {Birkby}, {Schwarz}, \&
  {Snellen}}]{Brogi_2014}
{Brogi}, M., {de Kok}, R.~J., {Birkby}, J.~L., {Schwarz}, H., \& {Snellen},
  I.~A.~G. 2014, \bibinfo{title}{{Carbon monoxide and water vapor in the
  atmosphere of the non-transiting exoplanet HD 179949 b},} \aap, 565, A124,
  \dodoi{10.1051/0004-6361/201423537}

\bibitem[{M. {Brogi} \& M.~R. {Line}(2019){Brogi} \& {Line}}]{Brogi_Line_2019}
{Brogi}, M., \& {Line}, M.~R. 2019, \bibinfo{title}{{Retrieving Temperatures
  and Abundances of Exoplanet Atmospheres with High-resolution
  Cross-correlation Spectroscopy},} \aj, 157, 114,
  \dodoi{10.3847/1538-3881/aaffd3}

\bibitem[{M. {Brogi} {et~al.}(2023){Brogi}, {Emeka-Okafor}, {Line}, {Gandhi},
  {Pino}, {Kempton}, {Rauscher}, {Parmentier}, {Bean}, {Mace}, {Cowan},
  {Shkolnik}, {Wardenier}, {Mansfield}, {Welbanks}, {Smith}, {Fortney},
  {Birkby}, {Zalesky}, {Dang}, {Patience}, \& {D{\'e}sert}}]{Brogi_2023}
{Brogi}, M., {Emeka-Okafor}, V., {Line}, M.~R., {et~al.} 2023,
  \bibinfo{title}{{The Roasting Marshmallows Program with IGRINS on Gemini
  South I: Composition and Climate of the Ultrahot Jupiter WASP-18 b},} \aj,
  165, 91, \dodoi{10.3847/1538-3881/acaf5c}

\bibitem[{J. {Buchner} {et~al.}(2014){Buchner}, {Georgakakis}, {Nandra}, {Hsu},
  {Rangel}, {Brightman}, {Merloni}, {Salvato}, {Donley}, \&
  {Kocevski}}]{Buchner_2014}
{Buchner}, J., {Georgakakis}, A., {Nandra}, K., {et~al.} 2014,
  \bibinfo{title}{{X-ray spectral modelling of the AGN obscuring region in the
  CDFS: Bayesian model selection and catalogue},} \aap, 564, A125,
  \dodoi{10.1051/0004-6361/201322971}

\bibitem[{S.~H.~C. {Cabot} {et~al.}(2021){Cabot}, {Bello-Arufe},
  {Mendon{\c{c}}a}, {Tronsgaard}, {Wong}, {Zhou}, {Buchhave}, {Fischer},
  {Stassun}, {Antoci}, {Baker}, {Belinski}, {Benneke}, {Bouma}, {Christiansen},
  {Collins}, {Goliguzova}, {Hagey}, {Jenkins}, {Jensen}, {Kidwell}, {Laloum},
  {Massey}, {McLeod}, {Latham}, {Morgan}, {Ricker}, {Safonov}, {Schlieder},
  {Seager}, {Shporer}, {Smith}, {Srdoc}, {Strakhov}, {Torres}, {Twicken},
  {Vanderspek}, {Vezie}, \& {Winn}}]{Cabot_2021}
{Cabot}, S. H.~C., {Bello-Arufe}, A., {Mendon{\c{c}}a}, J.~M., {et~al.} 2021,
  \bibinfo{title}{{TOI-1518b: A Misaligned Ultra-hot Jupiter with Iron in Its
  Atmosphere},} \aj, 162, 218, \dodoi{10.3847/1538-3881/ac1ba3}

\bibitem[{Y. {Chachan} {et~al.}(2023){Chachan}, {Knutson}, {Lothringer}, \&
  {Blake}}]{Chachan_2023}
{Chachan}, Y., {Knutson}, H.~A., {Lothringer}, J., \& {Blake}, G.~A. 2023,
  \bibinfo{title}{{Breaking Degeneracies in Formation Histories by Measuring
  Refractory Content in Gas Giants},} \apj, 943, 112,
  \dodoi{10.3847/1538-4357/aca614}

\bibitem[{Y.-H. Choi {et~al.}(2025)Choi, Jeong, Lee, Kim, Oh, Park, Kye,
  Finnerty, Line, Kanumalla, Sanchez, Smith, Kim, Lee, Park, Yu, Kim, Chun, Oh,
  Lee, Jang, Jang, Seong, Brooks, Mace, Lee, Good, Jaffe, Kim, Yuk, Hwang,
  Park, Kim, Chinn, Ramos, Prado, Diaz, White, Tapia, Olivares, Oyarzun, Kurz,
  Stecher, Quiroz, Arriagada, Hayward, Suh, Miller, Xu, Farina, Figura, Mocnik,
  Hartman, Rawlings, Stephens, Miller, Labrie, Hirst, \& Lee}]{Choi_2025}
Choi, Y.-H., Jeong, U., Lee, J.-J., {et~al.} 2025, \bibinfo{title}{An Early
  Look at the Performance of IGRINS-2 at Gemini-North with Application to the
  Ultrahot Jupiter, WASP-33 b,} The Astronomical Journal, 170, 238,
  \dodoi{10.3847/1538-3881/aded8c}

\bibitem[{Y.-H. {Choi} {et~al.}(2026){Choi}, {Kye}, {Kanumalla}, {Pelletier},
  {Smith}, {Line}, {Sanchez}, {Lee}, {Lee}, {Nugroho}, {Hayashi},
  {et~al.}}]{Choi_2026}
{Choi}, Y.-H., {Kye}, C., {Kanumalla}, K., {et~al.} 2026, \bibinfo{title}{{No
  Evidence of Cold Trapping in the Dayside Atmosphere of WASP-33 b},} \aj.
\newblock \doarXiv{2611.30136}

\bibitem[{S. {Czesla} {et~al.}(2019){Czesla}, {Schr{\"o}ter}, {Schneider},
  {Huber}, {Pfeifer}, {Andreasen}, \& {Zechmeister}}]{pya}
{Czesla}, S., {Schr{\"o}ter}, S., {Schneider}, C.~P., {et~al.} 2019, {PyA:
  Python astronomy-related packages}, \doeprint{1906.010}

\bibitem[{L. {Dang} {et~al.}(2025){Dang}, {Bell}, {Shu}, {Cowan}, {Bean},
  {Deming}, {Kempton}, {Mansfield}, {Rauscher}, {Parmentier}, {Rochon},
  {Stevenson}, {Swain}, {Kreidberg}, {Kataria}, {D{\'e}sert}, {Zellem},
  {Fortney}, {Lewis}, {Line}, {Morley}, \& {Showman}}]{Dang_2025}
{Dang}, L., {Bell}, T.~J., {Shu}, Y.~Z., {et~al.} 2025, \bibinfo{title}{{A
  Comprehensive Analysis of Spitzer 4.5 {\ensuremath{\mu}}m Phase Curves of Hot
  Jupiters},} \aj, 169, 32, \dodoi{10.3847/1538-3881/ad8dd7}

\bibitem[{R.~I. {Dawson} \& J.~A. {Johnson}(2018){Dawson} \&
  {Johnson}}]{Dawson_Johnson_2018}
{Dawson}, R.~I., \& {Johnson}, J.~A. 2018, \bibinfo{title}{{Origins of Hot
  Jupiters},} \araa, 56, 175, \dodoi{10.1146/annurev-astro-081817-051853}

\bibitem[{R.~J. {de Kok} {et~al.}(2013){de Kok}, {Brogi}, {Snellen}, {Birkby},
  {Albrecht}, \& {de Mooij}}]{deKok2013}
{de Kok}, R.~J., {Brogi}, M., {Snellen}, I.~A.~G., {et~al.} 2013,
  \bibinfo{title}{{Detection of carbon monoxide in the high-resolution day-side
  spectrum of the exoplanet HD 189733b},} \aap, 554, A82,
  \dodoi{10.1051/0004-6361/201321381}

\bibitem[{E.~K. {Deibert} {et~al.}(2026){Deibert}, {de Mooij}, {Jayawardhana},
  {Nugroho}, {Sivanandam}, {Flagg}, {Langeveld}, {Turner}, {Balogh}, {Dang},
  {Finnerty}, \& {Shu}}]{Deibert_2026}
{Deibert}, E.~K., {de Mooij}, E., {Jayawardhana}, R., {et~al.} 2026,
  \bibinfo{title}{{High-Resolution Spectroscopy of the Ultra-Hot Jupiter
  TOI-1518b with SPIRou/CFHT: Detections of Refractory and Volatile Species in
  the Dayside Atmosphere},} \aj.
\newblock \doarXiv{2612.02757}

\bibitem[{T.~M. {Evans-Soma} {et~al.}(2025){Evans-Soma}, {Sing}, {Barstow},
  {Piette}, {Taylor}, {Lothringer}, {Reggiani}, {Goyal}, {Ahrer}, {Mayne},
  {Rustamkulov}, {Kataria}, {Christie}, {Gapp}, {Dong}, {Foreman-Mackey},
  {Hattori}, \& {Marley}}]{Evans-Soma_2025}
{Evans-Soma}, T.~M., {Sing}, D.~K., {Barstow}, J.~K., {et~al.} 2025,
  \bibinfo{title}{{SiO and a super-stellar C/O ratio in the atmosphere of the
  giant exoplanet WASP-121 b},} Nature Astronomy, 9, 845,
  \dodoi{10.1038/s41550-025-02513-x}

\bibitem[{U. {Fano}(1961){Fano}}]{Fano_1961}
{Fano}, U. 1961, \bibinfo{title}{{Effects of Configuration Interaction on
  Intensities and Phase Shifts},} Physical Review, 124, 1866,
  \dodoi{10.1103/PhysRev.124.1866}

\bibitem[{L. {Finnerty} {et~al.}(2023){Finnerty}, {Schofield}, {Sappey},
  {Xuan}, {Ruffio}, {Wang}, {Delorme}, {Blake}, {Buzard}, {Fitzgerald},
  {Baker}, {Bartos}, {Bond}, {Calvin}, {Cetre}, {Doppmann}, {Echeverri},
  {Jovanovic}, {Liberman}, {L{\'o}pez}, {Martin}, {Mawet}, {Morris}, {Pezzato},
  {Phillips}, {Ragland}, {Skemer}, {Venenciano}, {Wallace}, {Wallack}, {Wang},
  \& {Wizinowich}}]{Finnerty_2023}
{Finnerty}, L., {Schofield}, T., {Sappey}, B., {et~al.} 2023,
  \bibinfo{title}{{Keck Planet Imager and Characterizer Emission Spectroscopy
  of WASP-33b},} \aj, 166, 31, \dodoi{10.3847/1538-3881/acda91}

\bibitem[{L. {Finnerty} {et~al.}(2026){Finnerty}, {Fitzgerald}, {Xin}, {Xuan},
  {Inglis}, {Agrawal}, {Baker}, {Bartos}, {Blake}, {Calvin}, {Cetre},
  {Delorme}, {Doppmann}, {Echeverri}, {Horstman}, {Hsu}, {Jovanovic},
  {Liberman}, {L{\'o}pez}, {Mawet}, {Morris}, {Pezzato-Rovner}, {Ruffio},
  {Sappey}, {Schofield}, {Skemer}, {Wallace}, {Wallack}, {Wang}, \&
  {Wang}}]{Finnerty_2026}
{Finnerty}, L., {Fitzgerald}, M.~P., {Xin}, Y., {et~al.} 2026,
  \bibinfo{title}{{Atmospheric Characterization of Six Ultrahot Jupiters from
  K-band High-resolution Spectroscopy},} \aj, 172, 119,
  \dodoi{10.3847/1538-3881/ae88f6}

\bibitem[{D. Foreman-Mackey(2016)Foreman-Mackey}]{corner}
Foreman-Mackey, D. 2016, \bibinfo{title}{corner.py: Scatterplot matrices in
  Python,} The Journal of Open Source Software, 1, 24,
  \dodoi{10.21105/joss.00024}

\bibitem[{J. {Fortney} {et~al.}(2008){Fortney}, {Lodders}, {Marley}, \&
  {Freedman}}]{Fortney_2008}
{Fortney}, J., {Lodders}, K., {Marley}, M., \& {Freedman}, R. 2008,
  \bibinfo{title}{{A Unified Theory for the Atmospheres of the Hot and Very Hot
  Jupiters: Two Classes of Irradiated Atmospheres},} \apj, 678, 1419,
  \dodoi{10.1086/528370}

\bibitem[{J.~J. {Fortney} {et~al.}(2005){Fortney}, {Marley}, {Lodders},
  {Saumon}, \& {Freedman}}]{Fortney_2005}
{Fortney}, J.~J., {Marley}, M.~S., {Lodders}, K., {Saumon}, D., \& {Freedman},
  R. 2005, \bibinfo{title}{{Comparative Planetary Atmospheres: Models of TrES-1
  and HD 209458b},} \apjl, 627, L69, \dodoi{10.1086/431952}

\bibitem[{L. {Fossati} {et~al.}(2021){Fossati}, {Young}, {Shulyak}, {Koskinen},
  {Huang}, {Cubillos}, {France}, \& {Sreejith}}]{Fossati_2021}
{Fossati}, L., {Young}, M.~E., {Shulyak}, D., {et~al.} 2021,
  \bibinfo{title}{{Non-local thermodynamic equilibrium effects determine the
  upper atmospheric temperature structure of the ultra-hot Jupiter KELT-9b},}
  \aap, 653, A52, \dodoi{10.1051/0004-6361/202140813}

\bibitem[{L. {Fossati} {et~al.}(2025){Fossati}, {Sreejith}, {Koskinen},
  {Bonfanti}, {Shulyak}, {Borsa}, {Borthakur}, {Cubillos}, \&
  {Young}}]{Fossati_2025}
{Fossati}, L., {Sreejith}, A.~G., {Koskinen}, T., {et~al.} 2025,
  \bibinfo{title}{{Non-local thermodynamical equilibrium atmospheric modelling
  of the ultra-hot Jupiter WASP-178b and comparison with UV and optical
  observations},} \aap, 699, A186, \dodoi{10.1051/0004-6361/202554240}

\bibitem[{P. {Gao} {et~al.}(2020){Gao}, {Thorngren}, {Lee}, {Fortney},
  {Morley}, {Wakeford}, {Powell}, {Stevenson}, \& {Zhang}}]{Gao_2020}
{Gao}, P., {Thorngren}, D.~P., {Lee}, E. K.~H., {et~al.} 2020,
  \bibinfo{title}{{Aerosol composition of hot giant exoplanets dominated by
  silicates and hydrocarbon hazes},} Nature Astronomy, 4, 951,
  \dodoi{10.1038/s41550-020-1114-3}

\bibitem[{N.~P. {Gibson} {et~al.}(2022){Gibson}, {Nugroho}, {Lothringer},
  {Maguire}, \& {Sing}}]{Gibson_2022}
{Gibson}, N.~P., {Nugroho}, S.~K., {Lothringer}, J., {Maguire}, C., \& {Sing},
  D.~K. 2022, \bibinfo{title}{{Relative abundance constraints from
  high-resolution optical transmission spectroscopy of WASP-121b, and a fast
  model-filtering technique for accelerating retrievals},} \mnras, 512, 4618,
  \dodoi{10.1093/mnras/stac091}

\bibitem[{N.~P. {Gibson} {et~al.}(2020){Gibson}, {Merritt}, {Nugroho},
  {Cubillos}, {de Mooij}, {Mikal-Evans}, {Fossati}, {Lothringer}, {Nikolov},
  {Sing}, {Spake}, {Watson}, \& {Wilson}}]{Gibson_2020}
{Gibson}, N.~P., {Merritt}, S., {Nugroho}, S.~K., {et~al.} 2020,
  \bibinfo{title}{{Detection of Fe I in the atmosphere of the ultra-hot Jupiter
  WASP-121b, and a new likelihood-based approach for Doppler-resolved
  spectroscopy},} \mnras, 493, 2215, \dodoi{10.1093/mnras/staa228}

\bibitem[{I.~E. {Gordon} {et~al.}(2022){Gordon}, {Rothman}, {Hargreaves},
  {Hashemi}, {Karlovets}, {Skinner}, {Conway}, {Hill}, {Kochanov}, {Tan},
  {Wcis{\l}o}, {Finenko}, {Nelson}, {Bernath}, {Birk}, {Boudon}, {Campargue},
  {Chance}, {Coustenis}, {Drouin}, {Flaud}, {Gamache}, {Hodges}, {Jacquemart},
  {Mlawer}, {Nikitin}, {Perevalov}, {Rotger}, {Tennyson}, {Toon}, {Tran},
  {Tyuterev}, {Adkins}, {Baker}, {Barbe}, {Can{\`e}}, {Cs{\'a}sz{\'a}r},
  {Dudaryonok}, {Egorov}, {Fleisher}, {Fleurbaey}, {Foltynowicz},
  {Furtenbacher}, {Harrison}, {Hartmann}, {Horneman}, {Huang}, {Karman},
  {Karns}, {Kassi}, {Kleiner}, {Kofman}, {Kwabia-Tchana}, {Lavrentieva}, {Lee},
  {Long}, {Lukashevskaya}, {Lyulin}, {Makhnev}, {Matt}, {Massie}, {Melosso},
  {Mikhailenko}, {Mondelain}, {M{\"u}ller}, {Naumenko}, {Perrin}, {Polyansky},
  {Raddaoui}, {Raston}, {Reed}, {Rey}, {Richard}, {T{\'o}bi{\'a}s}, {Sadiek},
  {Schwenke}, {Starikova}, {Sung}, {Tamassia}, {Tashkun}, {Vander Auwera},
  {Vasilenko}, {Vigasin}, {Villanueva}, {Vispoel}, {Wagner}, {Yachmenev}, \&
  {Yurchenko}}]{Gordon_2022}
{Gordon}, I.~E., {Rothman}, L.~S., {Hargreaves}, R.~J., {et~al.} 2022,
  \bibinfo{title}{{The HITRAN2020 molecular spectroscopic database},} \jqsrt,
  277, 107949, \dodoi{10.1016/j.jqsrt.2021.107949}

\bibitem[{D.~F. {Gray}(2008){Gray}}]{Gray_2008}
{Gray}, D.~F. 2008, {The Observation and Analysis of Stellar Photospheres}

\bibitem[{S.~L. {Grimm} \& K. {Heng}(2015){Grimm} \& {Heng}}]{Grimm_2015}
{Grimm}, S.~L., \& {Heng}, K. 2015, {HELIOS-K: Opacity Calculator for Radiative
  Transfer},, Astrophysics Source Code Library, record ascl:1503.004
  \doeprint{1503.004}

\bibitem[{S.~L. {Grimm} {et~al.}(2021){Grimm}, {Malik}, {Kitzmann},
  {Guzm{\'a}n-Mesa}, {Hoeijmakers}, {Fisher}, {Mendon{\c{c}}a}, {Yurchenko},
  {Tennyson}, {Alesina}, {Buchschacher}, {Burnier}, {Segransan}, {Kurucz}, \&
  {Heng}}]{Grimm_2021}
{Grimm}, S.~L., {Malik}, M., {Kitzmann}, D., {et~al.} 2021,
  \bibinfo{title}{{HELIOS-K 2.0 Opacity Calculator and Open-source Opacity
  Database for Exoplanetary Atmospheres},} \apjs, 253, 30,
  \dodoi{10.3847/1538-4365/abd773}

\bibitem[{T. {Guillot}(2010){Guillot}}]{Guillot_2010}
{Guillot}, T. 2010, \bibinfo{title}{{On the radiative equilibrium of irradiated
  planetary atmospheres},} \aap, 520, A27, \dodoi{10.1051/0004-6361/200913396}

\bibitem[{B. {Guo} {et~al.}(2024){Guo}, {Yan}, {Nortmann}, {Cont}, {Reiners},
  {Pall{\'e}}, {Shulyak}, {Molaverdikhani}, {Henning}, {Chen}, {Stangret},
  {Czesla}, {Lesjak}, {L{\'o}pez-Puertas}, {Ribas}, {Quirrenbach}, {Caballero},
  {Amado}, {Blazek}, {Montes}, {Morales}, {Nagel}, \& {Zapatero
  Osorio}}]{Guo_2024}
{Guo}, B., {Yan}, F., {Nortmann}, L., {et~al.} 2024, \bibinfo{title}{{Detection
  of Fe and Ti on the dayside of the ultrahot Jupiter MASCARA-1b with
  CARMENES},} \aap, 687, A103, \dodoi{10.1051/0004-6361/202449890}

\bibitem[{B. {Guo} {et~al.}(2026){Guo}, {Yan}, {Henning}, {Nortmann},
  {Stangret}, {Cont}, {Pall{\'e}}, {Shulyak}, {Strassmeier}, {Ilyin}, {Lesjak},
  {Reiners}, {Liu}, {Molaverdikhani}, {Scandariato}, {Keles}, {Caballero},
  {Amado}, {Quirrenbach}, {Ribas}, {G{\'o}ngora}, {Hatzes},
  {L{\'o}pez-Puertas}, {Montes}, {Poppenhaeger}, {Schlawin}, {Schweitzer}, \&
  {Sicilia}}]{Guo_2026}
{Guo}, B., {Yan}, F., {Henning}, T., {et~al.} 2026, \bibinfo{title}{{Elemental
  abundance pattern and temperature inversion on the dayside of HAT-P-70b
  observed with CARMENES and PEPSI},} \aap, 706, A126,
  \dodoi{10.1051/0004-6361/202557869}

\bibitem[{C.~R. Harris {et~al.}(2020)Harris, Millman, van~der Walt, Gommers,
  Virtanen, Cournapeau, Wieser, Taylor, Berg, Smith, Kern, Picus, Hoyer, van
  Kerkwijk, Brett, Haldane, del R{'{\i}}o, Wiebe, Peterson,
  G{'{e}}rard-Marchant, Sheppard, Reddy, Weckesser, Abbasi, Gohlke, \&
  Oliphant}]{Numpy}
Harris, C.~R., Millman, K.~J., van~der Walt, S.~J., {et~al.} 2020,
  \bibinfo{title}{Array programming with {NumPy},} Nature, 585, 357,
  \dodoi{10.1038/s41586-020-2649-2}

\bibitem[{Y. {Hayashi} {et~al.}(2026){Hayashi}, {Nugroho}, {Notsu}, {Quentin},
  {Smith}, {Kanumalla}, {Line}, {Sanchez}, {Yoshida}, {Ohno}, {Nomura},
  {Kagetani}, {Narita}, {Kawauchi}, {Fukui}, \& {Palle}}]{Hayashi_2026}
{Hayashi}, Y., {Nugroho}, S.~K., {Notsu}, S., {et~al.} 2026,
  \bibinfo{title}{{Emission spectroscopy of KELT-2A b with
  Gemini-North/IGRINS-2: hints of a stellar C/O ratio and sub-stellar
  metallicity},} arXiv e-prints, arXiv:2610.19377,
  \dodoi{10.48550/arXiv.2610.19377}

\bibitem[{C. {Helling} \& P. {Woitke}(2006){Helling} \&
  {Woitke}}]{Helling_2006}
{Helling}, C., \& {Woitke}, P. 2006, \bibinfo{title}{{Dust in brown dwarfs. V.
  Growth and evaporation of dirty dust grains},} \aap, 455, 325,
  \dodoi{10.1051/0004-6361:20054598}

\bibitem[{H.~J. {Hoeijmakers} {et~al.}(2024){Hoeijmakers}, {Kitzmann},
  {Morris}, {Prinoth}, {Borsato}, {Thorsbro}, {Pino}, {Lee}, {Ak{\i}n},
  {Seidel}, {Birkby}, {Allart}, \& {Heng}}]{Hoeijmakers_2024}
{Hoeijmakers}, H.~J., {Kitzmann}, D., {Morris}, B.~M., {et~al.} 2024,
  \bibinfo{title}{{The Mantis Network. IV. A titanium cold trap on the
  ultra-hot Jupiter WASP-121 b},} \aap, 685, A139,
  \dodoi{10.1051/0004-6361/202244968}

\bibitem[{A. {Houge} {et~al.}(2025){Houge}, {Johansen}, {Bergin}, {Ciesla},
  {Bitsch}, {Lambrechts}, {Henning}, \& {Perotti}}]{Houge_2025}
{Houge}, A., {Johansen}, A., {Bergin}, E., {et~al.} 2025,
  \bibinfo{title}{{Burned to ashes: How the thermal decomposition of refractory
  organics in the inner protoplanetary disc impacts the gas-phase C/O ratio},}
  \aap, 699, A227, \dodoi{10.1051/0004-6361/202555164}

\bibitem[{I. {Hubeny} {et~al.}(2003){Hubeny}, {Burrows}, \&
  {Sudarsky}}]{Hubeny_2003}
{Hubeny}, I., {Burrows}, A., \& {Sudarsky}, D. 2003, \bibinfo{title}{{A
  Possible Bifurcation in Atmospheres of Strongly Irradiated Stars and
  Planets},} \apj, 594, 1011, \dodoi{10.1086/377080}

\bibitem[{J.~D. Hunter(2007)Hunter}]{matplotlib}
Hunter, J.~D. 2007, \bibinfo{title}{Matplotlib: A 2D graphics environment,}
  Computing in Science \& Engineering, 9, 90, \dodoi{10.1109/MCSE.2007.55}

\bibitem[{T.-O. {Husser} {et~al.}(2013){Husser}, {Wende-von Berg}, {Dreizler},
  {Homeier}, {Reiners}, {Barman}, \& {Hauschildt}}]{Husser_2013}
{Husser}, T.-O., {Wende-von Berg}, S., {Dreizler}, S., {et~al.} 2013,
  \bibinfo{title}{{A new extensive library of PHOENIX stellar atmospheres and
  synthetic spectra},} \aap, 553, A6, \dodoi{10.1051/0004-6361/201219058}

\bibitem[{S. {Ida} \& D.~N.~C. {Lin}(2004){Ida} \& {Lin}}]{Ida_Lin_2004}
{Ida}, S., \& {Lin}, D.~N.~C. 2004, \bibinfo{title}{{Toward a Deterministic
  Model of Planetary Formation. I. A Desert in the Mass and Semimajor Axis
  Distributions of Extrasolar Planets},} \apj, 604, 388, \dodoi{10.1086/381724}

\bibitem[{M. {Ikoma} {et~al.}(2000){Ikoma}, {Nakazawa}, \&
  {Emori}}]{Ikoma_2000}
{Ikoma}, M., {Nakazawa}, K., \& {Emori}, H. 2000, \bibinfo{title}{{Formation of
  Giant Planets: Dependences on Core Accretion Rate and Grain Opacity},} \apj,
  537, 1013, \dodoi{10.1086/309050}

\bibitem[{K.~A. {Kahle} {et~al.}(2026){Kahle}, {Molli{\`e}re}, {Kreidberg},
  {Bitsch}, {Attia}, {Dainese}, {Storm}, {Valentine}, {Evans-Soma},
  {Hoeijmakers}, {Pelletier}, {Carone}, {Gapp}, {Rotman}, {Vaughan},
  {Christie}, {Coulombe}, {Helling}, \& {Henning}}]{Kahle_2026}
{Kahle}, K.~A., {Molli{\`e}re}, P., {Kreidberg}, L., {et~al.} 2026,
  \bibinfo{title}{{The panchromatic JWST dayside spectrum of WASP-121 b reveals
  a refractory-rich formation},} arXiv e-prints, arXiv:2606.21855,
  \dodoi{10.48550/arXiv.2606.21855}

\bibitem[{A. {Kalyaan} {et~al.}(2021){Kalyaan}, {Pinilla}, {Krijt}, {Mulders},
  \& {Banzatti}}]{Kalyaan_2021}
{Kalyaan}, A., {Pinilla}, P., {Krijt}, S., {Mulders}, G.~D., \& {Banzatti}, A.
  2021, \bibinfo{title}{{Linking Outer Disk Pebble Dynamics and Gaps to Inner
  Disk Water Enrichment},} \apj, 921, 84, \dodoi{10.3847/1538-4357/ac1e96}

\bibitem[{A. {Kalyaan} {et~al.}(2023){Kalyaan}, {Pinilla}, {Krijt}, {Banzatti},
  {Rosotti}, {Mulders}, {Lambrechts}, {Long}, \& {Herczeg}}]{Kalyaan_2023}
{Kalyaan}, A., {Pinilla}, P., {Krijt}, S., {et~al.} 2023, \bibinfo{title}{{The
  Effect of Dust Evolution and Traps on Inner Disk Water Enrichment},} \apj,
  954, 66, \dodoi{10.3847/1538-4357/ace535}

\bibitem[{K. {Kanumalla} {et~al.}(2026){Kanumalla}, {Line}, {Chiarella},
  {Brogi}, {Smith}, {Sanchez}, {Chachan}, {Lothringer}, {Wardenier}, {Beltz},
  {Saffe}, {Deibert}, {Mansfield}, {Pelletier}, {Parmentier}, {Choi},
  {Ramkumar}, {Savel}, {Welbanks}, {Bean}, {Panwar}, {Silva}, {Pino},
  {Hayashi}, {Lim}, {Lu}, {Kalari}, {Mo{\v{c}}nik}, {Rawlings}, {Oh}, {Diaz},
  {Park}, {Lee}, {Kim}, {Jeong}, {Lee}, {Park}, {Yu}, {Kim}, {Chun}, {Oh},
  {Lee}, {Jang}, {Jang}, {Seong}, {Kim}, {Brooks}, {Mace}, {Lee}, {Good},
  {Jaffe}, {Kim}, {Yuk}, {Hwang}, {Park}, {Kim}, {Chinn}, {Ramos}, {Prado},
  {White}, {Olivares}, {Oyarzun}, {Kurz}, {Stecher}, {Quiroz}, {Arriagada},
  {Hayward}, {Suh}, {Miller}, {Xu}, {Farina}, {Figura}, {Stephens}, {Miller},
  {Labrie}, {Hirst}, {Tapia}, \& {Hartmann}}]{Kanumalla_2026}
{Kanumalla}, K., {Line}, M.~R., {Chiarella}, M., {et~al.} 2026,
  \bibinfo{title}{{The Roasting Marshmallows Program with IGRINS on Gemini
  South. V. Atmosphere of MASCARA-1 b Is Enriched in Refractory Elements},}
  \aj, 172, 83, \dodoi{10.3847/1538-3881/ae77f1}

\bibitem[{K. Kaplan {et~al.}(2024)Kaplan, Lee, Sawczynec, \&
  Kim}]{IGRINS-2_PLP}
Kaplan, K., Lee, J.-J., Sawczynec, E., \& Kim, H.-J. 2024, igrins/plp, 3.0.0
  Zenodo, \dodoi{10.5281/zenodo.11080095}

\bibitem[{D. {Kasper} {et~al.}(2021){Kasper}, {Bean}, {Line}, {Seifahrt},
  {St{\"u}rmer}, {Pino}, {D{\'e}sert}, \& {Brogi}}]{Kasper_2021}
{Kasper}, D., {Bean}, J.~L., {Line}, M.~R., {et~al.} 2021,
  \bibinfo{title}{{Confirmation of Iron Emission Lines and Nondetection of TiO
  on the Dayside of KELT-9b with MAROON-X},} \apjl, 921, L18,
  \dodoi{10.3847/2041-8213/ac30e1}

\bibitem[{R.~E. Kass \& A.~E. Raftery(1995)Kass \& Raftery}]{Kass_Raftery_1995}
Kass, R.~E., \& Raftery, A.~E. 1995, \bibinfo{title}{Bayes Factors,} Journal of
  the American Statistical Association, 90, 773,
  \dodoi{10.1080/01621459.1995.10476572}

\bibitem[{D. {Keating} {et~al.}(2019){Keating}, {Cowan}, \&
  {Dang}}]{Keating_2019}
{Keating}, D., {Cowan}, N.~B., \& {Dang}, L. 2019, \bibinfo{title}{{Uniformly
  hot nightside temperatures on short-period gas giants},} Nature Astronomy, 3,
  1092, \dodoi{10.1038/s41550-019-0859-z}

\bibitem[{E.~M.-R. {Kempton} {et~al.}(2018){Kempton}, {Bean}, {Louie},
  {Deming}, {Koll}, {Mansfield}, {Christiansen}, {L{\'o}pez-Morales}, {Swain},
  {Zellem}, {Ballard}, {Barclay}, {Barstow}, {Batalha}, {Beatty},
  {Berta-Thompson}, {Birkby}, {Buchhave}, {Charbonneau}, {Cowan}, {Crossfield},
  {de Val-Borro}, {Doyon}, {Dragomir}, {Gaidos}, {Heng}, {Hu}, {Kane},
  {Kreidberg}, {Mallonn}, {Morley}, {Narita}, {Nascimbeni}, {Pall{\'e}},
  {Quintana}, {Rauscher}, {Seager}, {Shkolnik}, {Sing}, {Sozzetti}, {Stassun},
  {Valenti}, \& {von Essen}}]{Kempton_2018}
{Kempton}, E. M.-R., {Bean}, J.~L., {Louie}, D.~R., {et~al.} 2018,
  \bibinfo{title}{{A Framework for Prioritizing the TESS Planetary Candidates
  Most Amenable to Atmospheric Characterization},} \pasp, 130, 114401,
  \dodoi{10.1088/1538-3873/aadf6f}

\bibitem[{D. Kitzmann {et~al.}(2024)Kitzmann, Stock, \& Patzer}]{Kitzmann2024}
Kitzmann, D., Stock, J.~W., \& Patzer, A. B.~C. 2024, \bibinfo{title}{{FastChem
  Cond: equilibrium chemistry with condensation and rainout for cool planetary
  and stellar environments},} Monthly Notices of the Royal Astronomical
  Society, 527, 7263, \dodoi{10.1093/mnras/stad3515}

\bibitem[{A. {Kokori} {et~al.}(2023){Kokori}, {Tsiaras}, {Edwards}, {Jones},
  {Pantelidou}, {Tinetti}, {Bewersdorff}, {Iliadou}, {Jongen}, {Lekkas},
  {Nastasi}, {Poultourtzidis}, {Sidiropoulos}, {Walter}, {W{\"u}nsche},
  {Abraham}, {Agnihotri}, {Albanesi}, {Arce-Mansego}, {Arnot}, {Audejean},
  {Aumasson}, {Bachschmidt}, {Baj}, {Barroy}, {Belinski}, {Bennett}, {Benni},
  {Bernacki}, {Betti}, {Biagini}, {Bosch}, {Brandebourg}, {Br{\'a}t},
  {Bretton}, {Brincat}, {Brouillard}, {Bruzas}, {Bruzzone}, {Buckland},
  {Cal{\'o}}, {Campos}, {Carre{\~n}o}, {Carrion Rodrigo}, {Casali},
  {Casalnuovo}, {Cataneo}, {Chang}, {Changeat}, {Chowdhury}, {Ciantini},
  {Cilluffo}, {Coliac}, {Conzo}, {Correa}, {Coulon}, {Crouzet}, {Crow},
  {Curtis}, {Daniel}, {Dauchet}, {Dawes}, {Deldem}, {Deligeorgopoulos},
  {Dransfield}, {Dymock}, {Eenm{\"a}e}, {Esseiva}, {Evans}, {Falco},
  {Farf{\'a}n}, {Fern{\'a}ndez-Laj{\'u}s}, {Ferratfiat}, {Ferreira},
  {Ferretti}, {Fio{\l}ka}, {Fowler}, {Futcher}, {Gabellini}, {Gainey},
  {Gaitan}, {Gajdo{\v{s}}}, {Garc{\'\i}a-S{\'a}nchez}, {Garlitz}, {Gillier},
  {Gison}, {Gonzales}, {Gorshanov}, {Grau Horta}, {Grivas}, {Guerra},
  {Guillot}, {Haswell}, {Haymes}, {Hentunen}, {Hills}, {Hose}, {Humbert},
  {Hurter}, {Hynek}, {Irzyk}, {Jacobsen}, {Jannetta}, {Johnson},
  {J{\'o}{\'z}wik-Wabik}, {Kaeouach}, {Kang}, {Kiiskinen}, {Kim}, {Kivila},
  {Koch}, {Kolb}, {Ku{\v{c}}{\'a}kov{\'a}}, {Lai}, {Laloum}, {Lasota}, {Lewis},
  {Liakos}, {Libotte}, {Lomoz}, {Lopresti}, {Majewski}, {Malcher}, {Mallonn},
  {Mannucci}, {Marchini}, {Mari}, {Marino}, {Marino}, {Mario}, {Marquette},
  {Mart{\'\i}nez-Bravo}, {Ma{\v{s}}ek}, {Matassa}, {Michel}, {Michelet},
  {Miller}, {Miny}, {Molina}, {Mollier}, {Monteleone}, {Montigiani},
  {Morales-Aimar}, {Mortari}, {Morvan}, {Mugnai}, {Murawski}, {Naponiello},
  {Naudin}, {Naves}, {N{\'e}el}, {Neito}, {Neveu}, {Noschese},
  {{\"O}{\u{g}}men}, {Ohshima}, {Orbanic}, {Pace}, {Pantacchini}, {Paschalis},
  {Pereira}, {Peretto}, {Perroud}, {Phillips}, {Pintr}, {Pioppa}, {Plazas},
  {Poelarends}, {Popowicz}, {Purcell}, {Quinn}, {Raetz}, {Rees}, {Regembal},
  {Rocchetto}, {Rocci}, {Rockenbauer}, {Roth}, {Rousselot}, {Rubia}, {Ruocco},
  {Russo}, {Salisbury}, {Salvaggio}, {Santos}, {Savage}, {Scaggiante},
  {Sedita}, {Shadick}, {Silva}, {Sioulas}, {{\v{S}}koln{\'\i}k}, {Smith},
  {Smolka}, {Solmaz}, {Stanbury}, {Stouraitis}, {Tan}, {Theusner}, \&
  {Thurston}}]{Kokori_2023}
{Kokori}, A., {Tsiaras}, A., {Edwards}, B., {et~al.} 2023,
  \bibinfo{title}{{ExoClock Project. III. 450 New Exoplanet Ephemerides from
  Ground and Space Observations},} \apjs, 265, 4,
  \dodoi{10.3847/1538-4365/ac9da4}

\bibitem[{R.~L. {Kurucz}(2017){Kurucz}}]{Kurucz_2017}
{Kurucz}, R.~L. 2017, \bibinfo{title}{{Including all the lines: data releases
  for spectra and opacities},} Canadian Journal of Physics, 95, 825,
  \dodoi{10.1139/cjp-2016-0794}

\bibitem[{J.~U. Lange(2023)Lange}]{Lange_2023}
Lange, J.~U. 2023, \bibinfo{title}{{nautilus: boosting Bayesian importance
  nested sampling with deep learning},} Monthly Notices of the Royal
  Astronomical Society, 525, 3181, \dodoi{10.1093/mnras/stad2441}

\bibitem[{P. {Lavvas} {et~al.}(2014){Lavvas}, {Koskinen}, \&
  {Yelle}}]{Lavvas_2014}
{Lavvas}, P., {Koskinen}, T., \& {Yelle}, R.~V. 2014, \bibinfo{title}{{Electron
  Densities and Alkali Atoms in Exoplanet Atmospheres},} \apj, 796, 15,
  \dodoi{10.1088/0004-637X/796/1/15}

\bibitem[{E.~J. {Lee} {et~al.}(2014){Lee}, {Chiang}, \& {Ormel}}]{Lee_2014}
{Lee}, E.~J., {Chiang}, E., \& {Ormel}, C.~W. 2014, \bibinfo{title}{{Make
  Super-Earths, Not Jupiters: Accreting Nebular Gas onto Solid Cores at 0.1 AU
  and Beyond},} \apj, 797, 95, \dodoi{10.1088/0004-637X/797/2/95}

\bibitem[{H.-I. Lee {et~al.}(2022)Lee, Ramos, Prado, Kim, Oh, Park, Jeong,
  Chun, Lee, Yu, Lee, Kim, Oh, Kim, \& Yuk}]{Lee_2022}
Lee, H.-I., Ramos, F., Prado, P., {et~al.} 2022, \bibinfo{title}{{Design and
  development of the IGRINS-2 control software as a facility instrument of the
  Gemini observatory},} in Software and Cyberinfrastructure for Astronomy VII,
  ed. J.~Ibsen \& G.~Chiozzi, Vol. 12189, International Society for Optics and
  Photonics (SPIE), 121891Y, \dodoi{10.1117/12.2628852}

\bibitem[{S. {Lee} {et~al.}(2024){Lee}, {Nomura}, \& {Furuya}}]{Lee_2024}
{Lee}, S., {Nomura}, H., \& {Furuya}, K. 2024, \bibinfo{title}{{Carbon Isotope
  Chemistry in Protoplanetary Disks: Effects of C/O Ratios},} \apj, 969, 41,
  \dodoi{10.3847/1538-4357/ad39e3}

\bibitem[{G. {Li} {et~al.}(2015){Li}, {Gordon}, {Rothman}, {Tan}, {Hu},
  {Kassi}, {Campargue}, \& {Medvedev}}]{Li_2015}
{Li}, G., {Gordon}, I.~E., {Rothman}, L.~S., {et~al.} 2015,
  \bibinfo{title}{{Rovibrational Line Lists for Nine Isotopologues of the CO
  Molecule in the X $^{1}${\ensuremath{\Sigma}}$^{+}$ Ground Electronic
  State},} \apjs, 216, 15, \dodoi{10.1088/0067-0049/216/1/15}

\bibitem[{J. {Li} {et~al.}(2021){Li}, {Bergin}, {Blake}, {Ciesla}, \&
  {Hirschmann}}]{Li_2021}
{Li}, J., {Bergin}, E.~A., {Blake}, G.~A., {Ciesla}, F.~J., \& {Hirschmann},
  M.~M. 2021, \bibinfo{title}{{Earth's carbon deficit caused by early loss
  through irreversible sublimation},} Science Advances, 7, eabd3632,
  \dodoi{10.1126/sciadv.abd3632}

\bibitem[{M.~R. {Line} {et~al.}(2021){Line}, {Brogi}, {Bean}, {Gandhi},
  {Zalesky}, {Parmentier}, {Smith}, {Mace}, {Mansfield}, {Kempton}, {Fortney},
  {Shkolnik}, {Patience}, {Rauscher}, {D{\'e}sert}, \& {Wardenier}}]{Line2021}
{Line}, M.~R., {Brogi}, M., {Bean}, J.~L., {et~al.} 2021, \bibinfo{title}{{A
  solar C/O and sub-solar metallicity in a hot Jupiter atmosphere},} \nat, 598,
  580, \dodoi{10.1038/s41586-021-03912-6}

\bibitem[{K. {Lodders}(2003){Lodders}}]{Lodders_2003}
{Lodders}, K. 2003, \bibinfo{title}{{Solar System Abundances and Condensation
  Temperatures of the Elements},} \apj, 591, 1220, \dodoi{10.1086/375492}

\bibitem[{K. {Lodders}(2021){Lodders}}]{Lodders_2021}
{Lodders}, K. 2021, \bibinfo{title}{{Relative Atomic Solar System Abundances,
  Mass Fractions, and Atomic Masses of the Elements and Their Isotopes,
  Composition of the Solar Photosphere, and Compositions of the Major
  Chondritic Meteorite Groups},} \ssr, 217, 44,
  \dodoi{10.1007/s11214-021-00825-8}

\bibitem[{J.~D. {Lothringer} \& T. {Barman}(2019){Lothringer} \&
  {Barman}}]{Lothringer_2019}
{Lothringer}, J.~D., \& {Barman}, T. 2019, \bibinfo{title}{{The Influence of
  Host Star Spectral Type on Ultra-hot Jupiter Atmospheres},} \apj, 876, 69,
  \dodoi{10.3847/1538-4357/ab1485}

\bibitem[{J.~D. {Lothringer} {et~al.}(2018){Lothringer}, {Barman}, \&
  {Koskinen}}]{Lothringer_2018}
{Lothringer}, J.~D., {Barman}, T., \& {Koskinen}, T. 2018,
  \bibinfo{title}{{Extremely Irradiated Hot Jupiters: Non-oxide Inversions,
  H$^{-}$ Opacity, and Thermal Dissociation of Molecules},} \apj, 866, 27,
  \dodoi{10.3847/1538-4357/aadd9e}

\bibitem[{J.~D. {Lothringer} {et~al.}(2021){Lothringer}, {Rustamkulov}, {Sing},
  {Gibson}, {Wilson}, \& {Schlaufman}}]{Lothringer_2021}
{Lothringer}, J.~D., {Rustamkulov}, Z., {Sing}, D.~K., {et~al.} 2021,
  \bibinfo{title}{{A New Window into Planet Formation and Migration:
  Refractory-to-Volatile Elemental Ratios in Ultra-hot Jupiters},} \apj, 914,
  12, \dodoi{10.3847/1538-4357/abf8a9}

\bibitem[{J.~D. {Lothringer} {et~al.}(2025){Lothringer}, {Bennett}, {Sing},
  {Kehoe-Seamons}, {Rustamkulov}, {Reggiani}, {Schlaufman}, {McCreery},
  {Norris}, {Hauschildt}, {Cacho-Negrete}, {Gressier}, {Espinoza}, {Gapp},
  {Evans-Soma}, {Stevenson}, {Wakeford}, {Gibson}, {Wilson}, \&
  {Nikolov}}]{Lothringer_2025}
{Lothringer}, J.~D., {Bennett}, K.~A., {Sing}, D.~K., {et~al.} 2025,
  \bibinfo{title}{{Refractory and Volatile Species in the UV-to-IR Transmission
  Spectrum of Ultra-hot Jupiter WASP-178b with HST and JWST},} \aj, 169, 274,
  \dodoi{10.3847/1538-3881/adc117}

\bibitem[{N. {Madhusudhan} {et~al.}(2014){Madhusudhan}, {Amin}, \&
  {Kennedy}}]{Madhusudhan_2014}
{Madhusudhan}, N., {Amin}, M.~A., \& {Kennedy}, G.~M. 2014,
  \bibinfo{title}{{Toward Chemical Constraints on Hot Jupiter Migration},}
  \apjl, 794, L12, \dodoi{10.1088/2041-8205/794/1/L12}

\bibitem[{N. {Madhusudhan} \& S. {Seager}(2009){Madhusudhan} \&
  {Seager}}]{Madhu_Seager_2009}
{Madhusudhan}, N., \& {Seager}, S. 2009, \bibinfo{title}{{A Temperature and
  Abundance Retrieval Method for Exoplanet Atmospheres},} \apj, 707, 24,
  \dodoi{10.1088/0004-637X/707/1/24}

\bibitem[{M. {Mansfield} {et~al.}(2018){Mansfield}, {Bean}, {Line},
  {Parmentier}, {Kreidberg}, {Désert}, {Fortney}, {Stevenson}, {Arcangeli}, \&
  {Dragomir}}]{Mansfield_2018}
{Mansfield}, M., {Bean}, J.~L., {Line}, M.~R., {et~al.} 2018,
  \bibinfo{title}{{An HST/WFC3 Thermal Emission Spectrum of the Hot Jupiter
  HAT-P-7b},} \aj, 156, 10, \dodoi{10.3847/1538-3881/aac497}

\bibitem[{B.~J. {McBride} {et~al.}(2002){McBride}, {Zehe}, \&
  {Gordon}}]{McBride_2002}
{McBride}, B.~J., {Zehe}, M.~J., \& {Gordon}, S. 2002, {NASA Glenn Coefficients
  for Calculating Thermodynamic Properties of Individual Species}, Tech. Rep.
  NASA/TP-2002-211556, NASA Glenn Research Center, Cleveland, OH

\bibitem[{W.~F. {McDonough}(2003){McDonough}}]{McDonough_2003}
{McDonough}, W.~F. 2003, \bibinfo{title}{{Compositional Model for the Earth's
  Core},} Treatise on Geochemistry, 2, 568,
  \dodoi{10.1016/B0-08-043751-6/02015-6}

\bibitem[{T. {Mikal-Evans} {et~al.}(2022){Mikal-Evans}, {Sing}, {Barstow},
  {Kataria}, {Goyal}, {Lewis}, {Taylor}, {Mayne}, {Daylan}, {Wakeford},
  {Marley}, \& {Spake}}]{Mikal-Evans_2022}
{Mikal-Evans}, T., {Sing}, D.~K., {Barstow}, J.~K., {et~al.} 2022,
  \bibinfo{title}{{Diurnal variations in the stratosphere of the ultrahot giant
  exoplanet WASP-121b},} Nature Astronomy, 6, 471,
  \dodoi{10.1038/s41550-021-01592-w}

\bibitem[{S.~N. {Milam} {et~al.}(2005){Milam}, {Savage}, {Brewster}, {Ziurys},
  \& {Wyckoff}}]{Milam_2005}
{Milam}, S.~N., {Savage}, C., {Brewster}, M.~A., {Ziurys}, L.~M., \& {Wyckoff},
  S. 2005, \bibinfo{title}{{The $^{12}$C/$^{13}$C Isotope Gradient Derived from
  Millimeter Transitions of CN: The Case for Galactic Chemical Evolution},}
  \apj, 634, 1126, \dodoi{10.1086/497123}

\bibitem[{P. {Molli{\`e}re} {et~al.}(2019){Molli{\`e}re}, {Wardenier}, {van
  Boekel}, {Henning}, {Molaverdikhani}, \& {Snellen}}]{Molliere_2019}
{Molli{\`e}re}, P., {Wardenier}, J.~P., {van Boekel}, R., {et~al.} 2019,
  \bibinfo{title}{{petitRADTRANS. A Python radiative transfer package for
  exoplanet characterization and retrieval},} \aap, 627, A67,
  \dodoi{10.1051/0004-6361/201935470}

\bibitem[{P. {Molli{\`e}re} {et~al.}(2022){Molli{\`e}re}, {Molyarova},
  {Bitsch}, {Henning}, {Schneider}, {Kreidberg}, {Eistrup}, {Burn}, {Nasedkin},
  {Semenov}, {Mordasini}, {Schlecker}, {Schwarz}, {Lacour}, {Nowak}, \&
  {Schulik}}]{Molliere_2022}
{Molli{\`e}re}, P., {Molyarova}, T., {Bitsch}, B., {et~al.} 2022,
  \bibinfo{title}{{Interpreting the Atmospheric Composition of Exoplanets:
  Sensitivity to Planet Formation Assumptions},} \apj, 934, 74,
  \dodoi{10.3847/1538-4357/ac6a56}

\bibitem[{H. {Nomura} {et~al.}(2023){Nomura}, {Furuya}, {Cordiner}, {Charnley},
  {Alexander}, {Nixon}, {Guzman}, {Yurimoto}, {Tsukagoshi}, \&
  {Iino}}]{Nomura_2023}
{Nomura}, H., {Furuya}, K., {Cordiner}, M.~A., {et~al.} 2023,
  \bibinfo{title}{{The Isotopic Links from Planet Forming Regions to the Solar
  System},} in Astronomical Society of the Pacific Conference Series, Vol. 534,
  Protostars and Planets VII, ed. S.~{Inutsuka}, Y.~{Aikawa}, T.~{Muto},
  K.~{Tomida}, \& M.~{Tamura}, 1075

\bibitem[{S.~K. {Nugroho} {et~al.}(2021){Nugroho}, {Kawahara}, {Gibson}, {de
  Mooij}, {Hirano}, {Kotani}, {Kawashima}, {Masuda}, {Brogi}, {Birkby},
  {Watson}, {Tamura}, {Zwintz}, {Harakawa}, {Kudo}, {Kuzuhara}, {Hodapp},
  {Ishizuka}, {Jacobson}, {Konishi}, {Kurokawa}, {Nishikawa}, {Omiya},
  {Serizawa}, {Ueda}, \& {Vievard}}]{Nugroho_2021}
{Nugroho}, S.~K., {Kawahara}, H., {Gibson}, N.~P., {et~al.} 2021,
  \bibinfo{title}{{First Detection of Hydroxyl Radical Emission from an
  Exoplanet Atmosphere: High-dispersion Characterization of WASP-33b Using
  Subaru/IRD},} \apjl, 910, L9, \dodoi{10.3847/2041-8213/abec71}

\bibitem[{K.~I. {{\"O}berg} {et~al.}(2011){{\"O}berg}, {Murray-Clay}, \&
  {Bergin}}]{Oberg_2011}
{{\"O}berg}, K.~I., {Murray-Clay}, R., \& {Bergin}, E.~A. 2011,
  \bibinfo{title}{{The Effects of Snowlines on C/O in Planetary Atmospheres},}
  \apjl, 743, L16, \dodoi{10.1088/2041-8205/743/1/L16}

\bibitem[{H. Oh {et~al.}(2024)Oh, Park, Kim, Kim, Jeong, Lee, Park, Yu, Kim,
  Chun, Oh, Jang, Jang, Seong, Lee, Kim, Lee, Ramos, Prado, Chinn, Arriagada,
  Diaz, White, Tapia, Xu, Suh, Miller, Stecher, Kurz, Quiroz, Figura, Hartman,
  Mocnik, Rawlings, Farina, Miller, Stephens, Oyarz{\'u}n, Olivares, Labrie,
  Hirst, Hayward, Brooks, Mace, Lee, Good, Jaffe, Kim, Yuk, Hwang, \&
  Park}]{Oh_2024}
Oh, H., Park, C., Kim, S., {et~al.} 2024, \bibinfo{title}{{IGRINS-2 for Gemini
  Telescope: development and early performance},} in Ground-based and Airborne
  Instrumentation for Astronomy X, ed. J.~J. Bryant, K.~Motohara, \& J.~R.~D.
  Vernet, Vol. 13096, International Society for Optics and Photonics (SPIE),
  1309608, \dodoi{10.1117/12.3017710}

\bibitem[{K. {Ohno} {et~al.}(2026){Ohno}, {Ikoma}, {Okuzumi}, \&
  {Kimura}}]{Ohno_2026}
{Ohno}, K., {Ikoma}, M., {Okuzumi}, S., \& {Kimura}, T. 2026,
  \bibinfo{title}{{A dichotomy of the mass─metallicity relation of
  exoplanetary atmospheres demarcated by their birthplace},} \pasj, 78, 493,
  \dodoi{10.1093/pasj/psaf157}

\bibitem[{V. {Parmentier} {et~al.}(2016){Parmentier}, {Fortney}, {Showman},
  {Morley}, \& {Marley}}]{Parmentier_2016}
{Parmentier}, V., {Fortney}, J.~J., {Showman}, A.~P., {Morley}, C., \&
  {Marley}, M.~S. 2016, \bibinfo{title}{{Transitions in the Cloud Composition
  of Hot Jupiters},} \apj, 828, 22, \dodoi{10.3847/0004-637X/828/1/22}

\bibitem[{V. {Parmentier} {et~al.}(2021){Parmentier}, {Showman}, \&
  {Fortney}}]{Parmentier_2021}
{Parmentier}, V., {Showman}, A.~P., \& {Fortney}, J.~J. 2021,
  \bibinfo{title}{{The cloudy shape of hot Jupiter thermal phase curves},}
  \mnras, 501, 78, \dodoi{10.1093/mnras/staa3418}

\bibitem[{V. {Parmentier} {et~al.}(2013){Parmentier}, {Showman}, \&
  {Lian}}]{Parmentier_2013}
{Parmentier}, V., {Showman}, A.~P., \& {Lian}, Y. 2013, \bibinfo{title}{{3D
  mixing in hot Jupiters atmospheres. I. Application to the day/night cold trap
  in HD 209458b},} \aap, 558, A91, \dodoi{10.1051/0004-6361/201321132}

\bibitem[{S. {Pelletier} {et~al.}(2021){Pelletier}, {Benneke},
  {Darveau-Bernier}, {Boucher}, {Cook}, {Piaulet}, {Coulombe}, {Artigau},
  {Lafreni{\`e}re}, {Delisle}, {Allart}, {Doyon}, {Donati}, {Fouqu{\'e}},
  {Moutou}, {Cadieux}, {Delfosse}, {H{\'e}brard}, {Martins}, {Martioli}, \&
  {Vandal}}]{Pelletier_2021}
{Pelletier}, S., {Benneke}, B., {Darveau-Bernier}, A., {et~al.} 2021,
  \bibinfo{title}{{Where Is the Water? Jupiter-like C/H Ratio but Strong
  H$_{2}$O Depletion Found on {\ensuremath{\tau}} Bo{\"o}tis b Using SPIRou},}
  \aj, 162, 73, \dodoi{10.3847/1538-3881/ac0428}

\bibitem[{S. {Pelletier} {et~al.}(2023){Pelletier}, {Benneke}, {Ali-Dib},
  {Prinoth}, {Kasper}, {Seifahrt}, {Bean}, {Debras}, {Klein}, {Bazinet},
  {Hoeijmakers}, {Kesseli}, {Lim}, {Carmona}, {Pino}, {Casasayas-Barris},
  {Hood}, \& {St{\"u}rmer}}]{Pelletier_2024}
{Pelletier}, S., {Benneke}, B., {Ali-Dib}, M., {et~al.} 2023,
  \bibinfo{title}{{Vanadium oxide and a sharp onset of cold-trapping on a giant
  exoplanet},} \nat, 619, 491, \dodoi{10.1038/s41586-023-06134-0}

\bibitem[{S. {Pelletier} {et~al.}(2025){Pelletier}, {Benneke}, {Chachan},
  {Bazinet}, {Allart}, {Hoeijmakers}, {Lavail}, {Prinoth}, {Coulombe},
  {Lothringer}, {Parmentier}, {Smith}, {Borsato}, \&
  {Thorsbro}}]{Pelletier_2025}
{Pelletier}, S., {Benneke}, B., {Chachan}, Y., {et~al.} 2025,
  \bibinfo{title}{{CRIRES$^{+}$ and ESPRESSO Reveal an Atmosphere Enriched in
  Volatiles Relative to Refractories on the Ultrahot Jupiter WASP-121b},} \aj,
  169, 10, \dodoi{10.3847/1538-3881/ad8b28}

\bibitem[{S. {Pelletier} {et~al.}(2026{\natexlab{a}}){Pelletier}, {Coulombe},
  {Splinter}, {Benneke}, {MacDonald}, {Lafreni{\`e}re}, {Cowan}, {Allart},
  {Rauscher}, {Frazier}, {Meyer}, {Albert}, {Dang}, {Doyon}, {Ehrenreich},
  {Flagg}, {Johnstone}, {Langeveld}, {Lim}, {Piaulet-Ghorayeb}, {Radica},
  {Rowe}, {Taylor}, \& {Turner}}]{Pelletier_2026_wasp121b}
{Pelletier}, S., {Coulombe}, L.-P., {Splinter}, J., {et~al.}
  2026{\natexlab{a}}, \bibinfo{title}{{Enriched volatiles and refractories but
  deficient titanium on the day-side atmosphere of WASP-121b revealed by
  JWST/NIRISS},} \aap, 706, A2, \dodoi{10.1051/0004-6361/202556985}

\bibitem[{S. {Pelletier} {et~al.}(2026{\natexlab{b}}){Pelletier}, {Allart},
  {Vaulato}, {Ehrenreich}, {Cristo}, {Dauplaise}, {Lovis}, {Moranta}, {Cowan},
  {Forveille}, {Artigau}, {Baron}, {Barros}, {Benneke}, {Bonfils}, {Bouchy},
  {Bryan}, {Canto Martins}, {Cloutier}, {Cook}, {De Medeiros}, {Delfosse},
  {Doyon}, {Gonz{\'a}lez Hern{\'a}ndez}, {Lafreni{\`e}re}, {de Castro
  Le{\~a}o}, {Malo}, {Melo}, {Mignon}, {Mordasini}, {Pepe}, {Rebolo}, {Rowe},
  {Santos}, {S{\'e}gransan}, {Su{\'a}rez Mascare{\~n}o}, {Udry}, {Valencia},
  {Wade}, {Cadieux}, {Dang}, {Deibert}, {Dumusque}, {Fontinele}, {Frensch},
  {Genest}, {de Lima Gomes}, {Gromek}, {Hobson}, {Krishnamurthy}, {Al Moulla},
  {Osborn}, {Piaulet-Ghorayeb}, {Skinner}, {Srivastava}, {Stefanov},
  {Wardenier}, {Weisserman}, \& {Yariv}}]{Pelletier_2026_wasp189b}
{Pelletier}, S., {Allart}, R., {Vaulato}, V., {et~al.} 2026{\natexlab{b}},
  \bibinfo{title}{{The breaking of cold traps and onset of titanium in
  ultra-hot Jupiter atmospheres: WASP-189b in context},} \aap, 711, A119,
  \dodoi{10.1051/0004-6361/202659885}

\bibitem[{S. {Petz} {et~al.}(2025){Petz}, {Johnson}, {Asnodkar}, {Duck},
  {Wang}, {Ilyin}, \& {Strassmeier}}]{Petz_2025}
{Petz}, S., {Johnson}, M.~C., {Asnodkar}, A.~P., {et~al.} 2025,
  \bibinfo{title}{{PEPSI Investigation, Retrieval, and Atlas of Numerous Giant
  Atmospheres (PIRANGA). I. The Ubiquity of Fe I Emission and Inversions in
  Ultrahot Jupiter Atmospheres},} \aj, 169, 267,
  \dodoi{10.3847/1538-3881/adc411}

\bibitem[{D. {Piskorz} {et~al.}(2018){Piskorz}, {Buzard}, {Line}, {Knutson},
  {Benneke}, {Crockett}, {Lockwood}, {Blake}, {Barman}, {Bender}, {Deming}, \&
  {Johnson}}]{Piskorz_2018}
{Piskorz}, D., {Buzard}, C., {Line}, M.~R., {et~al.} 2018,
  \bibinfo{title}{{Ground- and Space-based Detection of the Thermal Emission
  Spectrum of the Transiting Hot Jupiter KELT-2Ab},} \aj, 156, 133,
  \dodoi{10.3847/1538-3881/aad781}

\bibitem[{J.~B. {Pollack} {et~al.}(1996){Pollack}, {Hubickyj}, {Bodenheimer},
  {Lissauer}, {Podolak}, \& {Greenzweig}}]{Pollack_1996}
{Pollack}, J.~B., {Hubickyj}, O., {Bodenheimer}, P., {et~al.} 1996,
  \bibinfo{title}{{Formation of the Giant Planets by Concurrent Accretion of
  Solids and Gas},} \icarus, 124, 62, \dodoi{10.1006/icar.1996.0190}

\bibitem[{O.~L. {Polyansky} {et~al.}(2018){Polyansky}, {Kyuberis}, {Zobov},
  {Tennyson}, {Yurchenko}, \& {Lodi}}]{Polyansky_2018}
{Polyansky}, O.~L., {Kyuberis}, A.~A., {Zobov}, N.~F., {et~al.} 2018,
  \bibinfo{title}{{ExoMol molecular line lists XXX: a complete high-accuracy
  line list for water},} \mnras, 480, 2597, \dodoi{10.1093/mnras/sty1877}

\bibitem[{B. {Prinoth} {et~al.}(2026){Prinoth}, {Parmentier}, {Pelletier},
  {Kitzmann}, {Seidel}, {Simonnin}, {De Lia}, {Vach}, {Kammerer}, {Brogi},
  {Debras}, \& {Line}}]{Prinoth_2026}
{Prinoth}, B., {Parmentier}, V., {Pelletier}, S., {et~al.} 2026,
  \bibinfo{title}{{A population view of transiting hot giant exoplanets:
  Tracing Fe and Ti chemistry with ESPRESSO and MAROON-X},} \aap, 713, A84,
  \dodoi{10.1051/0004-6361/202660185}

\bibitem[{H. {Ramler} {et~al.}(2026){Ramler}, {Borthakur}, {Folsom}, {Bossini},
  {Lehtmets}, {Danielski}, {Turrini}, {Benito}, {Tsantaki}, {Magrini},
  {Moedas}, {Biazzo}, {da Silva}, {Kama}, {Siimon}, {Mitrokhina},
  {He{\l}miniak}, {Benatti}, \& {Rainer}}]{Ramler_2026}
{Ramler}, H., {Borthakur}, S.~P.~D., {Folsom}, C.~P., {et~al.} 2026,
  \bibinfo{title}{{Ariel stellar characterisation: IV. Fundamental parameters
  of 18 hot stars in the Ariel mission candidate sample},} \aap, 710, A297,
  \dodoi{10.1051/0004-6361/202558131}

\bibitem[{J.-B. {Ruffio} {et~al.}(2026){Ruffio}, {Xuan}, {Chachan}, {Kesseli},
  {Lee}, {Beichman}, {Hodapp}, {Balmer}, {Konopacky}, {Perrin}, {Mawet},
  {Knutson}, {Bryden}, {Greene}, {Johnstone}, {Leisenring}, {Meyer}, \&
  {Ygouf}}]{Ruffio_2026}
{Ruffio}, J.-B., {Xuan}, J.~W., {Chachan}, Y., {et~al.} 2026,
  \bibinfo{title}{{Jupiter-like uniform metal enrichment in a system of
  multiple giant exoplanets},} Nature Astronomy, 10, 511,
  \dodoi{10.1038/s41550-026-02783-z}

\bibitem[{J.~A. {Sanchez} {et~al.}(2026){Sanchez}, {Smith}, {Kanumalla},
  {Welbanks}, {Line}, {Pelletier}, {Desch}, {Young}, {Patience}, {Bean},
  {Brogi}, {Jaffe}, {Mace}, {Mansfield}, {Panwar}, {Parmentier}, {Pino},
  {Savel}, {Sluijs}, \& {Wardenier}}]{Sanchez_2026}
{Sanchez}, J.~A., {Smith}, P. C.~B., {Kanumalla}, K., {et~al.} 2026,
  \bibinfo{title}{{A Stellar magnesium to silicon ratio in the atmosphere of an
  exoplanet},} Nature Communications, 17, 2902,
  \dodoi{10.1038/s41467-026-69610-x}

\bibitem[{A. {Simonnin} {et~al.}(2025){Simonnin}, {Parmentier}, {Wardenier},
  {Chauvin}, {Chiavassa}, {N'Diaye}, {Tan}, {Heidari}, {Prinoth}, {Bean},
  {H{\'e}brard}, {Line}, {Kitzmann}, {Kasper}, {Pelletier}, {Seidel},
  {Seifhart}, {Benneke}, {Bonfils}, {Brogi}, {D{\'e}sert}, {Gandhi}, {Hammond},
  {Lee}, {Moutou}, {Palma-Bifani}, {Pino}, {Rauscher}, {Weiner Mansfield},
  {Serrano Bell}, \& {Smith}}]{Simonnin_2025}
{Simonnin}, A., {Parmentier}, V., {Wardenier}, J.~P., {et~al.} 2025,
  \bibinfo{title}{{Time-resolved absorption of six chemical species with
  MAROON-X points to a strong drag in the ultra-hot Jupiter TOI-1518 b},} \aap,
  698, A314, \dodoi{10.1051/0004-6361/202453241}

\bibitem[{M.~F. {Skrutskie} {et~al.}(2006){Skrutskie}, {Cutri}, {Stiening},
  {Weinberg}, {Schneider}, {Carpenter}, {Beichman}, {Capps}, {Chester},
  {Elias}, {Huchra}, {Liebert}, {Lonsdale}, {Monet}, {Price}, {Seitzer},
  {Jarrett}, {Kirkpatrick}, {Gizis}, {Howard}, {Evans}, {Fowler}, {Fullmer},
  {Hurt}, {Light}, {Kopan}, {Marsh}, {McCallon}, {Tam}, {Van Dyk}, \&
  {Wheelock}}]{Skrutskie_2006}
{Skrutskie}, M.~F., {Cutri}, R.~M., {Stiening}, R., {et~al.} 2006,
  \bibinfo{title}{{The Two Micron All Sky Survey (2MASS)},} \aj, 131, 1163,
  \dodoi{10.1086/498708}

\bibitem[{P.~C.~B. {Smith} {et~al.}(2024){Smith}, {Sanchez}, {Line},
  {Rauscher}, {Mansfield}, {Kempton}, {Savel}, {Wardenier}, {Pino}, {Bean},
  {Beltz}, {Panwar}, {Brogi}, {Malsky}, {Fortney}, {D{\'e}sert}, {Pelletier},
  {Parmentier}, {Kanumalla}, {Welbanks}, {Meyer}, \&
  {Monnier}}]{Smith2024_wasp121b}
{Smith}, P. C.~B., {Sanchez}, J.~A., {Line}, M.~R., {et~al.} 2024,
  \bibinfo{title}{{The Roasting Marshmallows Program with IGRINS on Gemini
  South. II. WASP-121 b has Superstellar C/O and Refractory-to-volatile
  Ratios},} \aj, 168, 293, \dodoi{10.3847/1538-3881/ad8574}

\bibitem[{D.~S. {Spiegel} {et~al.}(2009){Spiegel}, {Silverio}, \&
  {Burrows}}]{Spiegel_2009}
{Spiegel}, D.~S., {Silverio}, K., \& {Burrows}, A. 2009, \bibinfo{title}{{Can
  TiO Explain Thermal Inversions in the Upper Atmospheres of Irradiated Giant
  Planets?},} \apj, 699, 1487, \dodoi{10.1088/0004-637X/699/2/1487}

\bibitem[{J.~W. Stock {et~al.}(2022)Stock, Kitzmann, \& Patzer}]{Stock2022}
Stock, J.~W., Kitzmann, D., \& Patzer, A. B.~C. 2022, \bibinfo{title}{{FastChem
  2: an improved computer program to determine the gas-phase chemical
  equilibrium composition for arbitrary element distributions},} Monthly
  Notices of the Royal Astronomical Society, 517, 4070,
  \dodoi{10.1093/mnras/stac2623}

\bibitem[{J.~W. Stock {et~al.}(2018)Stock, Kitzmann, Patzer, \&
  Sedlmayr}]{Stock2018}
Stock, J.~W., Kitzmann, D., Patzer, A. B.~C., \& Sedlmayr, E. 2018,
  \bibinfo{title}{{FastChem: A computer program for efficient complex chemical
  equilibrium calculations in the neutral/ionized gas phase with applications
  to stellar and planetary atmospheres},} Monthly Notices of the Royal
  Astronomical Society, 479, 865, \dodoi{10.1093/mnras/sty1531}

\bibitem[{S.~L. {Sun} {et~al.}(2026){Sun}, {Pelletier}, {Benneke}, {Prinoth},
  {Parmentier}, {Bean}, {Wardenier}, {Chachan}, \& {Vaulato}}]{Sun_2026}
{Sun}, S.~L., {Pelletier}, S., {Benneke}, B., {et~al.} 2026,
  \bibinfo{title}{{HAT-P-70b through the Eyes of MAROON-X: Constraining
  Elemental Abundances of Metals and Insights on Atmosphere Dynamics},} \aj,
  172, 9, \dodoi{10.3847/1538-3881/ae69d3}

\bibitem[{D. {Turrini} {et~al.}(2021){Turrini}, {Schisano}, {Fonte},
  {Molinari}, {Politi}, {Fedele}, {Pani{\'c}}, {Kama}, {Changeat}, \&
  {Tinetti}}]{Turrini_2021}
{Turrini}, D., {Schisano}, E., {Fonte}, S., {et~al.} 2021,
  \bibinfo{title}{{Tracing the Formation History of Giant Planets in
  Protoplanetary Disks with Carbon, Oxygen, Nitrogen, and Sulfur},} \apj, 909,
  40, \dodoi{10.3847/1538-4357/abd6e5}

\bibitem[{P. Virtanen {et~al.}(2020)Virtanen, Gommers, Oliphant, Haberland,
  Reddy, Cournapeau, Burovski, Peterson, Weckesser, Bright, {van der Walt},
  Brett, Wilson, Millman, Mayorov, Nelson, Jones, Kern, Larson, Carey, Polat,
  Feng, Moore, {VanderPlas}, Laxalde, Perktold, Cimrman, Henriksen, Quintero,
  Harris, Archibald, Ribeiro, Pedregosa, {van Mulbregt}, \& {SciPy 1.0
  Contributors}}]{SciPy}
Virtanen, P., Gommers, R., Oliphant, T.~E., {et~al.} 2020,
  \bibinfo{title}{{{SciPy} 1.0: Fundamental Algorithms for Scientific Computing
  in Python},} Nature Methods, 17, 261, \dodoi{10.1038/s41592-019-0686-2}

\bibitem[{N. {Watanabe} {et~al.}(2024){Watanabe}, {Narita}, \&
  {Hori}}]{Watanabe_2024}
{Watanabe}, N., {Narita}, N., \& {Hori}, Y. 2024, \bibinfo{title}{{Nodal
  precession of a hot Jupiter transiting the edge of a late A-type star
  TOI-1518},} \pasj, 76, 374, \dodoi{10.1093/pasj/psae019}

\bibitem[{J.~N. {Winn} {et~al.}(2010){Winn}, {Johnson}, {Howard}, {Marcy},
  {Isaacson}, {Shporer}, {Bakos}, {Hartman}, \& {Albrecht}}]{Winn_2010}
{Winn}, J.~N., {Johnson}, J.~A., {Howard}, A.~W., {et~al.} 2010,
  \bibinfo{title}{{The Oblique Orbit of the Super-Neptune HAT-P-11b},} \apjl,
  723, L223, \dodoi{10.1088/2041-8205/723/2/L223}

\bibitem[{B.~J. {Wood} {et~al.}(2019){Wood}, {Smythe}, \&
  {Harrison}}]{Wood_2019}
{Wood}, B.~J., {Smythe}, D.~J., \& {Harrison}, T. 2019, \bibinfo{title}{{The
  condensation temperatures of the elements: A reappraisal},} American
  Mineralogist, 104, 844, \dodoi{10.2138/am-2019-6852CCBY}

\bibitem[{S. {Xu} {et~al.}(2019){Xu}, {Dufour}, {Klein}, {Melis}, {Monson},
  {Zuckerman}, {Young}, \& {Jura}}]{Xu_2019}
{Xu}, S., {Dufour}, P., {Klein}, B., {et~al.} 2019,
  \bibinfo{title}{{Compositions of Planetary Debris around Dusty White
  Dwarfs},} \aj, 158, 242, \dodoi{10.3847/1538-3881/ab4cee}

\bibitem[{J.~W. {Xuan} {et~al.}(2026){Xuan}, {Ruffio}, {Chachan}, {Ohno},
  {Kesseli}, {Murray-Clay}, {Lee}, {Moses}, {Balmer}, {Baburaj}, {Blake},
  {Johnstone}, {Zhang}, {Knutson}, {Mawet}, {Beichman}, {Hodapp}, {Perrin},
  {Konopacky}, {Meyer}, {Bryden}, {Greene}, {Leisenring}, {Ygouf}, {Benneke},
  {Inglis}, \& {Wallack}}]{Xuan_2026}
{Xuan}, J.~W., {Ruffio}, J.-B., {Chachan}, Y., {et~al.} 2026,
  \bibinfo{title}{{The Compositions of the HR 8799 Planets Reflect Accretion of
  Both Solids and Metal-enriched Gas},} \apj, 1000, 27,
  \dodoi{10.3847/1538-4357/ae448f}

\bibitem[{F. {Yan} {et~al.}(2022){Yan}, {Reiners}, {Pall{\'e}}, {Shulyak},
  {Stangret}, {Molaverdikhani}, {Nortmann}, {Molli{\`e}re}, {Henning},
  {Casasayas-Barris}, {Cont}, {Chen}, {Czesla}, {S{\'a}nchez-L{\'o}pez},
  {L{\'o}pez-Puertas}, {Ribas}, {Quirrenbach}, {Caballero}, {Amado},
  {Galad{\'\i}-Enr{\'\i}quez}, {Khalafinejad}, {Lara}, {Montes}, {Morello},
  {Nagel}, {Sedaghati}, {Zapatero Osorio}, \& {Zechmeister}}]{Yan_2022}
{Yan}, F., {Reiners}, A., {Pall{\'e}}, E., {et~al.} 2022,
  \bibinfo{title}{{Detection of iron emission lines and a temperature inversion
  on the dayside of the ultra-hot Jupiter KELT-20b},} \aap, 659, A7,
  \dodoi{10.1051/0004-6361/202142395}

\bibitem[{B. {Zuckerman} {et~al.}(2007){Zuckerman}, {Koester}, {Melis},
  {Hansen}, \& {Jura}}]{Zuckerman_2007}
{Zuckerman}, B., {Koester}, D., {Melis}, C., {Hansen}, B.~M., \& {Jura}, M.
  2007, \bibinfo{title}{{The Chemical Composition of an Extrasolar Minor
  Planet},} \apj, 671, 872, \dodoi{10.1086/522223}

\end{thebibliography}
\bibliographystyle{aasjournalv7}



\end{document}